\documentclass[%
 reprint,
superscriptaddress,
 amsmath,amssymb,
 aps,
]{revtex4-2}
\usepackage{import}
\usepackage[caption=false]{subfig}
\usepackage{graphicx}
\usepackage{here}
\usepackage{epstopdf}
\usepackage{array}
\usepackage{verbatim}
\usepackage{amsmath,amsfonts,amssymb,amscd,mathtools}
\usepackage{amsthm}
\usepackage{tabularx}
\usepackage{stmaryrd}
\usepackage{enumerate}
\usepackage{wasysym}
\usepackage{braket}
\usepackage{mathrsfs}
\usepackage{microtype}
\usepackage{hyperref}
\usepackage[dvipsnames]{xcolor}
\hypersetup{
    bookmarksnumbered=true, 
    unicode=false, 
    pdfstartview={FitH}, 
    pdftitle={}, 
    pdfauthor={}, 
    pdfsubject={}, 
    pdfcreator={}, 
    pdfproducer={}, 
    pdfkeywords={}, 
    pdfnewwindow=true, 
    colorlinks=true, 
    linkcolor=NavyBlue, 
    citecolor=NavyBlue, 
    filecolor=NavyBlue, 
    urlcolor=NavyBlue 
}
\usepackage{tikz}
\usetikzlibrary{arrows.meta,shapes.misc, patterns}
\usepackage[lmargin=.7in,rmargin=.7in,tmargin=.7in,bmargin=1in]{geometry}
\usepackage{newtxtext,newtxmath}
\usepackage{newtxtext,newtxmath}
\usepackage{cleveref}
\usepackage{booktabs}
\usepackage{dcolumn}
\usepackage{bm}

\usepackage[many]{tcolorbox}
\tcbuselibrary{breakable}
\newtcolorbox{mybox}{colframe=gray!25, colback=gray!25, sharp corners, enhanced,breakable=true}
\newtcolorbox{mybox2}{colframe=gray!20, colback=gray!20, sharp corners}
\newtcolorbox{mybox3}{colframe=gray!5, colback=gray!5, sharp corners}
\newtcolorbox{white}{colframe=gray!0, colback=gray!0, sharp corners}
\newtcolorbox{black}{colframe=gray!100, colback=gray!0}

\newenvironment{mydefn}{%
\begin{defn}}{\end{defn}}
\tcolorboxenvironment{mydefn}{colback=MidnightBlue!10,colframe=MidnightBlue!0,breakable,enhanced,left=5.75pt,right=5.75pt,grow sidewards by=10pt}

\newenvironment{mythm}{%
\begin{thm}}{\end{thm}}
\tcolorboxenvironment{mythm}{colback=Maroon!10,colframe=Maroon!0,breakable,enhanced,left=5.75pt,right=5.75pt,grow sidewards by=10pt}

\newenvironment{mycor}{%
\begin{cor}}{\end{cor}}
\tcolorboxenvironment{mycor}{colback=RoyalPurple!10,colframe=RoyalPurple!0,breakable,enhanced,left=5.75pt,right=5.75pt,grow sidewards by=10pt}

\newenvironment{myprop}{%
\begin{prop}}{\end{prop}}
\tcolorboxenvironment{myprop}{colback=OliveGreen!10,colframe=OliveGreen!0,breakable,enhanced,left=5.75pt,right=5.75pt,grow sidewards by=10pt}

\newenvironment{mylem}{%
\begin{lem}}{\end{lem}}
\tcolorboxenvironment{mylem}{colback=Gray!20,colframe=Maroon!0,breakable,enhanced,left=5.75pt,right=5.75pt,grow sidewards by=10pt}

\newenvironment{myrem}{%
\begin{remark}}{\end{remark}}
\tcolorboxenvironment{myrem}{colback=white,colframe=white,breakable,enhanced,left=5.75pt,right=5.75pt,grow sidewards by=10pt}

\tcolorboxenvironment{myex}{colframe=gray!20, colback=gray!20, sharp corners, breakable}

\usepackage{algorithm}
\usepackage{algorithmicx}
\usepackage{algpseudocode}



\theoremstyle{plain}
\newtheorem{thm}{Theorem}
\newtheorem{cor}[thm]{Corollary}
\newtheorem{lem}[thm]{Lemma}
\newtheorem{prop}[thm]{Proposition}

\theoremstyle{definition}
\newtheorem{defn}[thm]{Definition}
\newtheorem{remark}[thm]{Remark}
\newtheorem{ex}[thm]{Example}

\newcommand{\eq}[1]{(\hyperref[eq:#1]{\ref*{eq:#1}})}

\renewcommand{\sec}[1]{\hyperref[sec:#1]{Section~\ref*{sec:#1}}}
\newcommand{\thrm}[1]{\hyperref[thrm:#1]{Theorem~\ref*{thrm:#1}}}
\newcommand{\lemm}[1]{\hyperref[lemm:#1]{Lemma~\ref*{lemm:#1}}}
\newcommand{\corr}[1]{\hyperref[corr:#1]{Corollary~\ref*{corr:#1}}}
\newcommand{\fig}[1]{\hyperref[fig:#1]{~\ref*{fig:#1}}}
\newcommand{\deff}[1]{\hyperref[deff:#1]{~\ref*{deff:#1}}}

\newcommand{\mU}{\mathcal{U}}
\newcommand{\mT}{\mathcal{T}}
\newcommand{\mD}{\mathcal{D}}
\newcommand{\mI}{\mathcal{I}}
\newcommand{\mF}{\mathcal{F}}
\newcommand{\mL}{\mathcal{L}}

\newcommand{\mH}{\mathcal{H}}

\newcommand{\mP}{\mathcal{P}}

\newcommand{\mW}{\mathcal{W}}

\newcommand{\ve}{\varepsilon}

\DeclareMathOperator{\supp}{supp}

\DeclareMathOperator{\Tr}{Tr}

\newcommand{\ba}{\begin{eqnarray}}
\newcommand{\ea}{\end{eqnarray}}
\newcommand{\bann}{\begin{eqnarray*}}
\newcommand{\eann}{\end{eqnarray*}}
\newcommand{\bal}{\begin{equation}\begin{aligned}}
\newcommand{\eal}{\end{aligned}\end{equation}}

\newcolumntype{L}[1]{>{\raggedright}p{#1}}
\newcolumntype{C}[1]{>{\centering}p{#1}}
\newcolumntype{R}[1]{>{\raggedleft}p{#1}}
\newcolumntype{D}{>{\centering\arraybackslash}X}

\renewcommand{\paragraph}[1]{\medskip\noindent\textbf{\textit{#1}}\ignorespaces}

\begin{document}

\title{Universal work extraction for correlated quantum states on 1D spin chains}

\author{Yuichi Mori}
\email{yuichi-mori@g.ecc.u-tokyo.ac.jp}
\affiliation{Department of Basic Science, The University of Tokyo, 3-8-1 Komaba, Meguro-ku, Tokyo 153-8902, Japan}

\author{Kaito Watanabe}
\email{watanabe715@g.ecc.u-tokyo.ac.jp}
\affiliation{Department of Basic Science, The University of Tokyo, 3-8-1 Komaba, Meguro-ku, Tokyo 153-8902, Japan}
\affiliation{Mathematical Quantum Information RIKEN Hakubi Research Team, RIKEN Center for Quantum Computing (RQC), Wako, Saitama 351-0198, Japan}

\author{Ryuji Takagi}
\email{ryujitakagi@g.ecc.u-tokyo.ac.jp}
\affiliation{Department of Basic Science, The University of Tokyo, 3-8-1 Komaba, Meguro-ku, Tokyo 153-8902, Japan}

\begin{abstract}
The maximum amount of work extracted from nonequilibrium quantum states is characterized by the Helmholtz free energy, under the critical assumption that the experimenter has an exact description of the quantum states and that the given states have no correlations. However, perfect knowledge of the input quantum states does not necessarily reflect the natural operational setting. Furthermore, in a physically realistic system, interactions between subsystems create correlations among the quantum states, making the situation difficult to analyze. In this work, we characterize the optimal extractable work for correlated states whose description is unknown. We present a work extraction protocol on a one-dimensional spin chain that achieves the extractable work \textit{universally}: optimal rates of work extraction can be achieved without knowledge of the input correlated Gibbs states of translation-invariant local Hamiltonians. The protocol is based on the information-theoretic task of hypothesis testing, and as a by-product, we also prove a new quantum Sanov's theorem for the set of Gibbs states. Our work provides a way of handling beyond-i.i.d. settings with limited knowledge by enhancing the interplay between statistical mechanics and information theory.
\end{abstract}
\maketitle
\paragraph{Introduction.}\,---\,
Determining the maximum amount of work extractable from a system is a central problem in thermodynamics.
Especially, rapid progress in the precise control of nanoscale systems has drawn attention to efficient energy manipulation, making it fundamentally important to understand work extraction in microscopic quantum systems.
In the emerging field of quantum thermodynamics, information-theoretic approaches have provided powerful tools for characterizing optimal work extraction from quantum systems \cite{horodecki_fundamental_2013, faist_fundamental_2018, brandao_second_2015, brandao_resource_2013, lostaglio_introductory_2019, Gour_role_2022}, typically in the asymptotic limit. 
When the given state is independent and identically distributed (i.i.d.) copies of a state, such as for an ideal gas, the Helmholtz free energy of the state arises as the optimal extractable work rate \cite{brandao_resource_2013, Gour_role_2022}.

The prior analysis assumes that a complete description of the input state is provided, thereby allowing the experimenters to tailor the fine-tuned protocol accordingly.
However, this does not reflect the natural operational setting, since the quantum state might experience unknown environmental noise and might be prepared through a complex process, such as deep quantum circuits. 
Furthermore, learning the given state may require an enormous number of copies, and performing the measurement itself requires work cost.
These situations motivate us to seek work extraction protocols that do not rely on an input description.
This operationally natural setting of the \emph{state-agnostic work extraction} is extensively studied such as in Refs.~\cite{safranek_work_2023, watanabe_black_2024, watanabe_universal_2026, lumbreras2025quantumstateagnosticworkextraction, faist2026universalthermodynamicimplementationprocess, biswas2026unknowndesiredtransformingunknown, zhang2026quantumthermodynamicsuncertainequilibrium, zhao_learning_2026}.
In particular, Refs.~\cite{watanabe_universal_2026, faist2026universalthermodynamicimplementationprocess, biswas2026unknowndesiredtransformingunknown} show that optimal work extraction from the i.i.d. sequence of states can be achieved \emph{universally}, without any prior knowledge about the input.

On the other hand, in many studies of work extraction performance, it is often assumed that the initial state is given in the i.i.d. form and the Hamiltonian has no correlations between subsystems, which significantly restricts the applicability of the results.
In lattice systems, for instance, interactions between neighboring particles can naturally give rise to correlations in the initial state.
Considerable effort has been devoted to work extraction from correlations \cite{parrondo_thermodynamics_2015, goold_role_2016, vitagliano_trade-off_2018}. 
Refs.~\cite{faist_macroscopic_2019, sagawa_asymptotic_2021, sagawa_entropy_2022} characterized the extractable work from ergodic states for interacting spin systems.
Ref.~\cite{salvia_extracting_2022} considered the ergotropy attainable from correlated states, and Ref.~\cite{hokkyo_universal_2025} studied an upper bound on the ergotropy of interacting models.

These two issues---the lack of prior information about the state and correlations in it---have been addressed largely separately so far.
This has left the characterization of \emph{state-agnostic} work extraction without knowledge of \emph{correlated} inputs wide open.
Such a characterization is important because it would tell us how to accommodate those operationally natural settings together, yielding a deeper understanding of composite quantum systems.
This, however, cannot be obtained by simply combining previous approaches.
In fact, existing state-agnostic work extraction protocols for i.i.d. states do not extend directly to interacting many-body systems, because these protocols rely on structural properties of the input state and the Hamiltonian, such as permutation symmetry, that need not hold in general many-body systems. 
Conversely, previous studies of work extraction from correlated states assume prior knowledge of the input state.

Here, we address these challenges simultaneously.   
We characterize the optimal extractable work from a correlated state whose description is unknown. 
As a natural class of quantum states, we focus on Gibbs states on a one-dimensional spin chain, which are among the most ubiquitous states of quantum matter. 
We construct a universal work extraction protocol that does not depend on the input Gibbs state of a translation-invariant local Hamiltonian.
Previous studies have shown that when the state is known, the optimal work extraction rate for these Gibbs states in the thermodynamic limit equals the mean Helmholtz free energy \cite{faist_macroscopic_2019, sagawa_asymptotic_2021, sagawa_entropy_2022}.
Notably, our protocol can be tuned to achieve this optimal rate to any desired accuracy.
Our result indicates that a description of the input is unnecessary for optimal work extraction, even when the state is correlated, once the state is certified to be a translation-invariant local Gibbs state with a bounded interaction range and strength. 

To overcome the difficulty of dealing with correlations without knowing the state, we introduce a new concept, the \textit{uniform factorization property}, for the set of all input candidates. 
The factorization property was originally introduced and subsequently used in the context of quantum hypothesis testing, the task of discriminating between two quantum states, for correlated states~\cite{hiai_large_2007, hiai_error_2008, mosonyi_two_2015, rouze_finite_2018}. 
It bounds a correlated state from above and below by a tensor product of identical block states, up to a constant factor per block. 
We extend this factorization property to sets of states and prove that the set of Gibbs states of Hamiltonians with bounded interaction range and strength satisfies it. 
This enables us to employ techniques of hypothesis testing in state-agnostic settings \cite{bjelakovic_quantum_2005, bjelakovic_typical_2008, brandao_generalization_2010, notzel_hypothesis_2014, brandao_adversarial_2014, berta_composite_2021, hayashi_entanglement_2025, bergh2025compositeclassicalquantumchannel, hayashi_generalized_2025, lami_solution_2025, Lami_2026_Asymptotic_quantification_of_entanglement_with_a_single_copy, fang_generalized_2026, fang_error_2026, dasgupta_universal_2025,lami2026universalquantumresourcedistillation} to construct a work extraction protocol.  
As a by-product of our analysis, we derive a new quantum Sanov's theorem for distinguishing the set of Gibbs states from a fixed Gibbs state. 
This extends the results of  Refs.~\cite{bjelakovic_quantum_2005, notzel_hypothesis_2014} to the beyond-i.i.d. setting. 


\paragraph{Preliminaries.}\,---\,
Consider a one-dimensional spin chain in contact with a heat bath at inverse temperature $\beta$.
To each site $i\in\mathbb{Z}$, we assign a copy of a finite-dimensional Hilbert space $\mH$.
Let $\mD(\mH)$ denote the set of density operators on $\mH$.
We consider \textit{translation-invariant local Hamiltonians} on $n$ sites of the form
\begin{equation}
    {H}_n^{\Phi}\coloneqq \sum_{j=0}^{r}\sum_{k:k+j\leq n}\big(\otimes_{i=1}^{k-1}{I}\big)\otimes {\Phi}_j\otimes \big(\otimes_{i=k+j+1}^{n}{I}\big),   
\end{equation}
where each ${\Phi}_j$ is a Hermitian operator acting on $j+1$ consecutive sites. 
Here, $r$ is a fixed nonnegative integer representing the maximum interaction range.
Some ${\Phi}_j$ can be zero, so this includes Hamiltonians with shorter interaction ranges.
We call the family $\Phi=\{{\Phi}_j\}_{j=0}^r$ of operators an \textit{interaction}, which specifies the translation-invariant local Hamiltonian \cite{bratteli_operator_1997}. 
This formalism covers a wide range of models. 
A simple example is the Ising model on a spin-$1/2$ chain, where ${\Phi}_0= -\mu_0 h{\sigma}_z^{(0)}$, $ {\Phi}_1 = - j{\sigma}_z^{(0)}{\sigma}_z^{(1)}$, with constants $\mu_0 h$ and $j$.
The Gibbs state on $n$ sites of the Hamiltonian $H_n^{\Phi}$ is defined as ${\sigma}_{n}^{\Phi}\coloneqq {e^{-\beta{H}_n^\Phi}}/{\Tr e^{-\beta{H}_n^\Phi}}$, where $\Phi$ is an interaction. 
We denote the sequence of the Gibbs states by $\widehat{\Sigma}^{\Phi}=\{{\sigma}_{n}^{\Phi}\}_{n=1}^\infty$. 

In this work, we evaluate extractable work within the framework of quantum resource theories, which has proven successful for quantifying and manipulating resources in many areas of quantum physics \cite{chitambar_quantum_2019, gour_quantum_2025}.
A quantum resource theory is generally defined by specifying the set of quantum channels that can be applied at no cost (called \textit{free operations}) and the set of states that can be obtained at no cost (called \textit{free states}).
In quantum thermodynamics, the set of free states is the singleton $\{{\sigma}\}$, where ${\sigma}=e^{-\beta{H}}/\Tr[e^{-\beta{H}}]$ is the \textit{thermal state} of the system with Hamiltonian ${H}$. 
As free operations, we adopt \textit{Gibbs-preserving operations} \cite{faist_fundamental_2018,janzing_thermodynamic_2000}. 
A quantum channel $\Lambda$ from system $A$ to system $B$ is called a Gibbs-preserving operation if $\Lambda({\sigma}_A)={\sigma}_B$, where ${\sigma}_A$ and ${\sigma}_B$ are the thermal states of systems $A$ and $B$.
This condition ensures that no resource state can be generated from a free state by a free operation.

To store and quantify the work extracted from the input state, we introduce an ancillary system which we call the \textit{work battery} \cite{Gour_role_2022, wang_resource_2019}. 
The work battery $X$ is a two-level system with Hilbert space $\mH_{X}=\text{Span}\{\ket{0}_X,\ket{1}_X\}$ and Hamiltonian ${H}_{X}=E_{X,0}\ket{0}\!\bra{0}_X+E_{X,1}\ket{1}\!\bra{1}_X$, where $E_{X,1}-E_{X,0}=\beta^{-1}\log(m-1)$ so that the thermal state of the battery system is ${\mu}_X=\frac{m-1}{m}\ket{0}\!\bra{0}_X+\frac{1}{m}\ket{1}\!\bra{1}_X$. 
We say that the battery is \textit{charged} if a Gibbs-preserving operation $\Lambda$ from the system to the battery transforms a given state ${\rho}$ into $\ket{1}\!\bra{1}_X$ with error $\varepsilon$. 
The one-shot extractable work is then defined as 
\begin{equation}
    \beta W^{\varepsilon}_{\mathrm{aware}}({\rho})\coloneqq \sup \Big\{\log m \ |  \sup_{\Lambda\in\mathrm{GPO}}\bra{1}\Lambda({\rho})\ket{1}_X\geq 1-\varepsilon\Big\}. \label{Lett_eq_one-shot_extractable_work}
\end{equation}
See Ref.~\cite{watanabe_reliability_2026} for the equivalence between our work-battery approach and another way of quantifying the work by the \textit{work storage}, originally introduced in Ref.~\cite{horodecki_fundamental_2013} and subsequently used in numerous studies. 

To capture the essential features of work extraction, we study its performance in the asymptotic limit. 
Consider a sequence of states $\widehat{P}=\{{\rho}_n\}_{n=1}^{\infty}$ where each ${\rho}_n$ is a state on $n$ sites, i.e.,  ${\rho}_n\in\mD(\mH^{\otimes n})$.  
We take the Hamiltonian of the system to be translation-invariant and local, and denote it by $H_n^{\Phi}$. 
Thus, the thermal state of the $n$-site spin chain is ${\sigma}_n^{\Phi}$, and a Gibbs-preserving operation $\Lambda_n$ from the chain to the battery satisfies $\Lambda_n({\sigma}_n^{\Phi})={\mu}_X$. 
The asymptotic extractable work rate is defined as
\begin{equation}
    \beta W^{\infty}_{\mathrm{aware}}(\widehat{P})\coloneqq \lim_{\varepsilon\to 0}\liminf_{n\to\infty}\frac{\beta W^{\varepsilon}_{\mathrm{aware}}({\rho}_n)}{n}. 
\end{equation}
When the input is i.i.d. $\widehat{P}_{\mathrm{iid}}=\{{\rho}^{\otimes n}\}_{n=1}^\infty$ and the system Hamiltonian is non-interacting, i.e., ${H}^{\Phi}_n=\sum_{j=1}^n{I}^{\otimes (j-1)}\otimes {H}\otimes {I}^{\otimes (n-j)}$ and ${\sigma}_n^{\Phi}={\sigma}^{\otimes n}$, $\sigma=e^{-\beta H}/\Tr[e^{-\beta H}]$, the optimal rate of extractable work is given by \cite{brandao_resource_2013, Gour_role_2022}
\begin{equation}
    \beta W^{\infty}_{\mathrm{aware}}(\widehat{P}_{\mathrm{iid}})=D({\rho}\|{\sigma}), 
\end{equation}
where $D({\rho}\|{\sigma})\coloneqq \Tr[{\rho}\log{\rho}-{\rho}\log{\sigma}]$ is the Umegaki relative entropy. 

This result extends to interacting systems and to spatially ergodic states, which include i.i.d. states.
In  Refs.~\cite{faist_macroscopic_2019, sagawa_asymptotic_2021, sagawa_entropy_2022}, the extractable work rate for ergodic inputs  $\widehat{P}_{\mathrm{erg}}=\{{\rho}_{n}\}_{n=1}^\infty$ on lattices of any dimension with a translation-invariant local Hamiltonian $H_n^{\Phi}$ is shown to be
\begin{equation}
    \beta W^{\infty}_{\mathrm{aware}}(\widehat{P}_{\mathrm{erg}})=D^{\infty}(\widehat{P}_{\mathrm{erg}}\|\widehat{\Sigma}^{\Phi}),\label{Lett_eq_state-aware_extractable_work_ergodic}
\end{equation}
where $D^{\infty}(\widehat{P}_{\mathrm{erg}}\|\widehat{\Sigma}^{\Phi}):=\lim_{n\to\infty}\frac{1}{n}D({\rho}_n\|{\sigma}_n^{\Phi})$ is the relative entropy rate. 
The same work rate holds for the Gibbs states of a translation-invariant local interaction $\Psi$ 
\footnote{Although the sequence of Gibbs states is technically not ergodic, it can be approximated by the restrictions of the unique KMS state, which is ergodic. 
As a consequence of this property, Eq.~\eqref{Lett_eq_state-aware_extractable_work_Gibbs} follows. 
See Appendix~\ref{subsec:state-aware_work_extraction} for the technical details. 
}:
\begin{equation}
    \beta W^{\infty}_{\mathrm{aware}}(\widehat{P}^{\Psi})=D^{\infty}(\widehat{P}^{\Psi}\|\widehat{\Sigma}^{\Phi}). \label{Lett_eq_state-aware_extractable_work_Gibbs}
\end{equation}

\paragraph{Universal work extraction from unknown Gibbs states.}\,---\,
We now formalize universal work extraction. 
Suppose that an experimenter is given a Gibbs state ${\rho}_n^{\Psi}$ of a translation-invariant local Hamiltonian $H_n^{\Psi}$, while the system Hamiltonian is $H_n^{\Phi}$. 
This setting can be realized by a third party who performs a quench from $H_n^{\Psi}$ to $H_n^{\Phi}$.
Apart from $H_n^{\Phi}$ and the inverse temperature $\beta$ of the bath, the experimenter knows only that the interaction range and strength of $\Psi$ are bounded by known constants; $\Psi$ itself, and hence the Gibbs state, is unknown.
The experimenter must therefore use a strategy that does not depend on the input, while still aiming to extract as much work as possible.

For an integer $r\geq 0$ and a constant $K\geq 0$, let $\mI_{r, K}\coloneqq\{\Psi \mid \Psi=\{\Psi_j\}_{j=0}^{r}, \ \sum_{j=0}^{r}\|{\Psi}_j\|_\infty\leq K\}$ be the set of translation-invariant local interactions with interaction range at most $r$ and strength at most $K$, where $\|\cdot\|_\infty$ denotes the operator norm.
The sequence of the unknown input $\widehat{P}^{\Psi}=\{\rho_n^{\Psi}\}_{n=1}^{\infty}$ belongs to $\Omega_{r, K}\coloneqq\{\widehat{P}^{\Psi}\mid\Psi\in\mI_{r, K}\}$.

Since the extracted work depends on the unknown input, a battery storing a fixed amount does not suffice.
To manage an arbitrary amount of work, we extend the battery into a multilevel system~\cite{watanabe_universal_2026}. 
The extended battery $X_n$, which may depend on $n$, is a quantum system associated with a $(J+1)$-dimensional Hilbert space $\mH_{J+1}$ and Hamiltonian ${H}_{n}^{X}=\sum_{j=0}^{J}E_{n,j}\ket{j}\!\bra{j}$. 
When the input state is $\rho_n$ and the conversion $\rho_n\to\ket{j}\!\bra{j}$ is possible, the extracted work is $-\beta^{-1}\log\bra{j}\mu_n^X\ket{j}$, where ${\mu}_n^X=e^{-\beta{H}_n^{X}}/\Tr[e^{-\beta{H}_n^{X}}]$ is the thermal state of the battery. 

The ignorance of the input state prevents one from tailoring the work extraction protocol to the given state, meaning the experimenter must fix it independently of the input.
For a Gibbs-preserving operation $\Lambda_n$ and the battery $X_n$, the work extracted from the input state ${\rho}_n\in\mD(\mH^{\otimes n})$ with error $\varepsilon$ is defined as

\begin{align}
    &\beta W_n^{\varepsilon}({\rho}_n; \Lambda_n,X_n)\nonumber\\
    &\coloneqq
    \begin{cases}
        -\log\bra{j}{\mu}_n^X\ket{j} \quad &(\exists j\ \mathrm{s.t.} \ \bra{j}\Lambda_n({\rho}_n)\ket{j}\geq 1-\varepsilon), \\
        0\quad & (\mathrm{otherwise}).   
    \end{cases}
\end{align}

We extend this definition to the asymptotic case. 
For a sequence of inputs $\widehat{P}=\{{\rho}_n\}_{n=1}^{\infty}$, Gibbs-preserving operations $\widehat{\Lambda}=\{\Lambda_n\}_{n=1}^{\infty}$, and batteries $\widehat{X}=\{X_n\}_{n=1}^{\infty}$, the asymptotic extracted work rate is defined as 
\begin{equation}
    \beta W^{\infty}(\widehat{P};\widehat{\Lambda},\widehat{X})\coloneqq \lim_{\varepsilon\to 0}\liminf_{n\to\infty}\frac{\beta W_n^{\varepsilon}({\rho}_n; \Lambda_n,X_n)}{n}. 
\end{equation}

If the input is known, the Gibbs-preserving operations and batteries can be chosen depending on it, and optimizing over them recovers the state-aware extractable work rate reviewed above:
\begin{equation}
    \sup_{\widehat{\Lambda},\widehat{X}}W^{\infty}(\widehat{P};\widehat{\Lambda},\widehat{X})=W^{\infty}_{\mathrm{aware}}(\widehat{P}). \label{Lett_eq_sup_aware}
\end{equation}

Although the supremum depends on the input states, a universal protocol must be independent of them. 
Its performance is therefore described by a function on the set of candidate inputs, which assigns to each candidate the work rate achieved by a fixed protocol and battery.
\begin{defn}
    For any fixed upper bounds on interaction range $r\in\mathbb{Z}_{\geq 0}$ and strength $K\in\mathbb{R}_{\geq 0}$ known to the experimenter,  if there exists a sequence of operations $\widehat{\Lambda}=\{\Lambda_n\}_{n=1}^\infty\subset\mathrm{GPO}$ and a sequence of batteries $\widehat{X}=\{X_n\}_{n=1}^\infty$ such that 
    \begin{equation}
        W^{\infty}(\widehat{P}^{\Psi};\widehat{\Lambda},\widehat{X})=W_{\mathrm{unv}}^{\infty}(\widehat{P}^{\Psi}), \quad \forall\Psi\in\mI_{r,K}, 
    \end{equation}
    we call the function $W^\infty_{\mathrm{unv}}: \Omega_{r,K}\to\mathbb{R}$ an achievable universal work extraction rate. 
\end{defn}

Because the extractable work rate from a known Gibbs state is characterized by the relative entropy rate (Eq.~\eqref{Lett_eq_state-aware_extractable_work_Gibbs}), any achievable universal work extraction rate satisfies
\begin{equation}
    \beta W^\infty_{\mathrm{unv}}(\widehat{P}^{\Psi})\leq D^\infty(\widehat{P}^{\Psi}\|\widehat{\Sigma}^{\Phi}). 
\end{equation}
Our main result is that this bound can be saturated for every input to arbitrary accuracy.
\begin{thm}\label{Lett_thm_universal_extractable_work}
    For any accuracy $\delta>0$, the universal work extraction rate $W^{\infty}_{\mathrm{unv}}$ such that $0\leq D^{\infty}(\widehat{P}^{\Psi}\|\widehat{\Sigma}^{\Phi})- \beta W^{\infty}_{\mathrm{unv}}(\widehat{P}^{\Psi})<\delta$ for any interaction $\Psi\in\mI_{r,K}$ is achievable. 
\end{thm}
We show Theorem~\ref{Lett_thm_universal_extractable_work} by explicitly constructing such a protocol below. 
Notably, our protocol also achieves optimal work extraction for i.i.d. states, providing an alternative construction of the universal work extraction protocol for i.i.d. states~\cite{watanabe_universal_2026, faist2026universalthermodynamicimplementationprocess, biswas2026unknowndesiredtransformingunknown}. 
In Appendix~\ref{subsec:when_the_unknown_input_satisfies_the_uniform_fact}, we present a generalized version of the statement that includes the unknown Gibbs states and also the unknown i.i.d. states.  

Our protocol belongs to the axiomatically defined class of Gibbs-preserving operations.
Thermal operations, a physically motivated subclass, describe processes that can be implemented through energy-conserving interactions with a heat bath~\cite{horodecki_fundamental_2013}.
Previous studies have revealed a substantial gap in the operational power of these two classes~\cite{faist_gibbs-preserving_2015, Tajima_GPO, watanabe_reliability_2026, alexander2026gibbspreservingcovariantmapsrequiring}.
Despite this gap, we show that our protocol can be implemented using thermal operations whenever the system Hamiltonian contains only on-site terms, even if the input state is correlated.
See Appendix~\ref{subsec:On_the_closure_of_thermal_operation} for details.


\paragraph{Construction of the protocol.}\,---\,
In the following, we describe how to design a universal work extraction protocol for correlated states.
The main challenge lies not only in the ignorance of the given state, but also in the correlation of the inputs and the Hamiltonian. 
This complicates the analysis, and techniques that exploit the structure of Schur--Weyl duality arising from the permutation symmetry of the system, as in Refs.~\cite{watanabe_universal_2026, faist2026universalthermodynamicimplementationprocess}, do not apply directly.

We circumvent these obstacles by using the factorization property of the Gibbs state and showing that it is uniform over the set of all the candidates: every Gibbs state is bounded by tensor products of identical block states, with constants independent of the input.
These bounds allow us to adapt some of the tools originally developed for i.i.d. states. 

To make this precise, we first define the factorization property for a single sequence of states~\cite{hiai_large_2007, hiai_error_2008, mosonyi_two_2015, rouze_finite_2018}.
A sequence of states $\widehat{P}=\{{\rho}_n\}_{n=1}^\infty$ has the \textit{factorization property} if there exists a constant $\eta\geq 1$ such that for all $k,l,m\in\mathbb{N}$, 
\begin{equation}
\eta^{-k}{\rho}_m^{\otimes k}\otimes {\rho}_l\leq {\rho}_{mk+l}\leq \eta^{k}{\rho}_m^{\otimes k}\otimes {\rho}_l. \label{Lett_eq_factorization}
\end{equation}
A trivial example is an i.i.d. sequence, with the constant $\eta=1$. 

Gibbs states of translation-invariant local Hamiltonians on a one-dimensional spin chain also satisfy the factorization property. 
As mentioned in Ref.~\cite{alhambra_quantum_2023}, the factorization property of Gibbs states can be viewed as a means of decomposing Gibbs states into a product of smaller components. 
Due to the non-commutativity of the local terms, approximating $e^{-\beta H_{n+m}}$ using $e^{-\beta H_n}$ and $e^{-\beta H_m}$ is non-trivial. 
For Gibbs states, the constant $\eta$ arises as the cost of cutting the interaction between blocks. 
See Ref.~\cite{hiai_large_2007} for its derivation (See also Appendix~\ref{subsec:Set_of_Gibbs_states_and_uniform_factorization_property}). 

Even though the factorization property allows us to reduce the analysis of correlated states to that of the corresponding i.i.d. states, a subtle problem remains: for unknown inputs, the constant $\eta$ in Eq.~\eqref{Lett_eq_factorization} might be arbitrarily large.
This prevents us from guaranteeing the performance of work extraction for any input.
To address this problem, we extend the concept of factorization.
\begin{defn}
A set $\Omega$ of sequences of states has the \textit{uniform factorization property} if there exists a constant $\eta_{\Omega}\geq 1$ such that every $\widehat{P}\in\Omega$ satisfies the factorization property with $\eta=\eta_{\Omega}$.
\end{defn}
One can easily see that the set of all i.i.d. states has this property with $\eta_{\Omega}=1$.

Interestingly, our analysis reveals that the set of Gibbs states $\Omega_{r, K}$ with bounded interaction range and strength is uniformly factorized. 
This is because the constant $\eta$ of each Gibbs state is bounded by a function of only the range and strength of its interaction, and hence by a constant depending only on $r$ and $K$.
See Lemma~\ref{lem:the_set_satisfies_uniform_factorization} in Appendix~\ref{subsec:Set_of_Gibbs_states_and_uniform_factorization_property} for details.
This implies that we can analyze the set of Gibbs states by reducing it to the i.i.d. states with uniform overhead.

Due to this uniform factorization property, what we need is a way to handle unknown i.i.d. states. 
For this purpose, techniques from quantum hypothesis testing, especially in dealing with composite hypotheses, are useful. 
 
Suppose that a state is drawn from one of two sets $P$ and $Q$, and we guess which by performing a test $\{{M}, {I}-{M}\}$ with $0\leq{M}\leq{I}$, where ${M}$ corresponds to guessing $P$ and ${I}-{M}$ to guessing $Q$.
For the test $\{{M}, {I}-{M}\}$, the worst-case type-I and type-II error probabilities are defined as $\alpha(P,{M})\coloneqq \sup_{{\rho}\in P}\Tr[{\rho}({I}-{M})]$ and  $\beta(Q,{M})\coloneqq \sup_{{\sigma}\in Q}\Tr[{\sigma}{M}]$. 
The asymmetric setting of minimizing the type-II error while keeping the type-I error at most $\varepsilon \in (0,1)$ defines the \textit{hypothesis-testing divergence}
\begin{equation}
    D_{H}^\varepsilon(P\|Q)\coloneqq -\log\inf_{0\leq {M}\leq{I}}\{\beta(Q,{M})\ | \ \alpha(P,{M})\leq\varepsilon\}. \label{Lett_eq_Composite_hypothesis_testing_divergence}
\end{equation}

Hayashi and Ito~\cite{hayashi_entanglement_2025} analyzed the error exponent of the hypothesis testing task of discriminating between the set $P^{\rm iid}_n:=\left\{\rho^{\otimes n}~|~\rho\in P\right\}$ of i.i.d. states and an i.i.d. state $\sigma^{\otimes n}$. 
They showed that, under an exponential constraint on the type-I error, the type-II error decays exponentially, with its exponent governed by the sandwiched $\alpha$-Rényi relative entropy, which leads to the quantum Sanov's theorem~\cite{bjelakovic_quantum_2005, notzel_hypothesis_2014}
\begin{equation}
    \lim_{n\to\infty}\frac{1}{n}D_{H}^\varepsilon(P^{\rm iid}_n\|\sigma^{\otimes n})=\min_{\rho\in P}D(\rho\|\sigma),~~\forall\varepsilon\in(0,1).
\end{equation}
The projection they constructed, which we call the \textit{Hayashi--Ito projection}, turns out to be useful for constructing the universal work extraction protocols (see also Appendix~\ref{subsec:review_of_Hayashi_Ito_projection}). 

We now describe the construction of the protocol. 
Our strategy is to estimate the Helmholtz free energy of the input state and prepare the battery in the corresponding energy eigenstate.
This measure-and-prepare protocol must satisfy two requirements simultaneously.
First, the fidelity between the final state of the battery and the target energy eigenstate must approach unity.
Second, the extracted work per site must converge to the relative entropy rate.

To this end, we construct a measurement $\{M_{n,j}^{\delta}\}_{j=0}^{J}$ using the Hayashi--Ito projections (see Appendix~\ref{subsec:construction_of_the_protocol}).
Each measurement operator $M_{n,j}^{\delta}$ distinguishes the thermal state of the system from input Gibbs states whose relative entropy rates lie in the interval $[j\delta,(j+1)\delta)$.
Here, $\delta>0$ determines the resolution of the work extraction protocol.
The resulting measure-and-prepare channel is given by
\begin{equation}
    \Lambda_{n}^{\delta}(\cdot)
    =\sum_{j=0}^{J}
    \Tr\big[M_{n,j}^{\delta}\cdot\big]
    \ket{j}\!\bra{j},
\end{equation}
where $\ket{j}$ denotes an energy eigenstate of the battery system. 
We take the Hamiltonian of the battery system so that the overall map is Gibbs-preserving as follows:
\begin{equation}
    {H}_{n}^{X}=\sum_{j=0}^{J}\frac{1}{\beta}\log\frac{1}{\Tr\big[{M}_{n,j}^{\delta}{\sigma}_n^{\Phi}\big]}\ket{j}\!\bra{j}.   
\end{equation}

The key insight is that the two types of error in quantum hypothesis testing govern two distinct aspects of work extraction. The type-I error determines the reliability of work extraction, while the type-II error exponent determines the amount of extractable work.
The refined analysis of the quantum Sanov theorem in Ref.~\cite{hayashi_entanglement_2025} allows us to satisfy both requirements simultaneously, and thus gives the universal work extraction protocol.

Our construction builds on the alternative work extraction protocol in Appendix~C of Ref.~\cite{watanabe_universal_2026}, which succeeds for almost all i.i.d. states.
By constructing the family of measurements differently, our protocol succeeds for every input state in the class of i.i.d. states and Gibbs states considered here.


\paragraph{Quantum Sanov's theorem for Gibbs states.}\,---\,
The uniform factorization property of the set of Gibbs states played an important role in our work extraction protocol. 
Interestingly, this property also yields a new result on hypothesis testing in its own right: we obtain an extended version of quantum Sanov's theorem for Gibbs states (see Appendix~\ref{sec:CompositeGibbsSteinLemma} for the proof).
\begin{thm}\label{Lett_thm_composite_Gibbs_Stein_Lemma}  
    Let $\mI \subset \mI_{r,K}$ be a nonempty closed set of interactions, and let $\Omega_n\coloneqq\{{\rho}_n^{\Psi}\mid\Psi\in\mI\}$.
    For any $\varepsilon\in (0,1)$, 
    \begin{equation}
        \lim_{n\to\infty}\frac{1}{n}D_H^{\varepsilon}(\Omega_n\|{\sigma}_n^{\Phi})=\min_{\Psi\in{\mI}}D^{\infty}(\widehat{P}^{\Psi}\|\widehat{\Sigma}^{\Phi}).  
    \end{equation}
\end{thm}
Composite hypotheses involving correlated states are known to be challenging, as highlighted in the series of works on the so-called ``generalized quantum Stein's lemma''~\cite{brandao_generalization_2010, berta_gap_2023, hayashi_generalized_2025, lami_solution_2025}, in which the alternative hypothesis is a set of correlated states. 
Our result shows that, even though correlations are present in both the composite null hypothesis and the alternative hypothesis, the reduction by the uniform factorization property established in our work gives the quantum Sanov's theorem for correlated quantum states.

Moreover, the factorization property extends the generalized quantum Sanov theorem~\cite{Lami_2026_Asymptotic_quantification_of_entanglement_with_a_single_copy} to correlated alternative hypotheses.  See Appendix~\ref{sec:generalized_quantum_Sanov_with_factorization} for the details.

A uniform bound on the interaction range is essential for Theorem~\ref{Lett_thm_composite_Gibbs_Stein_Lemma}.
In Appendix~\ref{subsec:gibbs_counterexamples}, we construct a family of ergodic Gibbs states with unbounded interaction ranges for which the theorem fails.
This counterexample complements the result of Ref.~\cite{bjelakovic_typical_2008} on the \textit{relaxed} error exponent~\cite{mosonyi_error_2022}.
While the standard exponent requires the type-I error to vanish uniformly over all states in the composite null hypothesis, the relaxed exponent requires only pointwise convergence to zero.
Reference~\cite{bjelakovic_typical_2008} showed that the relaxed exponent equals the infimum of the relative entropy rates over all states in the null hypothesis.
To the best of our knowledge, our counterexample provides the first separation between the standard and relaxed exponents for a composite null hypothesis consisting of quantum states.

We remark that the quantum Sanov's theorem presented above is also important in terms of the thermodynamic task of \textit{black box work extraction}, which concerns the worst-case extractable work over all candidates~\cite{watanabe_black_2024}.
These results quantify the performance of the work extraction from a different angle.

\paragraph{Conclusion.}\,---\,
In this work, we considered asymptotic work extraction from unknown correlated states. 
We constructed a universal protocol that optimally extracts work without knowledge of the Gibbs states in many-body settings.
The key technique for designing our protocol is to use insights from hypothesis testing, together with the uniform factorization property of the set of Gibbs states.  
As a by-product, we derived a new quantum Sanov's theorem for Gibbs states. 

Our work shows that, even for states with complicated correlations, the lack of information does not affect the optimal work rate, once the states have a Gibbs structure with bounded interaction range and strength.  
One important direction is to investigate other classes of non-i.i.d. states. 
Another interesting direction is to characterize the asymptotic conversion rate from unknown correlated initial states to the desired correlated states in a many-body system. 
The techniques developed here to overcome correlations in the state-agnostic setting may also help other quantum information tasks go beyond the i.i.d.\ setting without access to an input description.

\paragraph{Acknowledgments.}\,---\, 
The authors are grateful to Milan Mosonyi, Takahiro Sagawa, Kohtaro Kato, and Yoshiko Ogata for valuable discussions. 
This work was supported by JSPS KAKENHI Grant Nos.\ 24K16975, 25K00924, 26H02015, 26KJ0965, the Japan Science and Technology Agency (JST) CREST Grant No.\ JPMJCR23I3, NEXUS Grant Number JPMJNX26C2, RIKEN iTHEMS, RIKEN Pioneering Project `Mathematical foundation of quantum information' (PI Yasuyuki Kawahigashi), and the World-Leading Innovative Graduate Study Program for Advanced Basic Science Course (WINGS-ABC) at the University of Tokyo. 
Part of the discussion of this work took place at the YITP workshop YITP-W-26-07. 

\paragraph{Disclosure of AI use.}\,---\,
ChatGPT 6 Astra helped construct the universal work extraction protocol and proposed the counterexample in Appendix~\ref{sec:ergodic_counterexample}.
Claude Opus 5.5, ChatGPT 5.6 Sol, and ChatGPT 6 Astra were used to search the literature, assist in preparing the proofs, check for errors, and improve the writing.
The authors have carefully reviewed the manuscript and take full responsibility for its content and any remaining errors.


\let\oldaddcontentsline\addcontentsline
\renewcommand{\addcontentsline}[3]{}

\bibliographystyle{apsrmp4-2}
\bibliography{myref}

\let\addcontentsline\oldaddcontentsline


\clearpage
\newgeometry{hmargin=1.2in,vmargin=0.8in}

\widetext

\appendix

\setcounter{thm}{0}
\renewcommand{\thethm}{S.\arabic{thm}}
\setcounter{figure}{0}
\renewcommand{\thefigure}{S.\arabic{figure}}

\begin{center}
{\large \bf Appendices}
\end{center}

\tableofcontents

\section{Overview}
Determining the limit of extractable work is a fundamental problem in thermodynamics. 
Recent advances in quantum information theory allow us to study this problem in the quantum regime from an information-theoretic perspective. 
For i.i.d.\ states $\rho^{\otimes n}$, the optimal extractable work per copy is $\beta^{-1}D(\rho\|\sigma)$, where $\sigma$ is the thermal state of the system~\cite{brandao_resource_2013, Gour_role_2022}. 
Subsequent works asked whether this optimal work requires knowledge of $\rho$~\cite{safranek_work_2023, watanabe_black_2024, watanabe_universal_2026, lumbreras2025quantumstateagnosticworkextraction, faist2026universalthermodynamicimplementationprocess, biswas2026unknowndesiredtransformingunknown}, and showed that it does not~\cite{watanabe_universal_2026, faist2026universalthermodynamicimplementationprocess}. 
Another line of research considered many-body systems and showed that the optimal work rate from an ergodic state is given by the relative entropy rate between the state and the thermal state~\cite{faist_macroscopic_2019, sagawa_asymptotic_2021, sagawa_entropy_2022}, assuming that the state is known. 

In this work, we investigate the limit of extractable work without assuming knowledge of the state and also consider interactions in many-body systems. 
This is a challenging task: not only is the input unknown, but interactions also correlate the state.  
Due to the correlation, neither the input nor the thermal state is permutation invariant, and Schur--Weyl duality, the standard tool for unknown i.i.d.\ states, cannot be applied directly.

We overcome these difficulties by introducing the concept of the uniform factorization property and proving that the set of Gibbs states with bounded interaction range/strength has this property: every candidate Gibbs state is bounded above and below by a tensor product of its block states, at a cost that grows with the number of blocks but is shared by all candidates.
This reduces the problem to unknown i.i.d.\ states of blocks and enables us to apply the information-theoretical techniques. 
In particular, we use the Hayashi--Ito projection~\cite{hayashi_entanglement_2025}, which discriminates a set of i.i.d.\ states from a fixed i.i.d.\ state without knowing which state in the set is given. \\

In Appendix~\ref{sec:Preliminaries}, we introduce Gibbs states of translation-invariant local Hamiltonians, along with the entropic quantities used to evaluate our protocol.
After reviewing work extraction from known correlated states in Appendix~\ref{subsec:state-aware_work_extraction}, we prove that the set of Gibbs states has the uniform factorization property in Appendix~\ref{sec:factorization}.
Then we present our work extraction protocol in Appendix~\ref{sec:universal_work_extraction}, starting with the preparation of the Hayashi--Ito projection, a core building block of our measure-and-prepare strategy.

In the course of our study of work extraction from unknown correlated states, we also investigate composite hypothesis testing.
In this information-theoretic task, we discriminate a set of correlated states from the thermal state.
Our motivation is its close relation to black box work extraction~\cite{watanabe_black_2024}, in which one seeks the worst-case amount of work over all candidate inputs.
In Appendix~\ref{sec:CompositeGibbsSteinLemma}, we show that a quantum Sanov's theorem holds between a set of Gibbs states and the thermal state.
This result is a by-product of our analysis of the protocol.
We then ask whether it holds for more general correlated states, such as ergodic states.
In Appendix~\ref{sec:ergodic_counterexample}, we present a set of ergodic states for which the composite Stein's lemma fails.
Finally, in Appendix~\ref{sec:generalized_quantum_Sanov_with_factorization}, we extend the generalized quantum Sanov theorem, which concerns discriminating the set of separable states from a fixed state, to the case where the fixed state is correlated and has the factorization property.


\section{Preliminaries}\label{sec:Preliminaries}
In this section, we review several properties of entropic quantities, namely the Petz/sandwiched $\alpha$-Rényi relative entropies, and show that some of these properties are inherited by their regularized asymptotic counterparts. 
These properties are necessary for evaluating our protocol in Appendix~\ref{sec:universal_work_extraction}, as we use an information-theoretic approach to work extraction. 
We also define the Gibbs states, which are the main target of our work extraction protocol, in Appendix~\ref{subsec:Gibbs_states}. 
Using the lemmas mentioned in Appendix~\ref{subsec:asymptotic_quantities}, we see that the Petz/sandwiched $\alpha$-Rényi relative entropy rates between two Gibbs states are continuous at $\alpha=1$. 
The Gibbs states having this nice property are needed for our work extraction protocol, as we will mention in Appendix~\ref{subsec:when_the_unknown_input_satisfies_the_uniform_fact}.\\

Throughout this work, we consider a finite-dimensional Hilbert space. We denote the set of linear maps on a Hilbert space $\mH$ as $\mL(\mH)$.
Let $\mD(\mH)=\{{\rho}\in\mL(\mH)~|~{\rho}\geq 0, \Tr{\rho}=1\}, ~\mP(\mH)=\{{X}\in\mL(\mH)~|~{X}\geq 0\}$ denote the set of quantum states and positive semidefinite matrices on a Hilbert space $\mH$, respectively. 
Let $d\coloneqq \text{dim}\mathcal{H}$, and denote the identity operator on $\mH$ as ${I}$. 
Moreover, we denote the set of quantum channels from $\mD(\mH_A)$ to $\mD(\mH_B)$ as ${\rm CPTP(\mH_A\to \mH_B)}$.
We denote the trace norm and the operator norm by $\|\cdot\|_1$, $\|\cdot\|_\infty$, respectively. 
The (square) fidelity $F({\rho},{\sigma})$ between two states is defined as $F({\rho},{\sigma})\coloneqq \|\sqrt{{\rho}}\sqrt{{\sigma}}\|_1^2$. 

\subsection{Divergences and quantum hypothesis testing}
For ${\rho},{\sigma}\in\mP(\mH)$, let
\begin{equation}
    \widebar{Q}_\alpha({\rho}\|{\sigma})\coloneqq \begin{cases}
    \Tr\big[{\rho}^\alpha{\sigma}^{1-\alpha}\big]~~&\mbox{ if }0\leq \alpha\leq 1\lor\supp({\rho})\subset\supp({\sigma}),\\
    +\infty~~&\mbox{otherwise},
\end{cases}
\end{equation}
and 
\begin{equation}
    \widetilde{Q}_\alpha({\rho}\|{\sigma})\coloneqq 
    \begin{cases}
         \Tr\Big[\Big({\sigma}^{\frac{1-\alpha}{2\alpha}}{\rho}{\sigma}^{\frac{1-\alpha}{2\alpha}}\Big)^{\alpha}\Big]~~&\mbox{ if }0<\alpha\leq 1\lor\supp({\rho})\subset\supp({\sigma}),\\
        +\infty~~&\mbox{otherwise}.
    \end{cases}
\end{equation}
Moreover, we define $\widetilde{Q}_0$ as the limit of $\widetilde{Q}_\alpha$ for $\alpha\searrow 0$. 
Then define
\begin{equation}
    \widebar{\psi}(\alpha |{\rho}\|{\sigma})\coloneqq \log\widebar{Q}_\alpha({\rho}\|{\sigma}),
    \quad 
    \widetilde{\psi}(\alpha |{\rho}\|{\sigma})\coloneqq \log\widetilde{Q}_\alpha({\rho}\|{\sigma}). 
\end{equation}

The Petz $\alpha$-Rényi relative entropy $\widebar{D}_\alpha({\rho}\|{\sigma})$  and the sandwiched $\alpha$-Rényi relative entropy $\widetilde{D}_\alpha({\rho}\|{\sigma})$ for the parameter $\alpha\in[0,+\infty)\setminus \{1\}$ are defined for ${\rho},{\sigma}\in \mP(\mH)$ as 
\begin{equation}
\widebar{D}_\alpha({\rho}\|{\sigma})\coloneqq
    \frac{1}{\alpha-1}\widebar{\psi}(\alpha |{\rho}\|{\sigma})-\frac{1}{\alpha-1}\log\Tr{\rho}, 
\end{equation}

\begin{equation}
\widetilde{D}_\alpha({\rho}\|{\sigma})\coloneqq
    \frac{1}{\alpha-1}\widetilde{\psi}(\alpha |{\rho}\|{\sigma})-\frac{1}{\alpha-1}\log\Tr{\rho}. 
\end{equation}

Umegaki relative entropy is defined as 
\begin{equation}
D({\rho}\|{\sigma})\coloneqq
\begin{cases}
    \Tr[{\rho}\log {\rho}-{\rho}\log {\sigma}]/\Tr[{\rho}],~~&\mbox{ if }\supp({\rho})\subset\supp({\sigma}),\\
    +\infty~~&\mbox{otherwise},
\end{cases}
\end{equation}
which is also obtained as the limit: 
\begin{equation}
\lim_{\alpha\to 1}\widebar{D}_\alpha({\rho}\|{\sigma})=\lim_{\alpha\to 1}\widetilde{D}_\alpha({\rho}\|{\sigma})=D({\rho}\|{\sigma}). \label{eq:Petz_Sandwiched_KL_limit}
\end{equation}
From this we define $\widebar{D}_1({\rho}\|{\sigma})\coloneqq D({\rho}\|{\sigma})$, 
$\widetilde{D}_1({\rho}\|{\sigma})\coloneqq D({\rho}\|{\sigma})$. 

The following properties are also known. 
\begin{myprop}[{\cite[Corollary 4.13, Corollary 4.21]{tomamichel_quantum_2016}}]\label{prop:Renyi_convexity_monotonicity}
    Suppose ${\rho},{\sigma}\in \mP(\mH)$, $\supp({\rho})\subset\supp({\sigma})$. 
    Then $\alpha\mapsto\widebar{\psi}(\alpha |{\rho}\|{\sigma})$, $\alpha\mapsto\widetilde{\psi}(\alpha |{\rho}\|{\sigma})$ are convex functions, 
    and $\alpha\mapsto\widebar{D}_{\alpha}({\rho}\|{\sigma})$, $\alpha\mapsto\widetilde{D}_{\alpha}({\rho}\|{\sigma})$ are both monotonically increasing for $\alpha\geq  0$. 
\end{myprop}

These relative entropies satisfy the \emph{data-processing inequality}, a fundamental property that implies one can discriminate between two states no better after undergoing the same physical process: 
For any ${\rho},{\sigma}\in\mP(\mH)$ and for any $\Lambda \in {\rm CPTP}(\mH\to \mH')$, it holds that
\begin{align}
\widebar{D}_\alpha({\rho}\|{\sigma})&\geq \widebar{D}_\alpha(\Lambda({\rho})\|\Lambda({\sigma}))~~\forall \alpha\in[0,2],\\
\widetilde{D}_\alpha({\rho}\|{\sigma})&\geq \widetilde{D}_\alpha(\Lambda({\rho})\|\Lambda({\sigma}))~~\forall \alpha\in\left[1/2,\infty\right),\\
D({\rho}\|{\sigma})&\geq D(\Lambda({\rho})\|\Lambda({\sigma})).
\end{align}

Also, the following relation between the Petz $\alpha$-Rényi relative entropy and the sandwiched $\alpha$-Rényi relative entropy is known:
\begin{myprop}[{\cite{tomamichel_quantum_2016},\cite[Corollary 2.3]{iten_pretty_2017}}]\label{prop:relation_btw_Petz_Sandwiched}
    For all $\alpha\in[0,\infty)$, 
    \begin{equation}
        \widetilde{D}_\alpha({\rho}\|{\sigma})\leq \widebar{D}_\alpha({\rho}\|{\sigma}). 
    \end{equation}
    Furthermore, for $\alpha\in[0,1]$, 
    \begin{equation}
        \alpha\widebar{D}_\alpha({\rho}\|{\sigma})+(1-\alpha)(\log\Tr{\rho}-\log\Tr{\sigma})\leq \widetilde{D}_\alpha({\rho}\|{\sigma}). 
    \end{equation}
\end{myprop}

We now review standard notions in the information-theoretic task of quantum hypothesis testing, especially composite hypothesis testing. 
This is the task of discriminating between two sets of quantum states, namely  $\Omega,\Gamma\subset\mD(\mH)$. 
Suppose that we are given a quantum state ${\rho}$ from either of the sets $\Omega$ and $\Gamma$, and our goal is to guess from which set the state ${\rho}$ is actually given by performing a test described by the POVM $\{{M}, {I}-{M} \}$, where $0\leq{M}\leq{I}$. 
Here, ${M}$ represents the measurement outcome corresponding to the guess that the given state is from $\Omega$, and ${I}-{M}$ represents the guess that the given state is from $\Gamma$. 
For a test $\{{M}, {I}-{M}\}$, the probabilities of type I error $\alpha(\Omega,{M})$ and type II error $\beta(\Gamma,{M})$ are defined as 
\begin{equation}
    \alpha(\Omega,{M})\coloneqq \sup_{{\rho}\in\Omega}\Tr[{\rho}({I}-{M})], \quad \beta(\Gamma,{M})\coloneqq \sup_{{\sigma}\in\Gamma}\Tr[{\sigma}{M}]. 
\end{equation}
We then consider the asymmetric setting, where we minimize the type-II error while keeping the type-I error at most $\varepsilon \in (0,1)$. 
The composite hypothesis-testing divergence is then defined as
\begin{equation}
    D_{H}^\varepsilon(\Omega\|\Gamma)\coloneqq -\log\inf_{\substack{0\leq {M}\leq{I}\\ \alpha(\Omega,{M})\leq\varepsilon}}\beta(\Gamma,{M}). \label{eq:Composite_hypothesis_testing_divergence}
\end{equation}
When $\Omega=\{{\rho}\}$ and $\Gamma=\{{\sigma}\}$ are singletons, we write $D_H^{\varepsilon}({\rho}\|{\sigma})$ instead of $D_H^{\varepsilon}(\{{\rho}\}\|\{{\sigma}\})$.

\subsection{Asymptotic quantities}\label{subsec:asymptotic_quantities}

We consider a spatially one-dimensional system on the lattice $\mathbb{Z}$. 
To each site $i\in\mathbb{Z}$, we assign a copy of $\mH$, denoted $\mH_i$, which is a finite-dimensional Hilbert space, such that all sites are isomorphic. 
For a bounded region $\Lambda\subset \mathbb{Z}$, we define $\mathcal{H}_\Lambda\coloneqq \bigotimes_{i\in\Lambda}\mathcal{H}_i$. 
In particular, we denote $\mH_n\coloneqq \mH_{[1,n]}$. 
For a bounded region $\Lambda\subset \mathbb{Z}$, we denote a density operator whose support is $\Lambda$ by ${\rho}_{\Lambda}$, i.e. ${\rho}_{\Lambda}\in\mD(\mH_{\Lambda})$.  
We especially denote ${\rho}_n\coloneqq {\rho}_{[1,n]}\in\mD(\mH_n)$. 
We denote the identity operator on $\mH_n$ as ${I}_n$. 

We use the notation
\begin{equation}
    \widehat{P}=\{{\rho}_n\}_{n=1}^\infty, \quad \widehat{{\Sigma}}=\{{\sigma}_n\}_{n=1}^\infty
\end{equation}
to represent sequences of states. 
We here assume that
\begin{equation}
    \supp{\rho}_n\subset\supp{\sigma}_n, \quad\forall n\in\mathbb{N}.
\end{equation}

We define the asymptotic $\alpha$-Rényi quantities for $\alpha\in[0,\infty)$ as
\begin{equation}
    \widebar{\psi}^{\infty}(\alpha |\widehat{P}\|\widehat{\Sigma})\coloneqq \limsup_{n\to\infty}\frac{1}{n}\widebar{\psi}(\alpha |{\rho}_n\|{\sigma}_n), \quad \widetilde{\psi}^{\infty}(\alpha |\widehat{P}\|\widehat{\Sigma})\coloneqq \limsup_{n\to\infty}\frac{1}{n}\widetilde{\psi}(\alpha |{\rho}_n\|{\sigma}_n)
\end{equation}
and the Petz/sandwiched $\alpha$-Rényi divergence rate for parameter $\alpha\in[0,+\infty)\setminus \{1\}$ as
\begin{equation}
    \widebar{D}^{\infty}_{\alpha}(\widehat{P}\|\widehat{\Sigma})\coloneqq\frac{1}{\alpha-1} \widebar{\psi}^{\infty}(\alpha |\widehat{P}\|\widehat{\Sigma}),\quad
  \widetilde{D}^{\infty}_{\alpha}(\widehat{P}\|\widehat{\Sigma})\coloneqq\frac{1}{\alpha-1}\widetilde{\psi}^{\infty}(\alpha |\widehat{P}\|\widehat{\Sigma}).   \label{eq:Petz/sandwiched_alpha-Rényi_divergence_rate}
\end{equation} 
We also define the asymptotic relative entropy rate as
\begin{equation}
    D^{\infty}(\widehat{P}\|\widehat{{\Sigma}})\coloneqq \limsup_{n\to\infty}\frac{1}{n}D({\rho}_n\|{\sigma}_n). 
\end{equation}

\begin{myrem}
    We note that, in contrast to the single-copy case~\eqref{eq:Petz_Sandwiched_KL_limit}, the rates $\widebar{D}^{\infty}_{\alpha}(\widehat{P}\|\widehat{\Sigma})$ and $\widetilde{D}^{\infty}_{\alpha}(\widehat{P}\|\widehat{\Sigma})$ need not converge to $D^{\infty}(\widehat{P}\|\widehat{\Sigma})$ as $\alpha\to1$.
\end{myrem}

Properties parallel to Proposition~\ref{prop:Renyi_convexity_monotonicity}, Proposition~\ref{prop:relation_btw_Petz_Sandwiched} hold. 
\begin{myprop}\label{prop:rate_convexity_monotonicity}
    For $\alpha\in [0,\infty)$, $\alpha\mapsto \widebar{\psi}^{\infty}(\alpha |\widehat{P}\|\widehat{\Sigma})$, $\alpha\mapsto \widetilde{\psi}^{\infty}(\alpha |\widehat{P}\|\widehat{\Sigma})$ are convex, 
    and for $\alpha\in [0,1)\cup(1,\infty)$,  $\alpha\mapsto \widebar{D}^{\infty}_{\alpha}(\widehat{P}\|\widehat{\Sigma})$, $\alpha\mapsto  \widetilde{D}^{\infty}_{\alpha}(\widehat{P}\|\widehat{\Sigma})$ are monotone increasing. 
    Moreover, for $0\leq\alpha<1<\gamma$, 
    \begin{equation}
        \widebar{D}^{\infty}_{\alpha}(\widehat{P}\|\widehat{\Sigma})\leq D^{\infty}(\widehat{P}\|\widehat{\Sigma})\leq \widebar{D}^{\infty}_{\gamma}(\widehat{P}\|\widehat{\Sigma}),\qquad
        \widetilde{D}^{\infty}_{\alpha}(\widehat{P}\|\widehat{\Sigma})\leq D^{\infty}(\widehat{P}\|\widehat{\Sigma})\leq \widetilde{D}^{\infty}_{\gamma}(\widehat{P}\|\widehat{\Sigma}). 
        \label{eq:rate_monotonicity_across_1}
    \end{equation}
\end{myprop}

\begin{proof}
    For the case $\alpha>1$,  Ref.~{\cite[Lemma III.8]{mosonyi_two_2015}} proved the proposition. 
    We generalize it for the $\alpha\in [0,\infty)$ case in a similar manner. 
    
    The convexity follows because $\widebar{\psi}^{\infty}$ and $\widetilde{\psi}^{\infty}$ are limsups of convex functions (Proposition~\ref{prop:Renyi_convexity_monotonicity}). 
    
    For the monotonicity, note that the sign of $\alpha-1$ turns the limsup in the definition of $\widebar{\psi}^{\infty}(\alpha |\widehat{P}\|\widehat{\Sigma})$ into a liminf for $\alpha<1$: 
    \begin{equation}
        \widebar{D}^{\infty}_{\alpha}(\widehat{P}\|\widehat{\Sigma})=\liminf_{n\to\infty}\frac{1}{n}\widebar{D}_{\alpha}({\rho}_n\|{\sigma}_n)\quad(\alpha<1),\qquad
        \widebar{D}^{\infty}_{\alpha}(\widehat{P}\|\widehat{\Sigma})=\limsup_{n\to\infty}\frac{1}{n}\widebar{D}_{\alpha}({\rho}_n\|{\sigma}_n)\quad(\alpha>1).
    \end{equation}
    By Proposition~\ref{prop:Renyi_convexity_monotonicity}, $\widebar{D}_{\alpha}({\rho}_n\|{\sigma}_n)\leq \widebar{D}_{\alpha'}({\rho}_n\|{\sigma}_n)$ holds for every $n$ and $0\leq\alpha\leq\alpha'$. 
    Taking the liminf (resp.\ limsup) of both sides gives the monotonicity on $[0,1)$ (resp.\ $(1,\infty)$). 
    For $0\leq\alpha<1<\gamma$, applying the same inequality to the pairs $(\alpha,1)$ and $(1,\gamma)$, we obtain
    \begin{align}
        \widebar{D}^{\infty}_{\alpha}(\widehat{P}\|\widehat{\Sigma})
        &=\liminf_{n\to\infty}\frac{1}{n}\widebar{D}_{\alpha}({\rho}_n\|{\sigma}_n)\\
        &\leq\liminf_{n\to\infty}\frac{1}{n}D({\rho}_n\|{\sigma}_n)\\
        &\leq D^{\infty}(\widehat{P}\|\widehat{\Sigma})\\
        &\leq\limsup_{n\to\infty}\frac{1}{n}\widebar{D}_{\gamma}({\rho}_n\|{\sigma}_n)
        =\widebar{D}^{\infty}_{\gamma}(\widehat{P}\|\widehat{\Sigma}). 
    \end{align}
    The same argument applies to the sandwiched rates. 
\end{proof}

\begin{myprop}\label{prop:relation_btw_PetzRate_SandwichedRate}
    For all $\alpha\in[0,1)\cup(1,\infty)$, 
    \begin{equation}
        \widetilde{D}^\infty_\alpha(\widehat{P}\|\widehat{\Sigma})\leq \widebar{D}^{\infty}_\alpha(\widehat{P}\|\widehat{\Sigma}). 
    \end{equation}
    Furthermore, for $\alpha\in[0,1)$, 
    \begin{equation}
        \alpha\widebar{D}^{\infty}_\alpha(\widehat{P}\|\widehat{\Sigma})\leq \widetilde{D}^{\infty}_\alpha(\widehat{P}\|\widehat{\Sigma}). 
    \end{equation}
\end{myprop}
\begin{proof}
    Dividing the inequalities in Proposition~\ref{prop:relation_btw_Petz_Sandwiched} by $n$ and taking the limsup for $\alpha>1$ or the liminf for $0\leq\alpha<1$ yields the result. 
\end{proof}

\subsection{Gibbs states on a one-dimensional spin chain and their properties}\label{subsec:Gibbs_states}
In this subsection, we review several properties of Gibbs states of translation-invariant local interactions on a one-dimensional spin chain.

We show that, even though the Petz/Sandwiched $\alpha$-Rényi relative entropy rates for general sequences of states are not guaranteed to be continuous at $\alpha=1$, the divergence between two Gibbs states is continuous at $\alpha=1$, a result that follows from the analyticity of the moment generating function established in Ref.~\cite{jaksic_quantum_2012}. 
Due to this property and the uniform factorization property of the Gibbs states that we will discuss in Appendix~\ref{sec:factorization}, our universal work extraction protocol works (see Theorem~\ref{Thm:generalcondition_unv_work_extraction}). 
We also discuss their relation to the KMS~state, or the \textit{global Gibbs state}, to connect our setting with the results originally established for KMS~states in statistical mechanics. \\

We denote the set of operators that act on $\mathcal{H}_i$ by $\mathscr{A}_i$. 
For a bounded region $\Lambda\subset \mathbb{Z}$, we define $\mathscr{A}_\Lambda \coloneqq\bigotimes_{i\in\Lambda}\mathscr{A}_i$. 
We also express the set of self-adjoint operators on a bounded region as $\mathscr{A}_{\Lambda}^{\text{sa}}\subset \mathscr{A}_{\Lambda}$. 
Define the shift operator $T_i$ as a superoperator that maps any local operator ${A}_j$ whose support is $j\in\mathbb{Z}$ to the same operator at the site $j+i\in\mathbb{Z}$, i.e., $T_i({A}_j)={A}_{j+i}$, where we regard $i\in\mathbb{Z}$ as a 1-dimensional vector with the standard addition for such vectors. \\

Fix $r\in\mathbb{Z}_{\geq 0}$.
As in the main text, a \textit{translation-invariant local interaction} of range at most $r$ is a tuple $\Phi=\{{\Phi}_j\}_{j=0}^{r}$ with ${\Phi}_j\in\mathscr{A}_{[0,j]}^{\text{sa}}$.
The set $\mathcal{V}_r$ of such tuples is a finite-dimensional real vector space, which we equip with the norm
\begin{equation}
    \|\Phi\|\coloneqq\sum_{j=0}^{r}\|{\Phi}_j\|_\infty \label{eq:interaction_norm}
\end{equation}
and the topology induced by it.
For $r\leq r'$, we regard $\mathcal{V}_r\subset\mathcal{V}_{r'}$ by setting ${\Phi}_j=0$ for $j>r$, which preserves the norm.
We denote the interaction range by $r_{\Phi}\coloneqq\max\{j \mid {\Phi}_j\neq 0\}$.
The (truncated) Hamiltonian on $n$ sites is
\begin{equation}
    {H}_n^{\Phi}= \sum_{j=0}^{r}\sum_{k:k+j\leq n}{\Phi}_{j,n,k}, \qquad {\Phi}_{j,n,k}\coloneqq \big(\otimes_{i=1}^{k-1}{I}\big)\otimes {\Phi}_j\otimes \big(\otimes_{i=k+j+1}^{n}{I}\big).
\end{equation}

We define the corresponding (truncated) Gibbs state on $n$ sites as 
\begin{equation}
    {\sigma}_{n}^{\Phi}\coloneqq \frac{e^{-{H}_n^\Phi}}{\Tr e^{- {H}_n^\Phi}}.  
\end{equation}
Here, the inverse temperature $\beta$ is absorbed into the interaction.
We also define ${\sigma}_{[l,m]}^{\Phi}$ in the same way.  
We denote the sequence $\{{\sigma}_{n}^{\Phi}\}_{n=1}^\infty$ by $\widehat{\Sigma}^{\Phi}$.  

For a real number $K\geq 0$, we define the set of translation-invariant local interactions with range at most $r$ and strength at most $K$, and the set of the corresponding sequences of Gibbs states, as
\begin{equation}
    \mI_{r,K}\coloneqq \{\Psi\in\mathcal{V}_r \ | \ \|\Psi\|\leq K\}, \qquad
    \Omega_{r,K}\coloneqq\{\widehat{P}^{\Psi} \ | \ \Psi\in\mI_{r,K}\}.
\end{equation}
Since $\mI_{r, K}$ is a closed ball in the finite-dimensional normed space $\mathcal{V}_r$, it is compact and convex, and hence connected.\\

Notably, it was proven in Refs.~\cite{jaksic_quantum_2012, ogata_large_2010} that the Petz $\alpha$-Rényi rate quantity between Gibbs states $\widebar{\psi}^{\infty}(\alpha |\widehat{P}^{\Psi}\|\widehat{\Sigma}^{\Phi})$ possesses analyticity: 
\begin{myprop}[{\cite[Theorem 3.7]{jaksic_quantum_2012}}]\label{prop:differenciability_of_the_Petz_quantity}
    Let $\Psi,\Phi$ be translation-invariant local interactions. 
    Then the limit $g(\alpha)=\widebar{\psi}^{\infty}(\alpha | \widehat{P}^{\Psi}\|\widehat{\Sigma}^{\Phi})=\lim_{n\to\infty}\widebar{\psi}(\alpha |{\rho}_n^{\Psi}\|{\sigma}_n^{\Phi})/n$ exists for all $\alpha$, and is a real analytic function on $\mathbb{R}$. 
\end{myprop}

Proposition~\ref{prop:differenciability_of_the_Petz_quantity}, together with Proposition~\ref{prop:rate_convexity_monotonicity} and Proposition~\ref{prop:relation_btw_PetzRate_SandwichedRate} gives the following lemma, which guarantees that the limit $\alpha\to 1$ of the Petz and sandwiched Rényi relative entropy rates converges to the relative entropy rate, as expected.

\begin{mylem}\label{lem:Petz_sandwiched_rate_converge_to_KL-div_rate}
    Let $\Psi,\Phi$ be translation-invariant local interactions. 
    Then, 
    \begin{equation}
        \lim_{\alpha\to 1}\widebar{D}^{\infty}_{\alpha}(\widehat{P}^{\Psi}\|\widehat{\Sigma}^{\Phi})=\lim_{\alpha\to 1}\widetilde{D}^{\infty}_{\alpha}(\widehat{P}^{\Psi}\|\widehat{\Sigma}^{\Phi})=D^{\infty}(\widehat{P}^{\Psi}\|\widehat{\Sigma}^{\Phi})
    \end{equation}
\end{mylem}

\begin{proof}
Let $0<\alpha<1<\gamma$ and write $g$ for the function in Proposition~\ref{prop:differenciability_of_the_Petz_quantity}. 
Since $g(1)=0$, Eq.~\eqref{eq:rate_monotonicity_across_1} in Proposition~\ref{prop:rate_convexity_monotonicity} and Proposition~\ref{prop:relation_btw_PetzRate_SandwichedRate} give
\begin{equation}
    \frac{g(\alpha)-g(1)}{\alpha-1}
    =\widebar{D}^{\infty}_{\alpha}(\widehat{P}^{\Psi}\|\widehat{\Sigma}^{\Phi})
    \leq D^{\infty}(\widehat{P}^{\Psi}\|\widehat{\Sigma}^{\Phi})
    \leq\widetilde{D}_{\gamma}^{\infty}(\widehat{P}^{\Psi}\|\widehat{\Sigma}^{\Phi})
    \leq\widebar{D}_{\gamma}^{\infty}(\widehat{P}^{\Psi}\|\widehat{\Sigma}^{\Phi})
    =\frac{g(\gamma)-g(1)}{\gamma-1}.
\end{equation}
As $\alpha\nearrow1$ and $\gamma\searrow1$, both difference quotients converge to $g'(1)$. Hence
\begin{equation}
    \lim_{\alpha\nearrow1}\widebar{D}^{\infty}_{\alpha}(\widehat{P}^{\Psi}\|\widehat{\Sigma}^{\Phi})
    =D^{\infty}(\widehat{P}^{\Psi}\|\widehat{\Sigma}^{\Phi})
    =g'(1)
    =\lim_{\gamma\searrow1}\widetilde{D}_{\gamma}^{\infty}(\widehat{P}^{\Psi}\|\widehat{\Sigma}^{\Phi})
    =\lim_{\gamma\searrow1}\widebar{D}_{\gamma}^{\infty}(\widehat{P}^{\Psi}\|\widehat{\Sigma}^{\Phi}).
\end{equation}

Also, from Proposition \ref{prop:relation_btw_PetzRate_SandwichedRate}, for $\alpha\in[0,1)$, 
\begin{equation}
    \alpha\widebar{D}^{\infty}_{\alpha}(\widehat{P}^{\Psi}\|\widehat{\Sigma}^{\Phi})
    \leq\widetilde{D}^{\infty}_{\alpha}(\widehat{P}^{\Psi}\|\widehat{\Sigma}^{\Phi})
    \leq\widebar{D}^{\infty}_{\alpha}(\widehat{P}^{\Psi}\|\widehat{\Sigma}^{\Phi}), 
\end{equation}
and taking $\alpha\nearrow 1$, we obtain 
\begin{equation}
    \lim_{\alpha\nearrow 1}\widetilde{D}^{\infty}_{\alpha}(\widehat{P}^{\Psi}\|\widehat{\Sigma}^{\Phi})=D^{\infty}(\widehat{P}^{\Psi}\|\widehat{\Sigma}^{\Phi}),  
\end{equation}
which completes the proof. 
\end{proof}

We then move on to a brief explanation of the global Gibbs states. 
The restriction ${\sigma}_{n}^{\Phi,\mathrm{global}}$ of the \textit{global Gibbs state} to $[1,n]$ is given by
\begin{equation}
    \Tr[{A}{\sigma}_{n}^{\Phi,\mathrm{global}}]=\lim_{l\to\infty}\Tr[{A}{\sigma}_{[-l,l]}^{\Phi}], \qquad \forall{A}\in\mathscr{A}_{[1,n]}.
\end{equation}
We denote the sequence $\{{\sigma}_{n}^{\Phi,\mathrm{global}}\}_{n=1}^\infty$ by $\widehat{\Sigma}^{\Phi,\mathrm{global}}$. 

The existence of the state was shown in Ref.~\cite{araki_gibbs_1969}. 
Note that it was also proved in Ref.~\cite{araki_gibbs_1969} that the global Gibbs state satisfies the KMS condition, and proved in Ref.~\cite{araki_uniqueness_1975} that the KMS state is unique for a one-dimensional quantum lattice system with translation-invariant local interactions, and therefore the global Gibbs state $\widehat{\Sigma}^{\Phi,\mathrm{global}}$ can be considered as the only equilibrium state on the entire lattice with interaction $\Phi$. 

Also note that this global Gibbs state $\widehat{\Sigma}^{\Phi,\mathrm{global}}$ for the translation-invariant local interaction is actually an ergodic state. 
See, e.g., Ref.~\cite[Section IV.D.]{sagawa_asymptotic_2021} for the discussion. \\

Even though both ${\sigma}_n^{\Phi}$ and ${\sigma}_n^{\Phi,\mathrm{global}}$ represent the Gibbs states on the restricted region of the spin chain, there is a subtle difference between them, due to the interaction at the boundary. 
However, the following lemma guarantees that we can use either of them interchangeably to analyze the work extraction and hypothesis testing problems.
We will apply Lemma~\ref{lem:relation_truncated/global_gibbs} in Appendix~\ref{subsec:state-aware_work_extraction} to derive extractable work from the Gibbs state via the inequality~\eqref{eq:relation_truncated/global_gibbs} and the previous result for extracting work from known ergodic states (Eq.~\eqref{Lett_eq_state-aware_extractable_work_ergodic}). 

The former part of Lemma~\ref{lem:relation_truncated/global_gibbs} has been shown in, e.g., ~\cite[Lemma 2.1]{hiai_large_2007}, but the latter part of the exact expression of the coefficient ($\lambda_{\Phi}$ in Lemma~\ref{lem:relation_truncated/global_gibbs}) was not derived there. 
This exact expression of the coefficient is crucial for the uniform factorization property of the set of Gibbs states $\Omega_{r, K}$ (Lemma~\ref{lem:the_set_satisfies_uniform_factorization}), a key property for our protocol to work for unknown correlated states (see Appendix~\ref{sec:universal_work_extraction}).  
This is because it allows us to bridge the Gibbs states with global Gibbs states with a uniform coefficient over the set of Gibbs states, and the factorization property of the global Gibbs state was previously proven in Ref.~\cite{hiai_large_2007}. 
Thus, we provide the derivation of the exact expression of the coefficient $\lambda_{\Phi}$ here. 

\begin{mylem}\label{lem:relation_truncated/global_gibbs}
    The following holds:
    \begin{equation}
        \lambda_{\Phi}^{-1}{\sigma}^{\Phi,\mathrm{global}}_{n}
        \leq 
        {\sigma}_{n}^{\Phi}
        \leq 
        \lambda_\Phi{\sigma}^{\Phi,\mathrm{global}}_{n}, \quad \text{for all} \ n\in\mathbb{N},  \label{eq:relation_truncated/global_gibbs}
    \end{equation}
    where 
    \begin{equation}
        \lambda_{\Phi}=e^{2(1+c_{\Phi})r_{\Phi}(r_\Phi+1)\|\Phi\|}, \qquad c_{\Phi}=\exp\Big((r_{\Phi}+1)^2\|\Phi\|+2\sum_{j=1}^{r_{\Phi}}\frac{e^{j(r_{\Phi}+1)\|\Phi\|}-1}{j}\Big), \label{eq:lambda_phi_c_phi}
    \end{equation}
    thus $\lambda_{\Phi}$ is independent of $n$. 
\end{mylem}
\begin{proof}
    Inequality~\eqref{eq:relation_truncated/global_gibbs} follows from Ref.~\cite[Lemma 2.1]{hiai_large_2007}, but they lack the explicit expression for $\lambda_\Phi$. 
    To obtain the form of $\lambda_\Phi$, we use the perturbation bound in \cite[Corollary A.3]{hiai_large_2007}, following a similar argument to that of the proof of \cite[Lemma 4.2]{hiai_large_2007}.\\
    
    For $n\in\mathbb{N}$, let
    \begin{equation}
        B_n\coloneqq\big\{\Lambda=[i,i+j]\ \big|\ i\in\mathbb{Z},\ j\in\{0,1,\dots,r_\Phi\},\ \Lambda\cap[1,n]\neq\emptyset,\ \Lambda\cap[1,n]^c\neq\emptyset\big\}
    \end{equation}
    be the set of intervals crossing the boundary of $[1,n]$.
    Consider the perturbation
    \begin{equation}
        {Q}_n\coloneqq-\sum_{[i,i+j]\in B_n}T_i({\Phi}_j),
    \end{equation}
    which removes all terms across the boundary of $[1,n]$.
    
    Let 
    \begin{equation}
        \|\Phi\|'\coloneqq\sum_{j=0}^{r_\Phi}(r_\Phi-j+1)\|{\Phi}_j\|_\infty. 
    \end{equation}
    Since $\Phi$ is translation-invariant local interaction, 
    we have
    \begin{equation}
        \|{Q}_n\|_{\infty},
        \ \|{Q}_n\|_{d\leq 2r_{\Phi}}
        \leq 2r_{\Phi}\|\Phi\|',\label{eq:evaluation_of_the_perturbation_terms}
    \end{equation}
    where
    \begin{equation}
        \|{Q}_n\|_{d\leq L}\coloneqq\inf\Big\{\sum_{i}\|{a}_i\|\ :\ {Q}_n=\sum_{i}{a}_i, \ \min\{\text{diam}(\Lambda):{a}_i\in\mathscr{A}_{\Lambda}\}\leq L\Big\}
    \end{equation}
    denotes the norm defined via localized decompositions in \cite[Lemma A.2]{hiai_large_2007},  and the inequality follows from the fact that an interaction term of diameter $j$ crosses each boundary in at most $j$ translations.
    
    Let
    \begin{equation}
        E_{m,n}\coloneqq[-m,m]\setminus[1,n]
    \end{equation}
    be the exterior of $[1,n]$ within the finite chain $[-m,m]$, and define
    \begin{equation}
        {H}_{E_{m,n}}^\Phi
        \coloneqq
        \sum_{j=0}^{r_\Phi}
        \sum_{\substack{i\in\mathbb{Z}\\ [i,i+j]\subset E_{m,n}}}
        T_i({\Phi}_j),
    \end{equation}
    where each term is regarded as an operator on $\mH_{E_{m,n}}$ by tensoring with identities on the remaining sites.
    
    By the finite-range property, every nonzero interaction term appearing in ${Q}_n$ is supported in $[-m,m]$.
    Adding ${Q}_n$ removes exactly the interaction terms whose supports intersect both $[1,n]$ and $E_{m,n}$.
    Thus, the perturbed Hamiltonian is
    \begin{equation}
        {H}_{[-m,m]}^{\Phi,Q_n}
        \coloneqq {H}_{[-m,m]}^\Phi+{Q}_n
        ={H}_{n}^\Phi\otimes{I}_{E_{m,n}}+{I}_{n}\otimes{H}_{E_{m,n}}^\Phi.
    \end{equation}
    Hence, the corresponding Gibbs state factorizes as
    \begin{equation}
        \frac{e^{-{H}_{[-m,m]}^{\Phi,Q_n}}}{\Tr e^{-{H}_{[-m,m]}^{\Phi,Q_n}}}
        ={\sigma}_n^{\Phi}\otimes\frac{e^{-{H}_{E_{m,n}}^\Phi}}{\Tr e^{-{H}_{E_{m,n}}^\Phi}}.
    \end{equation}
    Its restriction to $[1,n]$ is therefore exactly ${\sigma}_n^{\Phi}$ for every such $m$.
    Taking $m\to\infty$ with $n$ fixed, we conclude that the restriction of the perturbed thermodynamic-limit Gibbs state to $[1,n]$ is also
    ${\sigma}_n^{\Phi}$.
    
    Therefore, applying \cite[Corollary A.3]{hiai_large_2007} we obtain, for any nonzero positive operator ${A}\in\mathscr{A}_{[1,n]}$,
    \begin{align}
        &\left|
        \log\Tr[{\sigma}_n^{\Phi}{A}]
        -
        \log\Tr[{\sigma}_n^{\Phi,\mathrm{global}}{A}]
        \right|\\
        &\leq
        2(1+e^{(r_\Phi+1)\|\Phi\|'+2\sum_{j=1}^{r_\Phi}\frac{e^{j\|\Phi\|'}-1}{j}})r_{\Phi}\|\Phi\|'\\
        &\leq 2(1+e^{(r_\Phi+1)^2\|\Phi\|+2\sum_{j=1}^{r_\Phi}\frac{e^{j(r_\Phi+1)\|\Phi\|}-1}{j}})r_{\Phi}(r_\Phi+1)\|\Phi\|\\
        &\eqqcolon
        \log\lambda_\Phi,
    \end{align}
    where the last inequality is because $\|\Phi\|'\leq (r_\Phi+1)\|\Phi\|$.
    Since this holds for any positive operator ${A}$, we obtain the expression of Eq.~\eqref{eq:lambda_phi_c_phi}.
    Note that in Ref.~\cite[Corollary A.3]{hiai_large_2007}, the corresponding term reads $e^{j\|\Phi\|'-1}/j$, which appears to be a typo. 
    Tracing the estimate back to Ref.~\cite{araki_gibbs_1969}, one obtains $(e^{j\|\Phi\|'}-1)/j$, which we use here.
\end{proof}

We remark that the relative entropy rate between Gibbs states remains unchanged when replacing the Gibbs state with the global Gibbs state. 
The property is used in Appendix~\ref{subsec:state-aware_work_extraction} to see the work extraction rate from the Gibbs state (Eq.~\eqref{Lett_eq_state-aware_extractable_work_Gibbs} in the main text). 

To see this, we introduce the following lemma. 
\begin{mylem}\label{lem:Sandwiched_rate_quantntity_trun_global}
    For $\alpha\in[1/2,\infty)$,
    \begin{equation}
        \widetilde{\psi}^{\infty}(\alpha | \widehat{P}^{\Psi,\mathrm{global}}\|\widehat{\Sigma}^{\Phi})
        =
        \widetilde{\psi}^{\infty}(\alpha | \widehat{P}^{\Psi}\|\widehat{\Sigma}^{\Phi}).
        \label{eq:Sandwiched_rate_quantntity_trun_global}
    \end{equation}
\end{mylem}

\begin{proof}
    Note that by Lemma~\ref{lem:exsistence_of_asymptotic_sandwiched_Renyi}, both quantities in the statement exist as limits for $\alpha\in[1/2,\infty)$.
    Using Lemma~\ref{lem:relation_truncated/global_gibbs} and the monotonicity of ${A}\mapsto\Tr[{A}^{\alpha}]$ on positive operators, we get
    \begin{align}
        \widetilde{\psi}^{\infty}(\alpha | \widehat{P}^{\Psi,\mathrm{global}}\|\widehat{\Sigma}^{\Phi})
        &=
        \lim_{n\to\infty}\frac{1}{n}\log\Tr\Big[
        \big(({\sigma}_n^\Phi)^{\frac{1-\alpha}{2\alpha}}
        {\rho}_n^{\Psi,\mathrm{global}}
        ({\sigma}_n^\Phi)^{\frac{1-\alpha}{2\alpha}}\big)^\alpha
        \Big]\\
        &\leq
        \lim_{n\to\infty}\frac{\alpha\log\lambda_\Psi}{n}
        +\lim_{n\to\infty}\frac{1}{n}\log\Tr\Big[
        \big(({\sigma}_n^\Phi)^{\frac{1-\alpha}{2\alpha}}
        {\rho}_n^\Psi
        ({\sigma}_n^\Phi)^{\frac{1-\alpha}{2\alpha}}\big)^\alpha
        \Big]\\
        &=
        \widetilde{\psi}^{\infty}(\alpha | \widehat{P}^{\Psi}\|\widehat{\Sigma}^{\Phi}).
    \end{align}
    The reverse inequality follows in the same way from
    ${\rho}_n^\Psi\leq\lambda_\Psi{\rho}_n^{\Psi,\mathrm{global}}$.
\end{proof}
Utilizing Lemma~\ref{lem:Sandwiched_rate_quantntity_trun_global} and following the same idea as the proof of Lemma~\ref{lem:Petz_sandwiched_rate_converge_to_KL-div_rate}, the following holds:
\begin{mylem}\label{lem:KL-div_rate_tru_glob_unchanged}
    Let $\Psi,\Phi$ be translation-invariant local interactions. 
    Then, 
    \begin{equation}
        D^{\infty}(\widehat{P}^{\Psi}\|\widehat{\Sigma}^{\Phi})=D^{\infty}(\widehat{P}^{\Psi,\mathrm{global}}\|\widehat{\Sigma}^{\Phi}). 
    \end{equation}
\end{mylem}


\subsection{State-aware work extraction from a correlated state}\label{subsec:state-aware_work_extraction}
Here, we briefly review the extraction of work using Gibbs-preserving operations from known correlated states. 
We also discuss Eq.~\eqref{Lett_eq_state-aware_extractable_work_Gibbs} in the main text because, to the best of our knowledge, the equality has not been stated explicitly. \\

In Refs.~\cite{Gour_role_2022, wang_resource_2019, Buscemi_2019}, it is shown that the one-shot extractable work $W^\ve_{\rm aware}(\rho)$ with $\varepsilon$ error
\begin{equation}
    \beta W^{\varepsilon}_{\mathrm{aware}}({\rho})\coloneqq \sup \Big\{\log m \ |  \sup_{\Lambda\in\mathrm{GPO}}\bra{1}\Lambda({\rho})\ket{1}_X\geq 1-\varepsilon\Big\} 
\end{equation}
is fully characterized by the quantity called the hypothesis-testing divergence between the input state ${\rho}$ and the thermal state ${\sigma}$:
\begin{equation}
    \beta W^{\varepsilon}_{\mathrm{aware}}({\rho})=D_{H}^{\varepsilon}({\rho}\|{\sigma}).  \label{eq:one-shot_extractable_work_and_hypothesis_testing_div}
\end{equation}
In Ref.~\cite{sagawa_asymptotic_2021}, the authors proved the quantum Stein's lemma between ergodic states and Gibbs states of translation-invariant local interactions. 
Let $\Phi$ be a translation-invariant local interaction on the system spin chain, and denote the corresponding sequence of local Gibbs states as $\widehat{\Sigma}^{\Phi}=\{{\sigma}_n^{\Phi}\}_{n=1}^\infty$.  
Also denote ergodic states as $\widehat{P}_{\mathrm{erg}}=\{{\rho}_n\}_{n=1}^\infty$ (see Ref.~\cite[Definition~9]{sagawa_asymptotic_2021}). 
\begin{myprop}[{\cite[Theorem 3]{sagawa_asymptotic_2021}}]\label{prop:Sagawa_Steins}
    The relative entropy rate $D^{\infty}(\widehat{P}_{\mathrm{erg}}\|\widehat{\Sigma}^{\Phi})=\lim_{n\to\infty} D({\rho}_n\|{\sigma}_n^{\Phi})/n$ exists as a limit and $\forall \varepsilon\in (0,1)$,
    \begin{equation}
        \lim_{n\to\infty}\frac{1}{n}D_H^{\varepsilon}({\rho}_n\|{\sigma}_n^{\Phi})=D^{\infty}(\widehat{P}_{\mathrm{erg}}\|\widehat{\Sigma}^{\Phi}). 
    \end{equation}
\end{myprop}
Note that originally Proposition~\ref{prop:Sagawa_Steins} is proved for an arbitrary $d$-dimensional setting. 
We also mention that in our one-dimensional case, an alternative proof is provided in Ref.~\cite[Appendix D]{sagawa_asymptotic_2021}, where they employ the factorization property of Gibbs states and the quantum Stein's lemma between an ergodic state and an i.i.d. state \cite[Theorem 2.1]{bjelakovic_ergodic_2004}.\\ 

Using Eq.~\eqref{eq:one-shot_extractable_work_and_hypothesis_testing_div} and Proposition~\ref{prop:Sagawa_Steins}, we get asymptotic extractable work from ergodic states on an interacting spin-chain (Eq.~\eqref{Lett_eq_state-aware_extractable_work_ergodic} in the main text):
\begin{equation}
        \beta W^{\infty}_{\mathrm{aware}}(\widehat{P}_{\mathrm{erg}})=\lim_{\varepsilon\to 0}\liminf_{n\to\infty}\frac{\beta W^{\varepsilon}_{\mathrm{aware}}({\rho}_n)}{n}=\lim_{\varepsilon\to 0}\liminf_{n\to\infty}\frac{D_{H}^{\varepsilon}({\rho}_n\|{\sigma}_n^{\Phi})}{n}=D^{\infty}(\widehat{P}_{\mathrm{erg}}\|\widehat{\Sigma}^{\Phi}). \label{eq:work_extraction_from ergodic_state}
\end{equation}

We now discuss the justification of Eq.~\eqref{Lett_eq_state-aware_extractable_work_Gibbs}: why the work extraction from the Gibbs state $\widehat{P}^{\Psi}$ takes the form of Eq.~\eqref{eq:work_extraction_from ergodic_state}, although $\widehat{P}^{\Psi}$ is technically not an ergodic state. 
For that purpose, we use the ergodicity of the global Gibbs states, as mentioned in Appendix~\ref{subsec:Gibbs_states}, together with Lemma~\ref{lem:relation_truncated/global_gibbs}. 

From Lemma~\ref{lem:relation_truncated/global_gibbs}, we have for all $n$, 
\begin{equation}
    {\rho}_{n}^{\Psi}
    \leq 
    \lambda_{\Psi}{\rho}^{\Psi,\mathrm{global}}_{n},  \label{eq:zzz}
\end{equation}
where $\lambda_{\Psi}\geq 1$. 
Using the inequality and the definition of hypothesis-testing divergence \eqref{eq:Composite_hypothesis_testing_divergence}, we get
\begin{equation}
   D_H^{\varepsilon/\lambda}({\rho}_{n}^{\Psi,\mathrm{global}}\|{\sigma}_n^{\Phi}) \overset{(a)}{\leq} D_H^{\varepsilon}({\rho}_{n}^{\Psi}\|{\sigma}_n^{\Phi})\overset{(b)}{\leq} D_H^{1-(1-\varepsilon)/\lambda}({\rho}_{n}^{\Psi,\mathrm{global}}\|{\sigma}_n^{\Phi}), 
\end{equation}
where Step~(a) follows from inequality~\eqref{eq:zzz} because $\Tr[{\rho}^{\Psi,\mathrm{global}}_n({I_n}-{M}_n)]\leq \varepsilon/\lambda$ implies $\Tr[{\rho}^{\Psi}_n({I_n}-{M}_n)]\leq \varepsilon$, and Step~(b) follows because $\Tr[{\rho}^{\Psi}_n{M}_n]\geq 1-\varepsilon$ implies $\Tr[{\rho}^{\Psi,\mathrm{global}}_n{M}_n]\geq (1-\varepsilon)/\lambda$. 
Since Proposition~\ref{prop:Sagawa_Steins} holds for any $\varepsilon\in (0,1)$, dividing the above inequality by $n$ and taking the limit yields 
\begin{equation}
    \lim_{n\to\infty}\frac{1}{n} D_H^{\varepsilon}({\rho}_{n}^{\Psi}\|{\sigma}_n^{\Phi})
    =D^{\infty}(\widehat{P}^{\Psi,\mathrm{global}}\|\widehat{\Sigma}^{\Phi})=D^{\infty}(\widehat{P}^{\Psi}\|\widehat{\Sigma}^{\Phi}),  
\end{equation}
where the last equality follows from Lemma \ref{lem:KL-div_rate_tru_glob_unchanged}. 
Thus we can confirm that 
\begin{equation}
        \beta W^{\infty}_{\mathrm{aware}}(\widehat{P}^{\Psi})=D^{\infty}(\widehat{P}^{\Psi}\|\widehat{\Sigma}^{\Phi}), 
\end{equation}
and thus Eq.~\eqref{Lett_eq_state-aware_extractable_work_Gibbs} in the main text holds.


\section{Uniform factorization property and Gibbs states}\label{sec:factorization}
One way to deal with the difficulty of analyzing the behavior of complicated correlated systems is to approximate them as products of states on smaller blocks.
In the context of quantum information theory, the {factorization property} was introduced in Ref.~\cite{hiai_large_2007} and subsequently used in Refs.~\cite{hiai_error_2008, mosonyi_two_2015, rouze_finite_2018} to handle correlated states. 
The global Gibbs states of translation-invariant local Hamiltonians satisfy the property, as shown in Ref.~\cite{hiai_large_2007}. 
Via Lemma~\ref{lem:relation_truncated/global_gibbs}, we derive that the Gibbs states also have this factorization property. 

To analyze our situation of extracting work from unknown correlated inputs, we generalized the concept of the factorization to the uniform factorization, so that all input candidates are approximated by unknown i.i.d. states with an identical penalty. 
What we notice is that the set of Gibbs states with bounded interaction range/strength satisfies this condition; hence, we can apply an information-theoretic method to extract work when the unknown input is a Gibbs state whose interaction range/strength is bounded by known constants. \\

In this section, we first review the factorization property and introduce the definition of the uniform factorization property. 
We also note that under the factorization property, the sandwiched $\alpha$-Rényi divergence rates (Eq.~\eqref{eq:Petz/sandwiched_alpha-Rényi_divergence_rate}) exist as limits, which we will use in the following sections. 
After that, we derive the factorization property of the Gibbs states from that of the global Gibbs states, which was proved in Ref.~\cite{hiai_large_2007}. 
Lastly, we prove that the set of Gibbs states $\Omega_{r, K}$ satisfies the uniform factorization property. 

\subsection{Review of the factorization property}
We first define the factorization property:
\begin{mydefn}[Factorization]
  We say that the sequence of quantum states $\widehat{P}=\{{\rho}_n\}_{n=1}^\infty$ satisfies the \textit{factorization property} if there exists $\eta_{\widehat{P}}\geq 1$ such that for every $k,l,m\in\mathbb{N}$, 
  \begin{align}
    {\rho}_{mk+l}&\leq \eta_{\widehat{P}}^{k}{\rho}_m^{\otimes k}\otimes {\rho}_l\qquad \text{(upper factorization), and} \\
    {\rho}_{mk+l}&\geq \eta_{\widehat{P}}^{-k}{\rho}_m^{\otimes k}\otimes {\rho}_l\qquad \text{(lower factorization)}.  
  \end{align}
  We call $\eta_{\widehat{P}}$ a \textit{factorization constant}. 
\end{mydefn}
Note that if both $\widehat{P}=\{{\rho}_n\}$, $\widehat{\Sigma}=\{{\sigma}_n\}$ satisfy the factorization property, 
taking $\eta$ as $\eta=\max\{\eta_{\widehat{P}},\eta_{\widehat{\Sigma}}\}$ we can use $\eta$ as a common factorization constant for both $\widehat{P}$ and $\widehat{\Sigma}$. 
In the discussion below, this fact may be used without being explicitly stated. 

An obvious example of the sequence of states satisfying the factorization property is when $\widehat{P}$ is i.i.d., i.e., $\widehat{P}=\{{\rho}^{\otimes n}\}_{n=1}^{\infty}$, 
with the factorization constant being $\eta_{\widehat{P}}=1$. 
Non-trivial examples include Gibbs states of translation-invariant local interactions on a spin chain, as we will see in Appendix~\ref{subsec:Set_of_Gibbs_states_and_uniform_factorization_property}.
Other examples are finitely correlated states \cite{fannes_finitely_1992}, although in general they satisfy only the upper factorization property \cite[Lemma 4.3]{hiai_large_2007}.\\

We now mention the following Lemma~\ref{lem:exsistence_of_asymptotic_sandwiched_Renyi}, which states that the convergence of the sandwiched $\alpha$-Rényi quantity is governed by the factorization constant divided by $n$. 
This Lemma, together with the uniform factorization property introduced below, will be used repeatedly in Appendix~\ref{subsec:Lemmas_and_their_proofs_needed_to_use_the_Mosonyi--Hiai_minimax_theorem} to establish mathematical properties, such as the continuity of certain functions.

\begin{mylem}\label{lem:exsistence_of_asymptotic_sandwiched_Renyi}
  Let $\widehat{P}=\{{\rho}_n\}$, $\widehat{{\Sigma}}=\{{\sigma}_n\}$ satisfy the upper factorization property, and let $\eta$ be a common factorization constant. 
  Then, $\widetilde{\psi}^{\infty}(\alpha |\widehat{P}\|\widehat{\Sigma})$ exists as a limit for every $\alpha\in [1/2,1]$,  and if $\widehat{P},\widehat{\Sigma}$ satisfy the lower factorization additionally, 
  $\widetilde{\psi}^{\infty}(\alpha |\widehat{P}\|\widehat{\Sigma})$ exists as a limit for every $\alpha\in (1,\infty)$ as well, 
  and 
  \begin{equation}
    \widetilde{\psi}^{\infty}(\alpha |\widehat{P}\|\widehat{\Sigma})-\frac{\log\eta}{n}\leq \frac{1}{n}\widetilde{\psi}(\alpha |{\rho}_n\|{\sigma}_n)\leq \widetilde{\psi}^{\infty}(\alpha |\widehat{P}\|\widehat{\Sigma})+\frac{\log\eta}{n}, \label{eq:asymptotic_sandwiched_renyi_bound_1/2_1}
  \end{equation}
  for every $\alpha\in [1/2,1]$, $n\in\mathbb{N}$, and it is therefore a continuous function of $\alpha$ on $[1/2,1]$, and 
  \begin{equation}
    \widetilde{\psi}^{\infty}(\alpha |\widehat{P}\|\widehat{\Sigma})-\frac{(2\alpha-1)\log\eta}{n}\leq \frac{1}{n}\widetilde{\psi}(\alpha |{\rho}_n\|{\sigma}_n)\leq \widetilde{\psi}^{\infty}(\alpha |\widehat{P}\|\widehat{\Sigma})+\frac{(2\alpha-1)\log\eta}{n}, 
  \end{equation}
  for every $\alpha>1$, $n\in\mathbb{N}$.
\end{mylem}
\begin{proof}
      See Ref.~{\cite[Lemma IV.8]{mosonyi_two_2015}} for the case $\alpha\in (1,\infty)$. 
  We prove the case $\alpha\in[1/2,1]$; the proof idea is the same for $\alpha>1$. 

  Let $m\in\mathbb{N}$ be fixed and $n=mk+l$, $1\leq l\leq m$.  
  Because $\alpha\in[1/2,1]$, we have $0\leq\frac{1-\alpha}{\alpha},\alpha\leq 1$, and therefore $x\mapsto x^{\frac{1-\alpha}{\alpha}}$ and ${A}\mapsto \Tr{A}^\alpha$ are monotone increasing. 
  Thus, using the upper factorization, we get 
  \begin{equation}
     {\sigma}_n^{\frac{1-\alpha}{\alpha}}\leq \eta^{k(\frac{1-\alpha}{\alpha})}({\sigma}_m^{\otimes k}\otimes {\sigma}_l)^{\frac{1-\alpha}{\alpha}}, \label{eq:upper_fact_sand_rate_existence}
  \end{equation}
  which yields
  \begin{align}
    \widetilde{Q}_\alpha({\rho}_n\|{\sigma}_n)&=\Tr[({\sigma}_n^{\frac{1-\alpha}{2\alpha}}{\rho}_n{\sigma}_n^{\frac{1-\alpha}{2\alpha}})^{\alpha}]\\
    &=\Tr[({\rho}_n^{1/2}{\sigma}_n^{\frac{1-\alpha}{\alpha}}{\rho}_n^{1/2})^{\alpha}]\\
    &\overset{(a)}{\leq} \eta^{k(1-\alpha)}\Tr[({\rho}_n^{1/2}({\sigma}_m^{\otimes k}\otimes {\sigma}_l)^{\frac{1-\alpha}{\alpha}}{\rho}_n^{1/2})^{\alpha}]\\
    &=\eta^{k(1-\alpha)}\Tr[(({\sigma}_m^{\otimes k}\otimes {\sigma}_l)^{\frac{1-\alpha}{2\alpha}}{\rho}_n({\sigma}_m^{\otimes k}\otimes {\sigma}_l)^{\frac{1-\alpha}{2\alpha}})^{\alpha}]\\
    &\overset{(b)}{\leq}\begin{multlined}[t]
      \eta^{k(1-\alpha)}\eta^{k\alpha}\Tr[(({\sigma}_m^{\otimes k}\otimes {\sigma}_l)^{\frac{1-\alpha}{2\alpha}}
      \cdot({\rho}_m^{\otimes k}\otimes {\rho}_l)({\sigma}_m^{\otimes k}\otimes {\sigma}_l)^{\frac{1-\alpha}{2\alpha}})^{\alpha}]
    \end{multlined}\\
    &=\eta^{k}\Tr[({\rho}_m^{1/2}{\sigma}_{m}^{\frac{1-\alpha}{\alpha}}{\rho}_m^{1/2})^{\alpha}]^k \Tr[({\rho}_l^{1/2}{\sigma}_l^{\frac{1-\alpha}{\alpha}}{\rho}_l^{1/2})^{\alpha}]\\
    &=\eta^k\widetilde{Q}_\alpha({\rho}_m\|{\sigma}_m)^k\widetilde{Q}_\alpha({\rho}_l\|{\sigma}_l),  
  \end{align}
  where in Step~(a) we used \eqref{eq:upper_fact_sand_rate_existence}, and in Step~(b) we used the upper factorization of ${\rho}_n$. 
  Note that in the case $\alpha\in(1,\infty)$, for which we refer to {\cite[Lemma IV.8]{mosonyi_two_2015}} for the proof, $x\mapsto x^{\frac{1-\alpha}{\alpha}}$ is operator monotone decreasing, and thus we need the lower factorization of ${\sigma}_n$ instead. 
  
  Using the above calculation, we get, 
  \begin{equation}
    \widetilde{\psi}(\alpha |{\rho}_n\|{\sigma}_n)\leq {k\log\eta}+k\widetilde{\psi}(\alpha |{\rho}_m\|{\sigma}_m)+\widetilde{\psi}(\alpha |{\rho}_l\|{\sigma}_l), 
  \end{equation}
  and dividing it by $n$ and taking the limit, we obtain
  \begin{equation}
    \widetilde{\psi}^{\infty}(\alpha |\widehat{P}\|\widehat{\Sigma})=\limsup_{n\to\infty}\frac{1}{n}\widetilde{\psi}(\alpha |{\rho}_n\|{\sigma}_n)\leq \frac{\log\eta}{m}+\frac{1}{m}\widetilde{\psi}(\alpha |{\rho}_m\|{\sigma}_m). 
  \end{equation}
  Taking the liminf in $m$, we get that $\widetilde{\psi}^{\infty}(\alpha |\widehat{P}\|\widehat{\Sigma})$ exists as a limit for $\alpha\in [1/2,1]$. 
  Through the same argument using the lower factorization property, we can also obtain the upper bound of $\widetilde{\psi}(\alpha |{\rho}_n\|{\sigma}_n)/n$ to get \eqref{eq:asymptotic_sandwiched_renyi_bound_1/2_1}. 
  This implies that the continuous functions $\widetilde{\psi}(\alpha |{\rho}_n\|{\sigma}_n)/n$ converge to $\widetilde{\psi}^{\infty}(\alpha |\widehat{P}\|\widehat{\Sigma})$ uniformly in $\alpha$, and therefore the continuity of $\widetilde{\psi}^{\infty}(\alpha |\widehat{P}\|\widehat{\Sigma})$ follows on $\alpha\in[1/2,1]$. 
\end{proof}

As a corollary, we can see that the limits of the sandwiched $\alpha$-Rényi relative entropy rate exist for some values of $\alpha$. 
\begin{mycor}\label{cor:exsistence_of_rates_with_upper_factorization}
    If $\widehat{P}=\{{\rho}_n\}$, $\widehat{{\Sigma}}=\{{\sigma}_n\}$ satisfy the upper factorization property, then for every $\alpha\in[1/2,1)$, 
    \begin{equation}
        \widetilde{D}^{\infty}_{\alpha}(\widehat{P}\|\widehat{\Sigma})=\lim_{n\to\infty}\frac{1}{n}\widetilde{D}_\alpha({\rho}_n\|{\sigma}_n).  
    \end{equation}
    If $\widehat{P}=\{{\rho}_n\}$, $\widehat{{\Sigma}}=\{{\sigma}_n\}$ also satisfy lower factorization property, for every $\alpha\in(1,\infty)$, 
    \begin{equation}
        \widetilde{D}^{\infty}_{\alpha}(\widehat{P}\|\widehat{\Sigma})=\lim_{n\to\infty}\frac{1}{n}\widetilde{D}_\alpha({\rho}_n\|{\sigma}_n).  
    \end{equation}
\end{mycor}

We then generalize the concept of factorization to a set of sequences of quantum states. 
Here, simply collecting sequences with the factorization property is not suited for our purpose, because the factorization constant $\eta_{\widehat{P}}$ depends on the sequence and can be arbitrarily large. 
Thus the natural extension suited for our analysis of work extraction from unknown correlated states is as follows:
\begin{mydefn}[Uniform factorization]\label{defn:uniform_factorization}
  Suppose ${\Omega}$ is a set of sequences of states. 
  We say $\Omega$ satisfies the \textit{uniform factorization property} if there exists $\eta_{\Omega}\geq 1$ such that
  for any $\widehat{P}=\{{\rho}_n\}\in{\Omega}$ and for every $ k,l,m\in\mathbb{N}$, 
  \begin{equation}
      \eta_{\Omega}^{-k}{\rho}_m^{\otimes k}\otimes{\rho}_l \leq {\rho}_{mk+l}\leq \eta_{\Omega}^{k}{\rho}_m^{\otimes k}\otimes{\rho}_l. 
  \end{equation}
\end{mydefn}
Let $\Omega$ and $\Gamma$ be sets of sequences of quantum states. 
If both $\Omega$ and  $\Gamma$ satisfy the uniform factorization property, 
taking $\eta$ as $\eta=\max\{\eta_{\Omega},\eta_{\Gamma}\}$ we can use $\eta$ as a common factorization constant for both $\Omega$ and $\Gamma$. 
In the discussion below, this fact may be used without being explicitly stated. 

An obvious example of the set of sequences of states with uniform factorization is the set of all i.i.d. sequences. 
Another example is the set of Gibbs states with bounded interaction range/strength $\Omega_{r, K}$, as we will see in Appendix~\ref{subsec:Set_of_Gibbs_states_and_uniform_factorization_property}.

\subsection{Set of Gibbs states and the uniform factorization property}\label{subsec:Set_of_Gibbs_states_and_uniform_factorization_property}
In this subsection, we prove that the set $\Omega_{r, K}$ has the uniform factorization property. \\

We start from the statement that the global Gibbs state introduced in Appendix~\ref{subsec:Gibbs_states} has the factorization property:
\begin{mylem}[{\cite[Lemma 4.2]{hiai_large_2007}}]\label{lem:factorization_property_of_Gibbs_state}
    Let $\Phi$ be a translation-invariant local interaction. 
    Then $\widehat{\Sigma}^{\Phi,\mathrm{global}}$ satisfies the factorization property, 
    with the factorization constant $\eta_{\Phi,\mathrm{global}}$ being
    \begin{equation}
        \eta_{\Phi,\mathrm{global}}=\lambda_{\Phi}^2e^{3(1+c_{\Phi})r_{\Phi}(r_\Phi+1)\|\Phi\|},
    \end{equation}
    where $c_\Phi$,  $\lambda_{\Phi}$ are constants in Lemma~\ref{lem:relation_truncated/global_gibbs}. 
\end{mylem}
\begin{proof}
    See Ref.~\cite[Lemma 4.2]{hiai_large_2007} for the proof. 
    Although not explicitly stated, the proof of \cite[Lemma 4.2]{hiai_large_2007} also yields expressions for the constant $\eta_{\Phi,\mathrm{global}}$. 
\end{proof}

Using Lemma~\ref{lem:relation_truncated/global_gibbs}, which relates the Gibbs state and the global Gibbs states, together with Lemma~\ref{lem:factorization_property_of_Gibbs_state}, we can see that the Gibbs state $\widehat{\Sigma}^{\Phi}$ also has the factorization property. 
\begin{mylem}\label{lem:factorization_property_of_truncated_Gibbs_state}
    $\widehat{\Sigma}^{\Phi}$ satisfies the factorization property, 
    with the factorization constant $\eta_{\Phi}$ being
    \begin{equation}
        \eta_{\Phi}\coloneqq\eta_{\Phi,\mathrm{global}}\lambda_{\Phi}^{3}
    \end{equation}
    where $\lambda_{\Phi}$, $\eta_{\Phi,\mathrm{global}}$  are the constants in Lemma~\ref{lem:relation_truncated/global_gibbs}, Lemma~\ref{lem:factorization_property_of_Gibbs_state}. 
\end{mylem}

\begin{proof}
    For the upper factorization, 
    \begin{align}
        {\sigma}_{mk+l}^{\Phi}
        &\overset{(a)}{\leq} \lambda_{\Phi}{\sigma}_{mk+l}^{\Phi,\mathrm{global}}\\
        &\overset{(b)}{\leq} \lambda_{\Phi}\eta_{\Phi,\mathrm{global}}^{k}({\sigma}_{m}^{\Phi,\mathrm{global}})^{\otimes k}\otimes {\sigma}_{l}^{\Phi,\mathrm{global}}\\
        &\overset{(c)}{\leq} \lambda_{\Phi}^{k+2}\eta_{\Phi,\mathrm{global}}^{k}({\sigma}_{m}^{\Phi})^{\otimes k}\otimes {\sigma}_{l}^{\Phi}
        \leq \lambda_{\Phi}^{3k}\eta_{\Phi,\mathrm{global}}^{k}({\sigma}_{m}^{\Phi})^{\otimes k}\otimes {\sigma}_{l}^{\Phi}, 
    \end{align}
    where in Step~(a), Step~(c) we used Lemma~\ref{lem:relation_truncated/global_gibbs}, and in Step~(b) we used Lemma~\ref{lem:factorization_property_of_Gibbs_state}. 
    We can prove the lower factorization in the same way. 
\end{proof}

What we notice is that the factorization constant in Lemma~\ref{lem:factorization_property_of_truncated_Gibbs_state} only depends on the interaction range $r_{\Phi}$ and the interaction strength $\|\Phi\|$ of the interaction $\Phi$, and thus under the conditions $r_{\Phi}\leq r$ and $\|\Phi\|\leq K$ defining the set of interactions $\mI_{r, K}$, all the factorization constants of the Gibbs states in $\Omega_{r, K}$ are upper-bounded by the same constant, which depends only on $r$ and $K$:
\begin{mylem}\label{lem:the_set_satisfies_uniform_factorization}
    The set of Gibbs states $\Omega_{r, K}$ satisfies the uniform factorization property.
\end{mylem}
\begin{proof}
    For any $\Phi\in\mI_{r,K}$, we have $r_\Phi\leq r$ and $\|\Phi\|\leq K$.
    Thus, by Lemma~\ref{lem:relation_truncated/global_gibbs}, Lemma~\ref{lem:factorization_property_of_Gibbs_state}, and Lemma~\ref{lem:factorization_property_of_truncated_Gibbs_state}, for any $\Phi\in\mI_{r,K}$, the following holds:
    \begin{align}
         c_{\Phi}&=\exp\Big((r_{\Phi}+1)^2\|\Phi\|+2\sum_{j=1}^{r_{\Phi}}\frac{e^{j(r_\Phi+1)\|\Phi\|}-1}{j}\Big)
         \leq \exp\Big((r+1)^2K+2\sum_{j=1}^{r}\frac{e^{j(r+1)K}-1}{j}\Big)\eqqcolon c, \\
         \lambda_{\Phi}&=e^{2(1+c_{\Phi})r_{\Phi}(r_\Phi+1)\|\Phi\|}\leq e^{2(1+c)r(r+1)K}\eqqcolon\lambda,\\
         \eta_{\Phi}&=\lambda_{\Phi}^{5}e^{3(1+c_{\Phi})r_{\Phi}(r_\Phi+1)\|\Phi\|}\leq \lambda^5e^{3(1+c)r(r+1)K}\eqqcolon\eta.
    \end{align}
    Taking $\eta_{\Omega_{r,K}}\coloneqq\eta$ gives a common factorization constant for $\Omega_{r,K}$, as required by Definition \ref{defn:uniform_factorization}.
\end{proof}


\section{Universal work extraction from unknown correlated states (Proof of Theorem~\ref{Lett_thm_universal_extractable_work})}\label{sec:universal_work_extraction}

In this section, we discuss asymptotic work extraction from an unknown correlated state on a one-dimensional spin chain. 
We construct a universal protocol that works for unknown correlated states that satisfy two main conditions. 
One is the uniform factorization property. 
This enables us to treat unknown correlated states as unknown block-i.i.d. states, which are much easier to deal with. 
The other condition is that the sandwiched $\alpha$-Rényi relative entropy rate between the candidate states and the thermal Gibbs state is continuous at $\alpha=1$. 
For the sandwiched $\alpha$-Rényi relative entropy, this property holds for arbitrary states (see Eq.~\eqref{eq:Petz_Sandwiched_KL_limit}). 
However, for general sequences of quantum states and their sandwiched $\alpha$-Rényi relative entropy rate, it is non-trivial whether this property holds. 
Our protocol works for unknown i.i.d. sequences. 
Another class of sequences of quantum states that satisfy the conditions of our protocol is the set of Gibbs states for translation-invariant local Hamiltonians. 
This is mainly due to Lemma~\ref{lem:Petz_sandwiched_rate_converge_to_KL-div_rate} and Lemma~\ref{lem:the_set_satisfies_uniform_factorization}. \\

We first review the {Hayashi--Ito} projection devised in Ref.~\cite{hayashi_entanglement_2025} in Appendix~\ref{subsec:review_of_Hayashi_Ito_projection}, which plays a key role in our protocol. 
Then we present the construction of our universal protocol in Appendix~\ref{subsec:construction_of_the_protocol} and show how it extracts work for correlated states in Appendix~\ref{subsec:when_the_unknown_input_satisfies_the_uniform_fact}. 
After that, we see that i.i.d. states and Gibbs states are examples of the unknown states for which the protocol is effective. 
We also discuss the convergence of the protocol's error in Appendix~\ref{subsec:on_the_convergence_of_the_error} and the condition under which the protocol belongs to the closure of thermal operations in Appendix~\ref{subsec:On_the_closure_of_thermal_operation}.
In Appendix~\ref{subsec:Lemmas_and_their_proofs_needed_to_use_the_Mosonyi--Hiai_minimax_theorem} we provide technical lemmas needed to use the Mosonyi--Hiai minimax theorem in Theorem~\ref{Thm:generalcondition_unv_work_extraction} and Theorem~\ref{thm:composite_Gibbs_Stein_Lemma} in the next section.

\subsection{Review of the Hayashi--Ito projection}\label{subsec:review_of_Hayashi_Ito_projection}
Let us review the Hayashi--Ito projection. 
Ref.~\cite{hayashi_entanglement_2025} considered the exponential version of quantum Sanov's theorem \cite{bjelakovic_quantum_2005, notzel_hypothesis_2014}, in which the authors addressed asymmetric hypothesis testing between the set of i.i.d. states and an i.i.d. state. 
In the proof of Theorem 14 in Ref.~\cite{hayashi_entanglement_2025}, the authors introduced a projection to establish the achievable part of the statement. 
We notice that the projection is also suited for analyzing the unknown state under uniform factorization; therefore, we review it first. \\

In short, the Hayashi--Ito projection is a union of Neyman–Pearson projections between pinched candidate states and the alternative hypothesis $\sigma^{\otimes n}$, where the pinching is taken along the Schur–Weyl decomposition adapted to $\sigma^{\otimes n}$. \\

We explain each part in more detail below.
By Schur--Weyl duality, the Hilbert space of an $n$-site system can be decomposed as follows. 
\begin{equation}
    \mH^{\otimes n}=\bigoplus_{\lambda\in Y_d^n}\mW_{\lambda}\otimes\mU_{\lambda}, 
\end{equation}
where $Y_{d}^n$ is the set of Young diagrams of $n$ blocks with depth at most $d$, and $\mW_\lambda$ and $\mU_{\lambda}$ are the representation spaces of the Weyl representation of the general linear group $\mathrm{GL}(d,\mathbb{C})$ and the irreducible representation (irrep) of the symmetric group $\mathfrak{S}_n$, respectively. 

Then, for any state ${\sigma}\in\mD(\mH)$, due to the permutation invariance of ${\sigma}^{\otimes n}$, it can be decomposed as
\begin{equation}
    {\sigma}^{\otimes n}=\bigoplus_{\lambda\in Y_d^n}{\sigma}_{\lambda}\otimes\frac{I_{\mU_\lambda}}{\dim\mU_\lambda}
\end{equation}
where ${I}_{\mU_\lambda}$ is the identity operator on $\mU_{\lambda}$. 
Let us choose an orthonormal basis $\{\ket{E_{\lambda,j}}\}_{j}^{\dim \mW_\lambda}$ of $\mW_{\lambda}$, where $\{\ket{E_{\lambda,j}}\}_{j}^{\dim \mW_\lambda}$ form an eigenbasis of ${\sigma}_{\lambda}$. 
Then define the pinching map (\textit{Schur pinching} in \cite{watanabe_universal_2026}) $\widetilde{P}_n(\cdot): \mD(\mH^{\otimes n})\to\mD(\mH^{\otimes n})$ as 
\begin{equation}
    \widetilde{P}_n({\rho}_n)\coloneqq \sum_{\substack{\lambda\in Y_{d}^n\\ j\in\{1,2,...,\dim \mW_\lambda\}}}(\ket{E_{\lambda,j}}\!\bra{E_{\lambda,j}}\otimes{I}_{\mU_\lambda}){\rho}_n(\ket{E_{\lambda,j}}\!\bra{E_{\lambda,j}}\otimes{I}_{\mU_\lambda}). 
\end{equation}
Define the Neyman--Pearson projection as 
\begin{equation}
    {T}_n({\rho},R)\coloneqq \big\{\widetilde{P}_n({\rho}^{\otimes n})\geq e^{nR}{\sigma}^{\otimes n}\big\}, \label{eq:Neyman--Pearson_projection}
\end{equation}
where ${\rho}\in\mD(\mH)$. 
Note that since $\widetilde{P}_n({\rho}^{\otimes n})$ commutes with ${\sigma}^{\otimes n}$, if $R'\leq R$, then ${T}_n({\rho},R')\geq {T}_n({\rho},R)$. 

Lastly, for two commutative projections ${P}_1$ and ${P}_2$, define
\begin{equation}
    {P}_1\cup {P}_2\coloneqq {I}-({I}-{P}_1)({I}-{P}_2). 
\end{equation}
Due to the commutative property of ${P}_1$ and ${P}_2$, this ${P}_1\cup {P}_2$ is also a projection. \\

Now we are in a position to construct the projection that we aim to obtain. 
Let $S\subset\mD(\mH)$ be a set of quantum states, $\alpha\in[0,1)$, $r\geq 0$, and let 
\begin{equation}
    R_{n,\alpha,r}^S\coloneqq \frac{-\sup_{{\rho}\in S}\log\Tr[\widetilde{P}_n({\rho}^{\otimes n})^{\alpha}({\sigma}^{\otimes n})^{1-\alpha}]-nr}{n(1-\alpha)}=\inf_{{\rho}\in S}\frac{1}{n}\widebar{D}_{\alpha}(\widetilde{P}_n({\rho}^{\otimes n})\|{\sigma}^{\otimes n})-\frac{r}{1-\alpha}. \label{eq:R_n_alpha_r}
\end{equation}
Then, define the \textit{Hayashi--Ito projection} ${T}_{n,\alpha,r}^S$ as 
\begin{equation}
    {T}_{n,\alpha,r}^S\coloneqq \bigcup_{{\rho}\in S}{T}_n({\rho},R_{n,\alpha,r}^S). 
\end{equation}
Note that if $S\subset S'\subset\mD(\mH)$, then $R_{n,\alpha,r}^S\geq R_{n,\alpha,r}^{S'}$, which leads to ${T}_{n,\alpha,r}^S\leq {T}_{n,\alpha,r}^{S'}$ because
\begin{equation}
    {T}_{n,\alpha,r}^S= \bigcup_{{\rho}\in S}{T}_n({\rho},R_{n,\alpha,r}^S)\leq \bigcup_{{\rho}\in S'}{T}_n({\rho},R_{n,\alpha,r}^S)\leq \bigcup_{{\rho}\in S'}{T}_n({\rho},R_{n,\alpha,r}^{S'})={T}_{n,\alpha,r}^{S'}. \label{eq:Hayashi_Ito_nested}
\end{equation}

In Ref.~\cite[Appendix D]{hayashi_entanglement_2025}, it was proven that
\begin{equation}
    \sup_{{\rho}\in S}\Tr[{\rho}^{\otimes n}({I}- {T}_{n,\alpha,r}^S)]\leq e^{-nr}, \quad
    -\frac{1}{n}\log\Tr[{\sigma}^{\otimes n} {T}_{n,\alpha,r}^S]
    \geq \begin{multlined}[t]
        -\frac{(d+2)(d-1)}{n}\log(n+1)\\
      +\frac{(1-\alpha)\inf_{{\rho}\in S}\widetilde{D}_{\alpha}({\rho}\|{\sigma})-\alpha r}{1-\alpha}, \label{eq:Hayashi--Ito_finite_range_evaluation}
    \end{multlined}
\end{equation}
for any $\alpha\in[0,1)$, which yields the achievability part of Proposition~\ref{prop:hayashi_entanglement_2025_thm14}.

\subsection{Construction of the protocol}\label{subsec:construction_of_the_protocol}
Now we construct the protocol.\\

Our protocol is the measure-and-prepare channel, described as follows:
\begin{equation}
    \Lambda_{n}^{\delta}(\cdot)
    =\sum_{j=0}^{J}\Tr[M_{n,j}^{\delta}\,\cdot\,]\ket{j}\!\bra{j}, \label{eq:uni_the_protocol}
\end{equation}
where $\{M_{n,j}^{\delta}\}_{j=0}^{J}$ is a measurement. 
We construct the Hamiltonian of the battery system as follows:
\begin{equation}
    H_{n}^{X}
    =\sum_{j=0}^{J}\frac{1}{\beta}
    \log\frac{1}{\Tr[M_{n,j}^{\delta}\sigma_n^{\Phi}]}
    \ket{j}\!\bra{j},
\end{equation}
where the battery consists of the levels $j\in\{0,\ldots,J\}$ for which $\Tr[M_{n,j}^{\delta}\sigma_n^{\Phi}]>0$.
By design, $\Lambda_{n}^{\delta}$ is Gibbs-preserving.

Suppose that the input state is $\rho_n$ and that the battery is prepared in $\ket{j}\!\bra{j}$.
The extracted work is then defined as follows:
\begin{equation}
    \beta W(\rho_n)=\log\frac{1}{\bra{j}\mu_n^X\ket{j}},\label{eq:uni_the_extractable_work}
\end{equation}
where $\mu_n^X$ is the Gibbs state of the battery system, with the corresponding Hamiltonian given by $H_{n}^{X}$.
See Ref.~\cite[Lemma S.6]{watanabe_universal_2026} for the equivalence of the extractable work with a work storage and that with a battery system.\\

To extract as much work as possible from unknown correlated states, the choice of the measurement $\{M_{n,j}^{\delta}\}_{j=0}^{J}$ is thus important, and here we use the Hayashi--Ito projection as a core building block. \\

Before explaining it in detail, let us briefly introduce some notations. 
We denote the set of sequences of quantum states as $\Omega=\{\widehat{P}^{\theta}=\{\rho_n^\theta\}_{n=1}^\infty\mid \theta\in\Theta\}$, where $\Theta$ is a parameter space. 
We suppose that $\Omega$ has the uniform factorization property (Definition~\ref{defn:uniform_factorization}). 
We denote the translation-invariant local interaction of the system by $\Phi$ and the induced Gibbs state sequence by $\widehat{\Sigma}^{\Phi}=\{\sigma_n^{\Phi}\}_{n=1}^\infty$.
We denote $\eta$ as a  common factorization constant for $\Omega$ and $\{\widehat{\Sigma}^{\Phi}\}$. 
Fix the accuracy $\delta>0$ and let $a_j=j\delta$.
Let $L_{\mathrm{max}}$ be 
\begin{equation}
    L_{\mathrm{max}}\coloneqq \max_{\theta\in \Theta}D^{\infty}(\widehat{P}^{\theta}\|\widehat{\Sigma}^{\Phi}), 
\end{equation}
and denote $J=\lfloor L_{\mathrm{max}}/\delta\rfloor$. 
For $j=0,\ldots,J$, define
\begin{equation}
    \Theta_j
    \coloneqq
    \left\{\theta\in\Theta\,\middle|\,
    D^{\infty}(\widehat{P}^{\theta}\|\widehat{\Sigma}^{\Phi})\geq a_j
    \right\}.\label{eq:Theta_j}
\end{equation}
Let $\mH_m=\mH^{\otimes m}$ be the unit block Hilbert space and define the corresponding set of quantum states on $m$ sites by
\begin{equation}
    S_j\coloneqq\{\rho_m^{\theta}\in\mD(\mH_m)\mid\theta\in\Theta_j\}.\label{eq:Set_j}
\end{equation}

We are now in a position to present our measurement. 
Our measurement is the difference of two Hayashi--Ito projections corresponding to $S_j$ and $S_{j+1}$. 

We denote the Hayashi--Ito projection on $(\mH_m)^{\otimes k}$ with respect to $S_j$ and $(\sigma_m^{\Phi})^{\otimes k}$ as $T_{k,\alpha_n,r'_n}^{S_j}$, where, 
\begin{align}
    m&=\lfloor\log\log n\rfloor,\quad
    k=\left\lfloor\frac{n-1}{m}\right\rfloor,\quad
    l=n-mk,\\
    \alpha_n&=1-\frac{1}{\sqrt m},\quad
    r_n=\frac{1}{\sqrt n},\quad
    r'_n=(m+l/k)r_n+\log\eta .
\end{align}
Note that $\eta$ is a common factorization constant for $\Omega$ and $\{\widehat{\Sigma}^{\Phi}\}$. 
The parameters $m,k,l$ depend on $n$ to deal with the block-i.i.d.\ structure.
The parameters $\alpha_n,r_n,r'_n$ depend on $n$ so that the sandwiched Rényi divergence rate approaches the relative entropy rate as $n$ goes to infinity. 
We set $T_{k,\alpha_n,r'_n}^{S_0}=I_{mk}$ and $T_{k,\alpha_n,r'_n}^{S_{J+1}}=0$.
Since $S_0\supseteq S_1\supseteq\cdots\supseteq S_J$, Eq.~\eqref{eq:Hayashi_Ito_nested} gives
\begin{equation}
    I_{mk}=T_{k,\alpha_n,r'_n}^{S_0}
    \geq T_{k,\alpha_n,r'_n}^{S_1}
    \geq\cdots\geq T_{k,\alpha_n,r'_n}^{S_J}
    \geq T_{k,\alpha_n,r'_n}^{S_{J+1}}=0 .
\end{equation}
We then define the measurement as
\begin{equation}
    M_{n,j}^{\delta}
    \coloneqq
   T_{k,\alpha_n,r'_n}^{S_j}\otimes I_l
    -T_{k,\alpha_n,r'_n}^{S_{j+1}}\otimes I_l
    \geq0,\qquad j=0,\ldots,J .\label{eq:uni_the_measurment}
\end{equation}
By definition, $\sum_{j=0}^J M_{n,j}^{\delta}=I_n$, and therefore $\{M_{n,j}^{\delta}\}_{j=0}^J$ is a measurement.
Note that the measurement is independent of the input state.

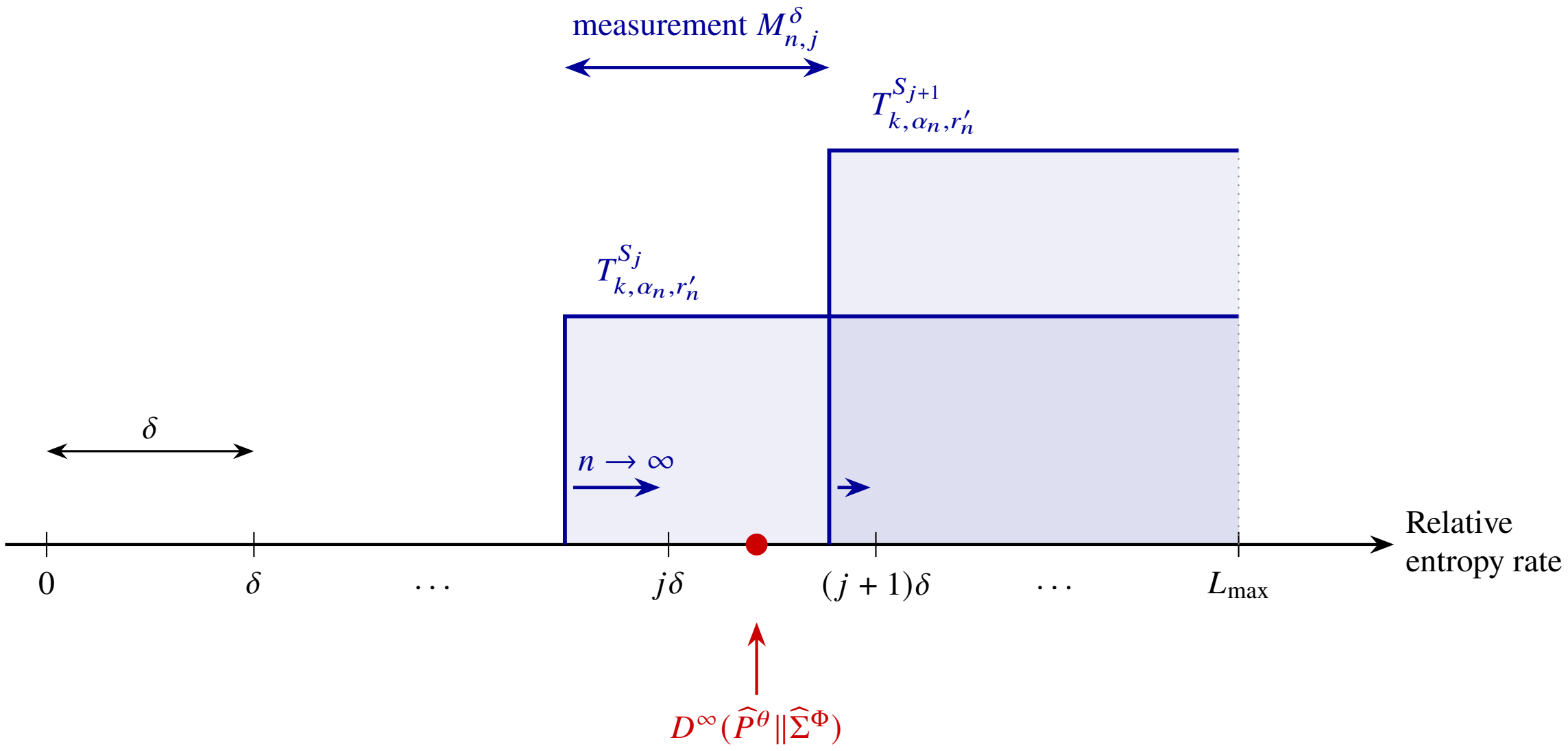
\begin{figure}
    \centering
    \begin{tikzpicture}[
      >=Stealth,
      test/.style={draw=blue!60!black, line width=1.1pt},
      nshift/.style={->, draw=blue!60!black, line width=0.9pt},
      inp/.style={draw=red!80!black, line width=1.1pt},
    ]
    \def\xZ{0}      
    \def\xA{2}      
    \def\xj{6}      
    \def\xjp{8}     
    \def\xD{11.5}   
    \def\wj{5.0}    
    \def\wjp{7.55}  
    \def\lo{6.45}   
    \def\hi{8.3}    
    \def\hj{2.2}    
    \def\hjp{3.8}   
    
    \fill[blue!60!black, fill opacity=0.07] (\wj,0) rectangle (\xD,\hj);
    \fill[blue!60!black, fill opacity=0.07] (\wjp,0) rectangle (\xD,\hjp);
    
    \draw[->, line width=0.8pt] (-0.4,0) -- (13,0);
    \node[right, align=left] at (13,0) {Relative\\entropy rate};
    \foreach \x/\lab in {\xZ/0, \xA/\delta, \xj/j\delta, \xjp/(j+1)\delta, \xD/L_{\max}}{
      \draw (\x,-0.12) -- (\x,0.12);
      \node[below] at (\x,-0.15) {$\lab$};
    }
    \node at (3.75,-0.45) {$\cdots$};
    \node at (9.75,-0.45) {$\cdots$};
    
    \draw[<->, line width=0.6pt] (\xZ,0.9) -- node[above]{$\delta$} (\xA,0.9);
    
    \def\xin{6.85}
    \node[circle, fill=red!80!black, inner sep=0pt, minimum size=6pt] at (\xin,0) {};
    \draw[->, inp, line width=0.8pt] (\xin,-1.45) -- (\xin,-0.75);
    \node[below, red!80!black] at (\xin,-1.45)
      {$D^{\infty}(\widehat{P}^{\theta}\|\widehat{\Sigma}^{\Phi})$};
    
    \draw[test] (\wj,0) -- (\wj,\hj) -- (\xD,\hj);
    \node[blue!60!black, above right] at (\wj+0.2,\hj+0.05) {$T_{k,\alpha_n,r'_n}^{S_j}$};
    
    \draw[test] (\wjp,0) -- (\wjp,\hjp) -- (\xD,\hjp);
    \node[blue!60!black, above right] at (\wjp+0.3,\hjp+0.05) {$T_{k,\alpha_n,r'_n}^{S_{j+1}}$};
    
    \draw[nshift] (\wj+0.08,0.55) -- (\xj-0.08,0.55);
    \node[blue!60!black, above right, font=\small, inner xsep=0pt] at (\wj+0.12,0.6) {$n\to\infty$};
    \draw[nshift] (\wjp+0.08,0.55) -- (\xjp-0.05,0.55);
    
    \draw[dotted, gray] (\xD,0) -- (\xD,\hjp);
    
    \draw[<->, draw=blue!60!black, line width=0.9pt] (\wj,4.6) -- (\wjp,4.6);
    \node[blue!60!black, above] at ({(\wj+\wjp)/2},4.65) {measurement $M_{n, j}^{\delta}$};
    
    \end{tikzpicture}
    \caption{The schematic picture of our measurement.
    The Hayashi--Ito projection $T_{k,\alpha_n,r'_n}^{S_j}$ accepts quantum states whose relative entropy rate is above the threshold (represented by $R_{n,\alpha_n,r'_n}^{S_{j}}$ of Eq.~\eqref{eq:R_n_alpha_r}) of the projection. 
    The threshold approaches $j\delta$ as $n$ tends to infinity, and quantum states with a relative entropy rate below $j\delta$ are excluded. 
    The measurement $M_{n,j}^{\delta}=T_{k,\alpha_n,r'_n}^{S_j}-T_{k,\alpha_n,r'_n}^{S_{j+1}}$ detects with high probability the unknown sequence of quantum states whose relative entropy rate $D^{\infty}(\widehat{P}^{\theta}\|\widehat{\Sigma}^{\Phi})$ is in the bin $[j\delta,(j+1)\delta)$. } 
    \label{fig:uni_work_measurements}
\end{figure}

We apply this measurement Eq.~\eqref{eq:uni_the_measurment} in our protocol Eq.~\eqref{eq:uni_the_protocol}. 
Intuitively, due to the subtraction form in Eq.~\eqref{eq:uni_the_measurment}, the measurement outcome $M_{n,j}^{\delta}$ is observed with high probability if the relative entropy rate of the unknown input lies in the bin $[j\delta,(j+1)\delta)$. 
Thus, the extracted work is given by Eq.~\eqref{eq:uni_the_extractable_work}, and we also show that the rate of the extracted work approaches $j\delta$, meaning that the work, arbitrarily close to its relative entropy rate, is extracted.  
We actually prove these in Appendix~\ref{subsec:when_the_unknown_input_satisfies_the_uniform_fact}. 
See also Figure~\ref{fig:uni_work_measurements}.

\subsection{Evaluation of the protocol}\label{subsec:when_the_unknown_input_satisfies_the_uniform_fact}
Now we analyze our protocol and see that the optimal work is extracted from the unknown input through the strategy. 
After that, we see that our protocol can be applied to the unknown i.i.d. states and unknown Gibbs states. \\

For our protocol to work properly, we make some assumptions.
We suppose the set of sequences of quantum states $\Omega$ to have the uniform factorization property. 
We let $\eta$ be a common factorization constant for $\Omega$ and $\{\widehat{\Sigma}^{\Phi}\}$.
The set of Gibbs states with bounded interaction range and strength $\Omega_{r, K}$ satisfies this property (Lemma \ref{lem:the_set_satisfies_uniform_factorization}). 

We also assume that, for any $\widehat{P}^\theta\in\Omega$, the sandwiched Rényi divergence rate $\alpha\mapsto\widetilde{D}^{\infty}_{\alpha}(\widehat{P}^{\theta}\|\widehat{\Sigma}^{\Phi})$ is continuous at $\alpha=1$, in the sense that
    \begin{equation}
    \lim_{\alpha\nearrow1}\widetilde{D}_{\alpha}^{\infty}(\widehat{P}^{\theta}\|\widehat{\Sigma}^{\Phi})
    =\lim_{\gamma\searrow1}\widetilde{D}_{\gamma}^{\infty}(\widehat{P}^{\theta}\|\widehat{\Sigma}^{\Phi})
    =D^{\infty}(\widehat{P}^{\theta}\|\widehat{\Sigma}^{\Phi}).
\end{equation}
\begin{myrem}
    This is a non-trivial assumption for the divergence rate, whereas the sandwiched Rényi divergence itself is always continuous at $\alpha=1$. 
    As we saw in Lemma~\ref{lem:Petz_sandwiched_rate_converge_to_KL-div_rate}, for Gibbs states with translation-invariant local interactions, this property holds. 
\end{myrem}

For technical reasons, we also assume that the parameter space specifying the unknown states, $\Theta$, is nonempty and compact.
We also assume that, for each fixed block length $m$, the map $\theta\mapsto\rho_m^{\theta}$ from $\Theta$ to $\mD(\mH^{\otimes m})$ is continuous with respect to the trace norm on $\mD(\mH^{\otimes m})$.
Finally we assume that the image of $\theta\mapsto D^{\infty}(\widehat{P}^{\theta}\|\widehat{\Sigma}^{\Phi})$ is the interval $[0,L_{\mathrm{max}}]$. 
\\

Theorem~\ref{Lett_thm_universal_extractable_work} in the main text follows from Theorem~\ref{Thm:generalcondition_unv_work_extraction} below.

\begin{mythm}\label{Thm:generalcondition_unv_work_extraction}
    Let $\Omega=\{\widehat{P}^{\theta}\ |\ \theta\in\Theta\}$ be the set of sequences of states satisfying the uniform factorization property. 
    Suppose that, for any $\widehat{P}^{\theta}\in\Omega$, the sandwiched Rényi divergence rate is continuous at $\alpha=1$.
    Then, for any accuracy $\delta>0$, the universal work extraction rate $W^{\infty}_{\mathrm{unv}}$ such that $0\leq D^{\infty}(\widehat{P}^{\theta}\|\widehat{\Sigma}^{\Phi})- \beta W^{\infty}_{\mathrm{unv}}(\widehat{P}^{\theta})<\delta$ for any parameter $\theta\in\Theta$ is achievable. 
\end{mythm}

\begin{proof}
We show that the protocol constructed in Appendix~\ref{subsec:construction_of_the_protocol} achieves this universal rate. 

We start by evaluating the error: whether the probability of measuring $M_{n,j}^{\delta}$ approaches 1 under the assumption that the sandwiched Rényi divergence rate is continuous at $\alpha=1$ and that the relative entropy rate is in the bin $[j\delta,(j+1)\delta)$.  
Then we can guarantee that $F(\Lambda(\rho_n^{\theta}),\ket{j}\!\bra{j})\geq 1-\varepsilon$ for sufficiently large $n$. 
After that, we evaluate the extracted work rate. 
From the construction of the battery, the extracted work is $-\log\Tr[M_{n,j}^{\delta}\sigma_n^\Phi]/\beta$, and we evaluate the limsup and liminf of these quantities.  

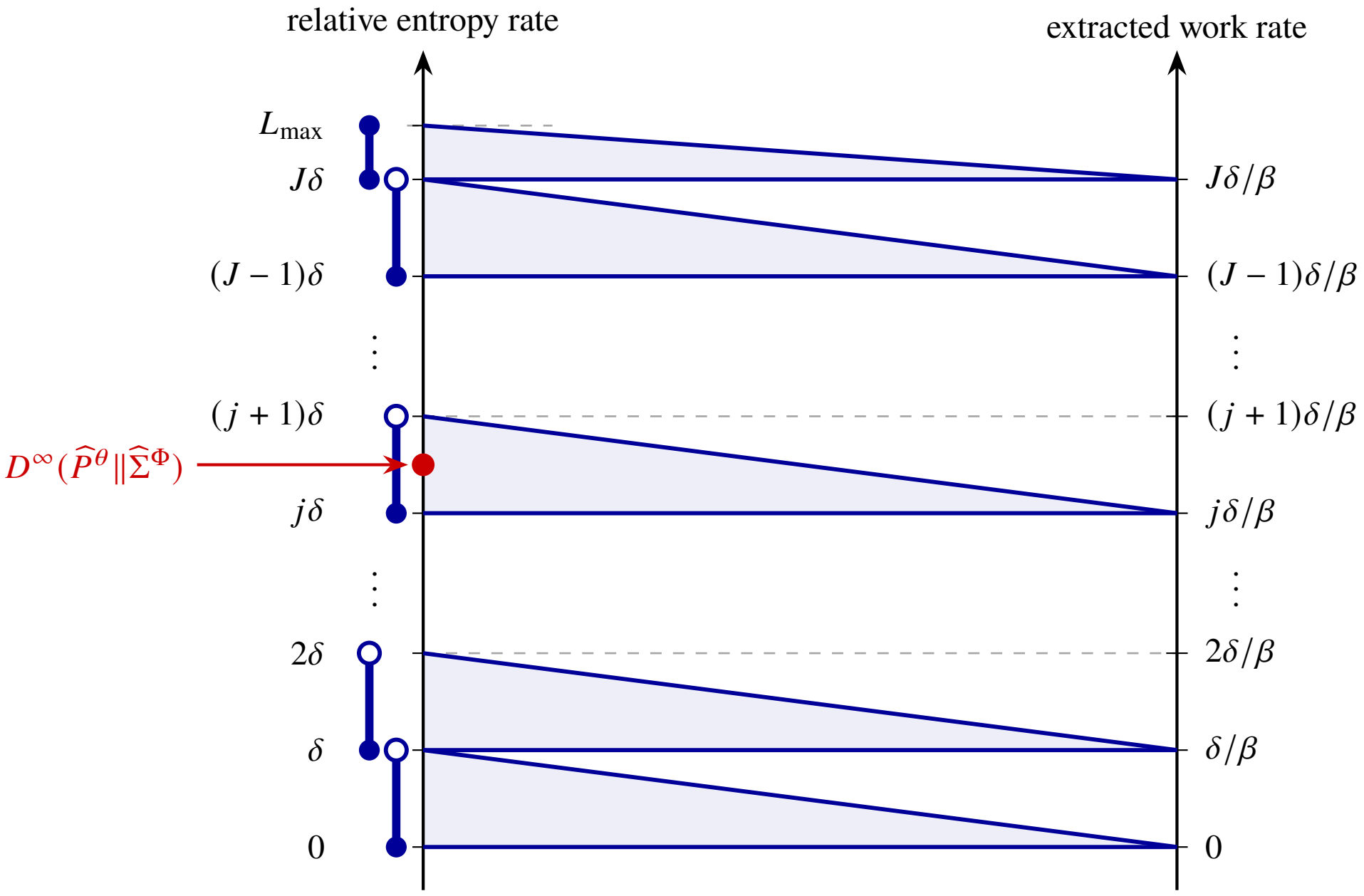
\begin{figure}
    \centering

    \begin{tikzpicture}[
      >=Stealth,
      map/.style={draw=blue!60!black, line width=1.1pt},
      wedge/.style={fill=blue!60!black, fill opacity=0.07, draw=none},
      lvl/.style={dashed, gray!70, line width=0.5pt},
      bar/.style={blue!60!black, line width=2.2pt},
      closedpt/.style={circle, fill=blue!60!black, inner sep=0pt, minimum size=5.5pt},
      openpt/.style={circle, draw=blue!60!black, fill=white, line width=1.1pt, inner sep=0pt, minimum size=5.5pt},
    ]
    \def\R{7}         
    \def\yZ{0}        
    \def\yA{0.9}      
    \def\yB{1.8}      
    \def\yj{3.1}      
    \def\yjp{4.0}     
    \def\yJm{5.3}     
    \def\yJ{6.2}      
    \def\yD{6.7}      
    \def\yInput{3.55} 
    
    \foreach \lo/\hi in {\yZ/\yA, \yA/\yB, \yj/\yjp, \yJm/\yJ, \yJ/\yD}{
      \fill[wedge] (0,\lo) -- (0,\hi) -- (\R,\lo) -- cycle;
    }
    
    \foreach \y in {\yZ,\yA,\yB,\yj,\yjp,\yJm,\yJ}{
      \draw[lvl] (0,\y) -- (\R,\y);
    }
    \draw[lvl] (-0.15,\yD) -- (1.2,\yD); 
    
    \draw[->, line width=0.8pt] (0,-0.4) -- (0,7.4);
    \draw[->, line width=0.8pt] (\R,-0.4) -- (\R,7.4);
    \node[above, align=center] at (0,7.4) {relative entropy rate};
    \node[above, align=center] at (\R,7.4) {extracted work rate};
    
    \foreach \y/\lab in {\yZ/0, \yA/\delta, \yB/2\delta, \yj/j\delta, \yjp/(j+1)\delta,
                         \yJm/(J-1)\delta, \yJ/J\delta, \yD/L_{\max}}{
      \draw (-0.1,\y) -- (0.1,\y);
      \node[left] at (-0.8,\y) {$\lab$};
    }
    \foreach \y/\lab in {\yZ/0, \yA/{\delta/\beta}, \yB/{2\delta/\beta}, \yj/{j\delta/\beta}, \yjp/{(j+1)\delta/\beta},
                         \yJm/{(J-1)\delta/\beta}, \yJ/{J\delta/\beta}}{
      \draw (\R-0.1,\y) -- (\R+0.1,\y);
      \node[right] at (\R+0.15,\y) {$\lab$};
    }
    
    \node at (-0.45,2.5) {$\vdots$};
    \node at (\R+0.55,2.5) {$\vdots$};
    \node at (-0.45,4.7) {$\vdots$};
    \node at (\R+0.55,4.7) {$\vdots$};
    
    \foreach \lo/\hi in {\yZ/\yA, \yA/\yB, \yj/\yjp, \yJm/\yJ, \yJ/\yD}{
      \draw[map] (0,\lo) -- (\R,\lo);
      \draw[map] (0,\hi) -- (\R,\lo);
    }
    
    \foreach \lo/\hi/\x in {\yZ/\yA/-0.25, \yA/\yB/-0.5, \yj/\yjp/-0.25, \yJm/\yJ/-0.25}{
      \draw[bar] (\x,\lo) -- (\x,\hi);
      \node[closedpt] at (\x,\lo) {};
      \node[openpt]   at (\x,\hi) {};
    }
    \draw[bar] (-0.5,\yJ) -- (-0.5,\yD);
    \node[closedpt] at (-0.5,\yJ) {};
    \node[closedpt] at (-0.5,\yD) {};
    
    \draw[->, draw=red!80!black, line width=0.8pt] (-2.1,\yInput) -- (-0.14,\yInput);
    \node[left, red!80!black] at (-2.1,\yInput) {$D^{\infty}(\widehat{P}^{\theta}\|\widehat{\Sigma}^{\Phi})$};
    \node[circle, fill=red!80!black, inner sep=0pt, minimum size=6pt] at (0,\yInput) {};
    
    \end{tikzpicture}
    \caption{The schematic picture of universal work extraction.
    If the relative entropy rate of the unknown input is in the bin $[j\delta, (j+1)\delta)$, our universal protocol extracts $j\delta/\beta$ of the work per site. 
    Our protocol allows any $\delta>0$ and thus extracted work can be made arbitrarily close to the relative entropy rate. }
    \label{fig:uni_work_extraction}
\end{figure}

\paragraph{Probability of measuring the right bin.}\,---\,
Let us start by evaluating the probability of measuring the correct bin for the unknown input state.
Recall that 
\begin{equation}
    M_{n,j}^{\delta}=T_{k,\alpha_n,r'_n}^{S_j}\otimes I_l-T_{k,\alpha_n,r'_n}^{S_{j+1}}\otimes I_l. 
\end{equation}
Therefore to show $\lim_{n\to\infty}\Tr[\rho_n^{\theta}M_{n,j}^{\delta}]=1$, we can just compute $\lim_{n\to\infty}\Tr[\rho_n^{\theta}T_{k,\alpha_n,r'_n}^{S_j}\otimes I_l]=1$ and $\lim_{n\to\infty}\Tr[\rho_n^{\theta}T_{k,\alpha_n,r'_n}^{S_{j+1}}\otimes I_l]=0$ separately.  

We start from $\lim_{n\to\infty}\Tr[\rho_n^{\theta}T_{k,\alpha_n,r'_n}^{S_j}\otimes I_l]=1$. 
We suppose that the parameter $\theta$ of the unknown input lies in $\Theta_j$ (Eq.~\eqref{eq:Theta_j}), so that $\rho_m^{\theta}\in S_j$ (Eq.~\eqref{eq:Set_j}).
Then we get
\begin{equation}
    \Tr[\rho_n^{\theta}(I_n-T_{k,\alpha_n,r'_n}^{S_j}\otimes I_l)]\overset{(a)}{\leq} \eta^k \Tr[(\rho_m^{\theta})^{\otimes k}(I_{mk}-T_{k,\alpha_n,r'_n}^{S_j})]\overset{(b)}{\leq} e^{k\log\eta}e^{-kr'_n}=e^{-nr_n}=e^{-\sqrt{n}},  
\end{equation}
where in Step~(a) we used the uniform factorization property, and in Step~(b) it is due to Eq.~\eqref{eq:Hayashi--Ito_finite_range_evaluation}. 
Thus, $\Tr[\rho_n^{\theta}T_{k,\alpha_n,r'_n}^{S_j}\otimes I_l]$ approaches 1, with an error bound $e^{-\sqrt{n}}$ that is independent of the input in $\Omega$. \\

We then move to $\lim_{n\to\infty}\Tr[\rho_n^{\theta}T_{k,\alpha_n,r'_n}^{S_{j+1}}\otimes I_l]=0$.  
To prove this, we use the converse part of Corollary~\ref{cor:uni-factorization_composite_stein_exponent}. 
For that purpose, and for the convenience of the discussion in the latter part of the proof, we calculate $-\frac1n\log\Tr\bigl[(T_{k,\alpha_n,r'_n}^{S_i}\otimes I_l)\sigma_n^{\Phi}\bigr]$ for $i=1,2,..., J$:
\begin{align}
    &\liminf_{n\to\infty}
    -\frac1n\log\Tr\bigl[(T_{k,\alpha_n,r'_n}^{S_i}\otimes I_l)\sigma_n^{\Phi}\bigr]\\
    &\overset{(a)}{\geq}     \liminf_{n\to\infty}
    -\frac1n\log\Tr\bigl[(T_{k,\alpha_n,r'_n}^{S_i}\otimes I_l)\eta^k(\sigma_m^{\Phi})^{\otimes k}\otimes\sigma_l^{\Phi}\bigr]\label{eq:Similar_calc_start}
    \\
     &= \liminf_{n\to\infty}
    -\frac{mk}{n}\frac{1}{m} \left(\frac{1}{k}\log\Tr\bigl[T_{k,\alpha_n,r'_n}^{S_i}(\sigma_m^{\Phi})^{\otimes k}\bigr]+\log\eta\right)
    \\
    &\overset{(b)}{\geq}
    \liminf_{n\to\infty}\frac1m
    \left(
        \min_{\theta'\in \Theta_i}\widetilde{D}_{\alpha_n}(\rho^{\theta'}_m\|\sigma_m^{\Phi})
        -\frac{\alpha_n r'_n}{1-\alpha_n}
        -{\log\eta}
        -\frac{(d^{m}+2)(d^m-1)}{k}\log(k+1)
    \right)
    \\
    &\overset{(c)}{=}
    \liminf_{m\to\infty}\min_{\theta'\in \Theta_i}
    \frac1m\widetilde{D}_{1-1/\sqrt m}(\rho^{\theta'}_m\|\sigma_m^{\Phi})
    \\
    &\geq
    \sup_{1/2\leq\alpha<1}
    \liminf_{m\to\infty}\min_{\theta'\in \Theta_i}
    \frac1m\widetilde{D}_{\alpha}(\rho^{\theta'}_m\|\sigma_m^{\Phi})
    \\
    &\overset{(d)}{=}
    \sup_{1/2\leq\alpha<1}\min_{\theta'\in\Theta_i}
    \widetilde{D}_{\alpha}^{\infty}(\widehat{P}^{\theta'}\|\widehat{\Sigma}^{\Phi})\label{eq:Similar_calc_end}
    \\
    &\overset{(e)}{=}
    \min_{\theta'\in\Theta_i}\sup_{1/2\leq\alpha<1}
    \widetilde{D}_{\alpha}^{\infty}(\widehat{P}^{\theta'}\|\widehat{\Sigma}^{\Phi})
    \geq a_i .
    \label{eq:uf_reference_exponent}
\end{align}
In Step~(a), we used factorization property of the Gibbs state $\widehat{\Sigma}^{\Phi}=\{\sigma_n^\Phi\}$.
In Step~(b), we used a finite-range bound of the Hayashi--Ito projection \eqref{eq:Hayashi--Ito_finite_range_evaluation}. 
In Step~(c), we used the evaluation
\begin{equation}
    \frac{\alpha_n r'_n}{m(1-\alpha_n)}
    =
    \frac{\sqrt m-1}{\sqrt n}\left(1+\frac{l}{mk}\right)
    +\frac{\sqrt m-1}{m}\log\eta
    \longrightarrow0, 
\end{equation}
where $m=\lfloor\log\log n\rfloor$, $k=\lfloor(n-1)/m\rfloor$, $l=n-mk$, together with
\begin{equation}
    \frac{\log\eta}{m}=\frac{\log\eta}{\lfloor\log\log n\rfloor}\longrightarrow0, \quad \frac{(d^{m}+2)(d^m-1)}{mk}\log(k+1)=\frac{\text{poly}(\log n)}{mk}\longrightarrow0. 
\end{equation}
In Step~(d), we used Lemma~\ref{lem:SandwichedRenyi_commuting_inf_and_lim}.
In Step~(e), we used Mosonyi--Hiai minimax theorem~\cite{Mosonyi_2011} (Lemma~\ref{lem:Mosonyi_Hiai_minimax}), which is applicable because $\Theta_i$ is compact (Lemma~\ref{lem:fact_Theta_compact}), the rate is continuous in $\theta'$ for each fixed $\alpha$ (Lemma~\ref{lem:fact_sandwiched_continuity}), and it is monotone in $\alpha$ (Proposition~\ref{prop:rate_convexity_monotonicity}).
The last inequality follows from the definition of $\Theta_i$.

In the case $i=j+1$, $\liminf_{n\to\infty}-\frac1n\log\Tr\bigl[(T_{k,\alpha_n,r'_n}^{S_{j+1}}\otimes I_l)\sigma_n^{\Phi}\bigr]\geq a_{j+1}>D^{\infty}(\widehat{P}^{\theta}\|\widehat{\Sigma}^{\Phi})$, and using the converse part of Corollary~\ref{cor:uni-factorization_composite_stein_exponent} we obtain
\begin{equation}
    \lim_{n\to\infty}
    \Tr\bigl[(T_{k,\alpha_n,r'_n}^{S_{j+1}}\otimes I_l)\rho_n^\theta\bigr]=0 .
    \label{eq:uf_upper_test}
\end{equation}
Note that the speed of convergence depends on the unknown input $\widehat{P}^\theta$, which makes the error of our protocol pointwise convergent. 

Combining these calculations, we finally get 
\begin{equation}
    \Tr[\rho_n^\theta M_{n,j}^{\delta}]
    =
    \Tr\bigl[(T_{k,\alpha_n,r'_n}^{S_j}\otimes I_l)\rho_n^\theta\bigr]
    -\Tr\bigl[(T_{k,\alpha_n,r'_n}^{S_{j+1}}\otimes I_l)\rho_n^\theta\bigr]
    \longrightarrow 1.  
    \label{eq:uf_battery_fidelity}
\end{equation}
Therefore, $F(\Lambda_{n}^{\delta}(\rho_n^\theta),\ket{j}\!\bra{j})\to1$ for each fixed $\widehat{P}^\theta\in\Omega$.

\paragraph{Evaluation of the extracted work.}\,---\,
We then consider the evaluation of the extracted work rate. 
Now that the probability of measuring $j$ is high enough for sufficiently large $n$, we compute $-\frac1n\log\Tr[M_{n,j}^{\delta}\sigma_n^{\Phi}]/\beta$, which is the extracted work in our battery construction. 

We first obtain lower bounds. 
Since $M_{n,j}^{\delta}\leq T_{k,\alpha_n,r'_n}^{S_j}\otimes I_l$, Eq.~\eqref{eq:uf_reference_exponent} gives
\begin{equation}
    \liminf_{n\to\infty}
    \left(-\frac1n\log\Tr[M_{n,j}^{\delta}\sigma_n^{\Phi}]\right)
    \geq a_j ,\label{eq:uf_work_rate_lowerbound}
\end{equation}
where the bound for $j=0$ follows from $a_0=0$.

For the upper bound, fix $\gamma>1$ and apply the data-processing inequality of the sandwiched R\'enyi divergence (Eq.~\eqref{eq:sandwiched_DPI_start}--Eq.~\eqref{eq:sandwiched_DPI_end}) with $T_n=M_{n,j}^{\delta}$.
\begin{equation}
    -\frac1n\log\Tr[M_{n,j}^{\delta}\sigma_n^{\Phi}]
    \leq
    \frac1n\widetilde{D}_{\gamma}(\rho_n^\theta\|\sigma_n^{\Phi})
    -\frac{\gamma}{\gamma-1}\frac1n\log\Tr[M_{n,j}^{\delta}\rho_n^{\theta}].
\end{equation}
By Eq.~\eqref{eq:uf_battery_fidelity}, $\Tr[M_{n,j}^{\delta}\rho_n^\theta]\to1$, so the last term tends to zero for each fixed $\gamma>1$.
Taking the limsup as $n\to\infty$ and then letting $\gamma\searrow1$, we obtain for any unknown state $\widehat{P}^\theta\in\Omega$ such that $\theta\in\Theta_j\setminus\Theta_{j+1}$, 
\begin{equation}
    \limsup_{n\to\infty}-\frac1n\log\Tr[M_{n,j}^{\delta}\sigma_n^{\Phi}]
    \leq \lim_{\gamma\searrow1}\widetilde{D}_{\gamma}^{\infty}(\widehat{P}^{\theta}\|\widehat{\Sigma}^{\Phi})={D}^{\infty}(\widehat{P}^{\theta}\|\widehat{\Sigma}^{\Phi}). 
    \label{eq:uf_work_rate}
\end{equation}
Since the upper bound of Eq.~\eqref{eq:uf_work_rate} holds for any $\theta\in\Theta_j\setminus\Theta_{j+1}$, taking the infimum over $\theta$ and using the assumption that the image of $\theta\mapsto D^{\infty}(\widehat{P}^{\theta}\|\widehat{\Sigma}^{\Phi})$ is $[0,L_{\mathrm{max}}]$, which gives $\inf_{\theta\in\Theta_j\setminus\Theta_{j+1}}D^{\infty}(\widehat{P}^{\theta}\|\widehat{\Sigma}^{\Phi})=a_j$, we obtain
\begin{equation}
    \limsup_{n\to\infty}\left(-\frac1n\log\Tr[M_{n,j}^{\delta}\sigma_n^{\Phi}]\right)
    \leq a_j. \label{eq:uf_work_rate_upperbound}
\end{equation} 
Combining Eq.~\eqref{eq:uf_work_rate_lowerbound} and Eq.~\eqref{eq:uf_work_rate_upperbound}, we thus obtain
\begin{equation}
    \lim_{n\to\infty}\left(-\frac1n\log\Tr[M_{n,j}^{\delta}\sigma_n^{\Phi}]\right)
    = a_j.   
\end{equation}

To summarize, the protocol prepares the level $\ket{j}$ with fidelity tending to 1, and the extracted work is $a_j/\beta$.  
\end{proof}

We now explain how unknown i.i.d. states satisfy the condition of Theorem~\ref{Thm:generalcondition_unv_work_extraction}. 
For i.i.d. inputs, we take the one-site state $\rho\in\mD(\mH)$ as the parameter and equip $\mD(\mH)$ with the trace norm.
This parameter space is compact, and the map $\rho\mapsto\rho^{\otimes m}$ is trace-norm continuous for every fixed $m$.
For $\widehat{P}=\{\rho^{\otimes n}\}_{n=1}^\infty$ and a faithful i.i.d.\ reference $\widehat{\Sigma}=\{\sigma^{\otimes n}\}_{n=1}^\infty$, additivity gives $\widetilde{D}_{\alpha}^{\infty}(\widehat{P}\|\widehat{\Sigma})=\widetilde{D}_{\alpha}(\rho\|\sigma)$, whose two one-sided limits at $\alpha=1$ both equal $D(\rho\|\sigma)$.
Moreover, $\rho\mapsto D(\rho\|\sigma)$ is continuous on the connected set $\mD(\mH)$ and vanishes at $\rho=\sigma$, so its image is the interval $[0,L_{\mathrm{max}}]$.
Thus the protocol is effective for the case when the input state is an unknown i.i.d. state. \\

We explain how unknown Gibbs states satisfy the condition of Theorem~\ref{Thm:generalcondition_unv_work_extraction}. 
For Gibbs inputs, we take the interaction $\Psi\in\mI_{r, K}$ as the parameter and equip $\mI_{r, K}$ with the interaction norm Eq.~\eqref{eq:interaction_norm}.
The parameter space $\mI_{r, K}$ is compact, and the map $\Psi\mapsto\rho_m^{\Psi}$ is trace-norm continuous for every fixed $m$, since the finite-volume Hamiltonian depends linearly on $\Psi$ and $\rho_m^{\Psi}$ is its normalized Gibbs state.
For the Gibbs input set $\Omega_{r, K}=\{\widehat{P}^{\Psi}\mid\Psi\in\mI_{r,K}\}$ and the reference $\widehat{\Sigma}^{\Phi}$, the uniform factorization property follows from Lemma~\ref{lem:the_set_satisfies_uniform_factorization}.
Also, by Lemma~\ref{lem:Petz_sandwiched_rate_converge_to_KL-div_rate}, the sandwiched Rényi divergence rates between the Gibbs states are continuous at $\alpha=1$.
Since $\Psi\mapsto D^{\infty}(\widehat{P}^{\Psi}\|\widehat{\Sigma}^{\Phi})$ is both the supremum over $\alpha<1$ and the infimum over $\gamma>1$ of the continuous rates in Lemma~\ref{lem:fact_sandwiched_continuity}, it is continuous. 
As it vanishes at $\Phi\in\mI_{r,K}$ and $\mI_{r,K}$ is connected, its image is $[0,L_{\mathrm{max}}]$.
Thus, the protocol is effective when the input state is an unknown Gibbs state with bounded interaction range and strength.

\subsection{On the convergence of the error}\label{subsec:on_the_convergence_of_the_error}
We now mention the convergence of the error of our protocol. 
Related to this, we begin by considering the case in which the unknown input state lies on the boundary of the bin. \\

Our protocol is effective even when the unknown input has its relative entropy rate on the boundary of the bin, i.e., the case when the input $\widehat{P}^{\theta}$ satisfies $D^{\infty}(\widehat{P}^{\theta}\|\widehat{\Sigma}^{\Phi})=j\delta$. 
This seems to contradict Ref.~\cite[Appendix C.4]{watanabe_universal_2026}, in which the strategy fails to extract work when the unknown input lies on the boundary of the measurements.
The major difference between our protocol and theirs is the choice of the measurements; ours use the Hayashi--Ito projections, whose separating ``wall'' moves with $n$ (see also Figure~\ref{fig:uni_work_measurements} for intuition), whereas theirs use measurements based on types with a fixed ``wall.''
Due to the moving ``wall'', our strategy has a slight margin to accept states whose relative entropy rate is below threshold $j\delta$, but as $n$ increases, the wall asymptotically approaches $j\delta$, and the states below the wall are excluded, although the states whose relative entropy rate is exactly on the threshold are accepted. \\

Due to this margin, our protocol is pointwise convergent; the experimenter does not know how large $n$ should be to extract the required amount of work. 
Intuitively, this is because the experimenter has no information about the input state, and thus does not know how large $n$ should be to exclude the possibility of accepting the bin $[(j+1)\delta,(j+2)\delta)$, while the actual relative entropy rate of the input is in $[j\delta,(j+1)\delta)$. 
In the proof of Theorem~\ref{Thm:generalcondition_unv_work_extraction}, this is expressed in the confirmation of Eq.~\eqref{eq:uf_upper_test}, where we prove $\Tr[(T_{k,\alpha_n,r'_n}^{S_{j+1}}\otimes I_l)\rho_n^{\theta}]\to 0$.

\subsection{Thermal operations}\label{subsec:On_the_closure_of_thermal_operation}
Let us note that our protocol belongs to the closure of thermal operations—a subset of the Gibbs-preserving operations—if the system's Hamiltonian has no interactions. \\

When the Hamiltonian of the $n$ sites has a form
\begin{equation}
    H_n^{\Phi}=H^{\times n}\coloneqq \sum_{j=1}^n{I}^{\otimes (j-1)}\otimes {H}\otimes {I}^{\otimes (n-j)}, \label{eq:Hamiltonian_with_no_interaction}
\end{equation}
the thermal state of the system is $\sigma_n^{\Phi}=\sigma^{\otimes n}$, where $\sigma=e^{-\beta H}/\Tr[e^{-\beta H}]$. 
Recall that the Hayashi--Ito projection we take for the protocol is with respect to $(\sigma_m^{\Phi})^{\otimes k}$ as we saw in Appendix~\ref{subsec:construction_of_the_protocol}, where $\sigma_m^{\Phi}$ is a thermal state on the $m$ sites of the system with interaction $\Phi$. 
Also remember that the Hayashi--Ito projection commutes with the alternative hypothesis—in our case, $(\sigma_m^{\Phi})^{\otimes k}$—as represented in Eq.~\eqref{eq:Neyman--Pearson_projection}. 
For the case where the system Hamiltonian has no interaction, $(\sigma_m^{\Phi})^{\otimes k}=\sigma_{mk}^{\Phi}=\sigma^{\otimes mk}$ holds and thus the eigenprojection taken for the Hayashi--Ito projection commutes with the system Hamiltonian $H^{\times n}$. 
This means that our protocol reduces to the classical Gibbs-preserving operation, and because the classical Gibbs-preserving operation can be implemented by the thermal operation with an infinitely large bath as shown in Refs.~\cite{horodecki_fundamental_2013, shiraishi_two_2020}, our protocol can be implemented with the closure of thermal operations if the system is non-interacting. 

On the other hand, when the system Hamiltonian has non-trivial interaction $\Phi$, the Hamiltonian of the $n$ sites has a form 
\begin{equation}
    {H}_n^{\Phi}= \sum_{j=0}^{r}\sum_{k:k+j\leq n} \big(\otimes_{i=1}^{k-1}{I}\big)\otimes {\Phi}_j\otimes \big(\otimes_{i=k+j+1}^{n}{I}\big), 
\end{equation}
instead of the form Eq.~\eqref{eq:Hamiltonian_with_no_interaction}, and therefore, in general, $(\sigma_m^{\Phi})^{\otimes k}\neq \sigma_{mk}^{\Phi}$; thus, our protocol is not guaranteed to belong to the closure of thermal operations.


\subsection{Lemmas and their proofs needed to use the Mosonyi--Hiai minimax theorem}\label{subsec:Lemmas_and_their_proofs_needed_to_use_the_Mosonyi--Hiai_minimax_theorem}
In the proof of Theorem~\ref{Thm:generalcondition_unv_work_extraction} in Appendix~\ref{sec:universal_work_extraction} (Eq.~\eqref{eq:uf_reference_exponent}) and Theorem~\ref{thm:composite_Gibbs_Stein_Lemma} in Appendix~\ref{sec:CompositeGibbsSteinLemma}, we used the following \textit{Mosonyi--Hiai minimax theorem}, originally proved in Ref. \cite{Mosonyi_2011}:

\begin{mylem}[{\cite[Corollary A.2]{Mosonyi_2011}}, Mosonyi--Hiai minimax theorem]\label{lem:Mosonyi_Hiai_minimax}
    Let $X$ be a nonempty compact topological space, 
    let $Y$ be a nonempty subset of the real line $\mathbb{R}$, 
    and let $f:\ X\times Y\to\mathbb{R}\cup\{+\infty,-\infty\}$ be a function such that
    \begin{enumerate}
        \item The function $f(\cdot,y): X\to \mathbb{R}\cup\{+\infty,-\infty\}$ is lower semi-continuous for every $y\in Y$. 
        \item The function $f(x,\cdot): Y\to \mathbb{R}\cup\{+\infty,-\infty\}$ is either monotonically increasing or monotonically decreasing for every $x\in X$. 
    \end{enumerate}
    Then, 
    \begin{equation}
        \inf_{x\in X}\sup_{y\in Y}f(x,y)=\sup_{y\in Y}\inf_{x\in X}f(x,y). 
    \end{equation}
    Furthermore, the infimum can be replaced with a minimum.
\end{mylem}
To use this minimax theorem, we prove several lemmas to show that the conditions are satisfied in our case, where the $X$ in Lemma~\ref{lem:Mosonyi_Hiai_minimax} corresponds to the parameter space $\Theta$, and $Y$ in Lemma~\ref{lem:Mosonyi_Hiai_minimax} corresponds to the $\alpha$ in the sandwiched $\alpha$-Rényi relative entropy rate of the Gibbs states. \\

In the following, let $\Theta$ be a parameter space, and let $\Omega=\{\widehat{P}^{\theta}\ |\ \theta\in\Theta\}$ be the set of sequences of states that satisfy the uniform factorization property. 
Let $\widehat{\Sigma}^{\Phi}=\{{\sigma}_n^{\Phi}\}_{n=1}^{\infty}$ be the Gibbs states corresponding to the translation-invariant local interaction $\Phi$, and let $\eta$ be the common factorization constant of $\Omega$ and $\{\widehat{\Sigma}^{\Phi}\}$.

\begin{mylem}\label{lem:SandwichedRenyi_commuting_inf_and_lim}
For every $\alpha\in [1/2,1)\cup(1,\infty)$, 
\begin{equation}
  \lim_{n\to\infty}\inf_{\theta\in\Theta}\frac{1}{n}\widetilde{D}_{\alpha}({\rho}^{\theta}_n\|{\sigma}^{\Phi}_n)=\inf_{\theta\in\Theta}\widetilde{D}^{\infty}_{\alpha}(\widehat{P}^{\theta}\|\widehat{\Sigma}^{\Phi}). 
\end{equation}
\end{mylem}
\begin{proof}
Using the evaluation of the convergence of the sandwiched $\alpha$-Rényi quantity in Lemma~\ref{lem:exsistence_of_asymptotic_sandwiched_Renyi}, we get
\begin{align}
  \Big|\inf_{\theta\in\Theta}\frac{1}{n}\widetilde{D}_{\alpha}({\rho}^{\theta}_n\|{\sigma}^{\Phi}_n)-\inf_{\theta\in\Theta}\widetilde{D}^{\infty}_{\alpha}(\widehat{P}^{\theta}\|\widehat{\Sigma}^{\Phi})\Big|
  \leq    
  \sup_{\theta\in\Theta}
    \left|
    \frac{1}{n}\widetilde{D}_{\alpha}(\rho_n^{\theta}\|\sigma_n^{\Phi})
    -\widetilde{D}_{\alpha}^{\infty}(\widehat{P}^{\theta}\|\widehat{\Sigma}^{\Phi})
    \right|
    \leq
    \frac{\alpha+|1-\alpha|}{n|1-\alpha|}\log\eta.\label{eq:lim_inf_koukan}
\end{align}
Thus, taking the limit of $n$, we obtain the statement. 
\end{proof}

\begin{mylem}\label{lem:fact_sandwiched_continuity}
    Suppose for each  $m\in\mathbb{N}$, the map $\theta\mapsto\rho_m^{\theta}$ from $\Theta$ to $\mD(\mH^{\otimes m})$ is continuous with respect to the trace norm on $\mD(\mH^{\otimes m})$. 
    Then, $\theta\mapsto\widetilde{D}_{\alpha}^{\infty}(\widehat{P}^{\theta}\|\widehat{\Sigma}^{\Phi})$ is continuous on $\Theta$ for each fixed $\alpha\in[1/2,1)\cup(1,\infty)$.
\end{mylem}
\begin{proof}
For fixed $m$, the map $\theta\mapsto\rho_m^{\theta}$ is continuous by assumption, and $\rho_m^{\theta}\mapsto\widetilde{D}_{\alpha}(\rho_m^{\theta}\|\sigma_m^{\Phi})$ is continuous because $\sigma_m^{\Phi}$ is faithful.
Thus, $\theta\mapsto m^{-1}\widetilde{D}_{\alpha}(\rho_m^{\theta}\|\sigma_m^{\Phi})$ is continuous on $\Theta$.

From Eq.~\eqref{eq:lim_inf_koukan}, we have
\begin{equation}
    \sup_{\theta\in\Theta}
    \left|
    \frac{1}{m}\widetilde{D}_{\alpha}(\rho_m^{\theta}\|\sigma_m^{\Phi})
    -\widetilde{D}_{\alpha}^{\infty}(\widehat{P}^{\theta}\|\widehat{\Sigma}^{\Phi})
    \right|
    \leq
    \frac{\alpha+|1-\alpha|}{m|1-\alpha|}\log\eta .
\end{equation}
For fixed $\alpha\neq1$, the right-hand side tends to zero as $m\to\infty$, so $\widetilde{D}_{\alpha}^{\infty}(\widehat{P}^{\theta}\|\widehat{\Sigma}^{\Phi})$ is a uniform limit of continuous functions and is therefore continuous in $\theta$.
\end{proof}

\begin{mylem}\label{lem:fact_Theta_compact}
    $\Theta_j$ defined in Eq.~\eqref{eq:Theta_j} is compact. 
\end{mylem}
\begin{proof}
    By the monotonicity in $\gamma$ (Proposition~\ref{prop:rate_convexity_monotonicity}),
    $D^{\infty}(\widehat{P}^{\theta}\|\widehat{\Sigma}^{\Phi})=\inf_{\gamma>1}\widetilde{D}_{\gamma}^{\infty}(\widehat{P}^{\theta}\|\widehat{\Sigma}^{\Phi})$, and hence
    \begin{equation}
        \Theta_j=\bigcap_{\gamma>1}\left\{\theta\in\Theta\,\middle|\,\widetilde{D}_{\gamma}^{\infty}(\widehat{P}^{\theta}\|\widehat{\Sigma}^{\Phi})\geq a_j\right\}.
    \end{equation}
    By Lemma~\ref{lem:fact_sandwiched_continuity}, each set in this intersection is closed in $\Theta$. So $\Theta_j$ is a closed subset of the compact set $\Theta$, and therefore it is compact.
\end{proof}


\section{Composite hypothesis testing and the uniform factorization property}\label{sec:CompositeGibbsSteinLemma}
In this section, we discuss composite hypothesis testing of a set of sequences of states with the uniform factorization property. 
In Appendix~\ref{subsec:Error_exponent_and_uniform_factorization}, we extend the quantum Sanov setting analysis provided in Ref.~\cite{hayashi_entanglement_2025} to the case where the null hypothesis is a set of sequences of states with the uniform factorization property, and the alternative hypothesis is a sequence of states with the factorization property. 
The analysis is also used in the proof of Theorem~\ref{Thm:generalcondition_unv_work_extraction}. 
Then, in the next Appendix~\ref{subsec:CompositeSteinLemmaForGibbsStates}, we prove a quantum Sanov's theorem~\cite{bjelakovic_quantum_2005, notzel_hypothesis_2014} in our setting, where the null hypothesis is a subset of Gibbs states $\Omega_{r, K}$ and the alternative hypothesis is a Gibbs state $\widehat{\Sigma}^{\Phi}$.

\subsection{Error exponent and uniform factorization}\label{subsec:Error_exponent_and_uniform_factorization}
In this subsection, we consider hypothesis testing between the set of sequences of states with the uniform factorization property and a sequence of states with the factorization property. 
Applying similar calculations to those used in the proof of Theorem~\ref{Thm:generalcondition_unv_work_extraction}, we derive a lower bound on its error exponent and an upper bound on its strong converse exponent. 
As a by-product, we obtain the upper and lower bounds of the Stein exponent. \\

Proposition~\ref{prop:hayashi_entanglement_2025_thm14}, which we present below, is the exponential version of the quantum Sanov theorem \cite{bjelakovic_quantum_2005,notzel_hypothesis_2014}, which was proven in Ref.~\cite[Theorem 14]{hayashi_entanglement_2025}. 
To prove the inequality~\eqref{eq:Hayashi--Ito_achievable}, the Hayashi--Ito projection, the one we reviewed in Appendix~\ref{subsec:review_of_Hayashi_Ito_projection}, was devised. 

Let $\sigma\in\mD(\mH)$, $S\subset\mD(\mH)$, and define $S^{\mathrm{iid}}_n(S)\coloneqq\{{\rho}^{\otimes n} \ | {\rho}\in S\}$. 
\begin{myprop}[{\cite[Theorem 14]{hayashi_entanglement_2025}}]\label{prop:hayashi_entanglement_2025_thm14}
  Let $r>0$. 
  We have
  \begin{equation}
    \frac{1}{n}D_H^{e^{-nr}}(S^{\mathrm{iid}}_n(S)\|{\sigma}^{\otimes n})
    \begin{multlined}[t]
      \geq -\frac{(d+2)(d-1)}{n}\log(n+1)\\
      +\sup_{0\leq \alpha< 1}\frac{(1-\alpha)\inf_{{\rho}\in S}\widetilde{D}_{\alpha}({\rho}\|{\sigma})-\alpha r}{1-\alpha}, 
    \end{multlined}\label{eq:Hayashi--Ito_achievable}
  \end{equation}
  and 
  \begin{equation}
        \frac{1}{n}D_H^{1-e^{-nr}}(S^{\mathrm{iid}}_n(S)\|{\sigma}^{\otimes n})
    \leq \inf_{\alpha> 1}\frac{(1-\alpha)\inf_{{\rho}\in S}\widetilde{D}_{\alpha}({\rho}\|{\sigma})-\alpha r}{1-\alpha},  
  \end{equation}
  where $d$ is the dimension of $\mH$. 
\end{myprop}
We generalize Proposition~\ref{prop:hayashi_entanglement_2025_thm14} to the case where the null hypothesis is a set of sequences of quantum states with uniform factorization, and the alternative hypothesis is a sequence of states with the factorization property. 

\begin{mythm}\label{thm_error_exponent_bound_factorization}
  Let $\Theta$ be a parameter space, and let $\Omega=\{\widehat{P}^{\theta}\ |\ \theta\in\Theta\}$ be the set of sequences of states that satisfy the uniform factorization property. 
  Also, denote $\Omega_n = \{{\rho}_n^{\theta} \ | \ \widehat{P}^{\theta}=\{{\rho}_n^{\theta}\}\in{\Omega}\}$. 
  Suppose the alternative hypothesis $\widehat{\Sigma}=\{{\sigma}_n\}$ satisfies the factorization property. 
  Let $r>0$, and we have
  \begin{equation}
    \liminf_{n\to\infty}\frac{1}{n}D_H^{e^{-nr}}(\Omega_n\|{\sigma}_n)\geq 
      \sup_{1/2\leq \alpha< 1}\frac{(1-\alpha)\inf_{\theta\in\Theta}\widetilde{D}^{\infty}_{\alpha}(\widehat{P}^{\theta}\|\widehat{\Sigma})-\alpha r}{1-\alpha}, \label{eq:lower_bound_of_error_exponent}
  \end{equation}
  and 
  \begin{equation}
        \limsup_{n\to\infty}\frac{1}{n}D_H^{1-e^{-nr}}(\Omega_n\|{\sigma}_n)\leq 
      \inf_{\alpha> 1}\frac{(1-\alpha)\inf_{\theta\in\Theta}\widetilde{D}^{\infty}_{\alpha}(\widehat{P}^{\theta}\|\widehat{\Sigma})-\alpha r}{1-\alpha}. \label{eq:upper_bound_of_error_exponent}
  \end{equation}
\end{mythm}

\begin{proof}
We denote $\eta$ as the common factorization constant of $\Omega$ and $\{\widehat{\Sigma}\}$.  

We first prove inequality~\eqref{eq:lower_bound_of_error_exponent}, through a similar calculation as in the proof of Theorem~\ref{Thm:generalcondition_unv_work_extraction} (Eq.~\eqref{eq:Similar_calc_start}-Eq.~\eqref{eq:Similar_calc_end}). 

Let $m=\lfloor \log\log n\rfloor$, $k=\lfloor \frac{n-1}{m}\rfloor$, $l=n-mk$, and $\alpha\in [1/2,1)$. Then we get
\begin{align*}
\small
  &\liminf_{n\to\infty}\frac{1}{n}D_H^{e^{-nr}}(\Omega_n\|{\sigma}_n)\\
  &\begin{multlined}[t]
    =\liminf_{n\to\infty}-\frac{1}{n}\log\inf_{0\leq {M}_{n}\leq {I}_{n}}\Big\{\Tr[{M}_{n}{\sigma}_{n}] \ \Big| 
     \sup_{\theta\in\Theta}\Tr[({I}_{n}-{M}_{n}){\rho}_{n}^{\theta}]\leq e^{-nr}\Big\}
  \end{multlined}\\
  &\begin{multlined}[t]
    \overset{(a)}{\geq} \liminf_{n\to\infty}\frac{-1}{mk+l}\log\inf
    \Big\{\eta^{k}\Tr[{M}_{mk+l}{\sigma}_{m}^{\otimes k}\otimes{\sigma}_l] \ \Big| 
     \sup_{\theta\in\Theta}
     \eta^{k}\Tr[({I}_{mk+l}-{M}_{mk+l})({\rho}_{m}^{\theta})^{\otimes k}\otimes{\rho}_l]\leq e^{-(mk+l)r}\Big\}
  \end{multlined}\\
  &\begin{multlined}[t]
    \overset{(b)}{\geq} \liminf_{n\to\infty}\frac{mk}{mk+l}\frac{1}{m}\Big(\frac{-1}{k}\Big)\log\inf
    \Big\{\eta^{k}\Tr[{M}_{mk}{\sigma}_{m}^{\otimes k}] \ \Big| 
     \sup_{\theta\in\Theta}
     \Tr[({I}_{mk}-{M}_{mk}){(\rho}_{m}^{\theta})^{\otimes k}]\leq e^{-k\{(m+l/k)r+\log\eta\}}\Big\}
  \end{multlined}\\
  &\begin{multlined}[t]
    \overset{(c)}{\geq} \liminf_{n\to\infty}\frac{mk}{mk+l}\Big\{-\frac{(d^m+2)(d^m-1)}{mk}\log(k+1)
    -\frac{1}{m}\log\eta\\
    +\frac{1}{m}\frac{(1-\alpha)\inf_{\theta\in\Theta}\widetilde{D}_{\alpha}({\rho}_m^{\theta}\|{\sigma}_m)-\alpha (\log\eta+(m+\frac{l}{k})r)}{1-\alpha}\Big\}
  \end{multlined}\\
  &=\lim_{m\to\infty}\frac{(1-\alpha)\inf_{\theta\in\Theta}\frac{1}{m}\widetilde{D}_{\alpha}({\rho}_m^{\theta}\|{\sigma}_m)-\alpha r}{1-\alpha}\\
  &\overset{(d)}{=}\frac{(1-\alpha)\inf_{\theta\in\Theta}\widetilde{D}^{\infty}_{\alpha}(\widehat{P}^{\theta}\|\widehat{\Sigma})-\alpha r}{1-\alpha}.  
\end{align*}
Each step can be shown as follows. 
In Step~(a), we used the factorization. 
Step~(b) follows from the restriction of the POVM as ${M}_{mk+l}={M}_{mk}\otimes{I}_l$, and taking the partial trace for the leftover $l$ sites. 
In step~(c), we treated each $ m$-site block as a single block and applied Proposition \ref{prop:hayashi_entanglement_2025_thm14}.  
Step~(d) comes from Lemma \ref{lem:SandwichedRenyi_commuting_inf_and_lim}. 
Since this holds for all $\alpha\in [1/2,1)$, taking supremum we get \eqref{eq:lower_bound_of_error_exponent}. 

Next, we prove inequality~\eqref{eq:upper_bound_of_error_exponent}. 
The strategy is identical to that in Ref.~{\cite[Theorem 14]{hayashi_entanglement_2025}}, where the idea was originally introduced in Ref.~\cite{Nagaoka2001}. 
We choose an arbitrary test ${T}_n$ which satisfies
\begin{equation}
  \Tr[{\rho}_n^{\theta}{T}_n]\geq e^{-nr}
\end{equation}
for $\forall {\rho}_n^{\theta}\in{\Omega_n}$. 
For $\alpha> 1$ and ${\rho}_n^{\theta}\in{\Omega_n}$, 
the data processing inequality implies
\begin{align}
  &\widetilde{D}_{\alpha}({\rho}_n^{\theta}\|{\sigma}_n)\label{eq:sandwiched_DPI_start}\\
    &\geq \frac{1}{\alpha-1}\log\Big\{(\Tr{\rho}_n^{\theta} {T}_n)^{\alpha}(\Tr{\sigma}_n {T}_n)^{1-\alpha}
    +(\Tr{\rho}_n^{\theta} ({I}_n-{T}_n))^{\alpha}(\Tr{\sigma}_n ({I}_n-{T}_n))^{1-\alpha}\Big\}\\
  &\geq \frac{1}{\alpha-1}\log\Big\{(\Tr{\rho}_n^{\theta} {T}_n)^{\alpha}(\Tr{\sigma}_n {T}_n)^{1-\alpha}\Big\}\label{eq:sandwiched_DPI_end}\\
  &\geq -\frac{\alpha}{\alpha-1}nr-\log(\Tr{\sigma}_n {T}_n). 
\end{align}
This inequality is converted to
\begin{equation}
  -\frac{1}{n}\log(\Tr{\sigma}_n {T}_n)\leq \frac{1}{n}\widetilde{D}_{\alpha}({\rho}_n^{\theta}\|{\sigma}_n)+\frac{\alpha}{\alpha-1}r, 
\end{equation}
which means
\begin{equation}
  \frac{1}{n}D_H^{1-e^{-nr}}(\Omega_n\|{\sigma}_n)\leq \frac{1}{n}\widetilde{D}_{\alpha}({\rho}_n^{\theta}\|{\sigma}_n)+\frac{\alpha}{\alpha-1}r. 
\end{equation}
Since this holds for any $\widehat{P}^{\theta}=\{{\rho}_n^{\theta}\}\in{\Omega}$, 
\begin{equation}
  \limsup_{n\to\infty}\frac{1}{n}D_H^{1-e^{-nr}}(\Omega_n\|{\sigma}_n)\leq \inf_{\theta\in\Theta}\widetilde{D}^{\infty}_{\alpha}(\widehat{P}^{\theta}\|\widehat{\Sigma})+\frac{\alpha}{\alpha-1}r,  
\end{equation}
and taking infimum for $\alpha> 1$ on the right hand side we get \eqref{eq:upper_bound_of_error_exponent}. 
\end{proof}

Using Theorem~\ref{thm_error_exponent_bound_factorization} and taking $r\to 0$, we can derive upper and lower bounds on the exponent in Stein's setting in our case. 
\begin{mycor}\label{cor:uni-factorization_composite_stein_exponent}
    Under the setting of Theorem \ref{thm_error_exponent_bound_factorization}, 
    $\forall\varepsilon\in(0,1)$, 
  \begin{equation}
    \sup_{1/2\leq \alpha< 1}\inf_{\theta\in\Theta}\widetilde{D}^{\infty}_{\alpha}(\widehat{P}^{\theta}\|\widehat{\Sigma})
     \leq \liminf_{n\to\infty}\frac{1}{n}D_H^{\varepsilon}(\Omega_n\|{\sigma}_n)
     \leq \limsup_{n\to\infty}\frac{1}{n}D_H^{\varepsilon}(\Omega_n\|{\sigma}_n)
     \leq \inf_{\theta\in\Theta}\inf_{\alpha> 1}\widetilde{D}^{\infty}_{\alpha}(\widehat{P}^{\theta}\|\widehat{\Sigma}). 
  \end{equation}
\end{mycor}

\begin{proof}
Using the result of Theorem~\ref{thm_error_exponent_bound_factorization}, we get
\begin{equation}
  \liminf_{n\to\infty}\frac{1}{n}D_H^{\varepsilon}(\Omega_n\|{\sigma}_n)\geq \liminf_{n\to\infty}\frac{1}{n}D_H^{e^{-nr}}(\Omega_n\|{\sigma}_n)
  \geq  \sup_{1/2\leq \alpha< 1}\frac{(1-\alpha)\inf_{\theta\in\Theta}\widetilde{D}^{\infty}_{\alpha}(\widehat{P}^{\theta}\|\widehat{\Sigma})-\alpha r}{1-\alpha}, 
\end{equation}
thus taking $r\to 0$ limit we get
\begin{equation}
  \liminf_{n\to\infty}\frac{1}{n}D_H^{\varepsilon}(\Omega_n\|{\sigma}_n)
  \geq \sup_{1/2\leq \alpha< 1}\inf_{\theta\in\Theta}\widetilde{D}^{\infty}_{\alpha}(\widehat{P}^{\theta}\|\widehat{\Sigma}). 
\end{equation}
Also using the result of Theorem~\ref{thm_error_exponent_bound_factorization}, we get
\begin{equation}
  \limsup_{n\to\infty}\frac{1}{n}D_H^{\varepsilon}(\Omega_n\|{\sigma}_n)\leq  \limsup_{n\to\infty}\frac{1}{n}D_H^{1-e^{-nr}}(\Omega_n\|{\sigma}_n)
  \leq \inf_{\alpha> 1}\frac{(1-\alpha)\inf_{\theta\in\Theta}\widetilde{D}^{\infty}_{\alpha}(\widehat{P}^{\theta}\|\widehat{\Sigma})-\alpha r}{1-\alpha}, 
\end{equation}
thus taking $r\to 0$ limit we get
\begin{align}
  \limsup_{n\to\infty}\frac{1}{n}D_H^{\varepsilon}(\Omega_n\|{\sigma}_n)
  \leq \inf_{\alpha> 1}\inf_{\theta\in\Theta}\widetilde{D}^{\infty}_{\alpha}(\widehat{P}^{\theta}\|\widehat{\Sigma})
  =\inf_{\theta\in\Theta}\inf_{\alpha> 1}\widetilde{D}^{\infty}_{\alpha}(\widehat{P}^{\theta}\|\widehat{\Sigma}), 
\end{align}
to complete the proof. 
\end{proof}

\subsection{Quantum Sanov's theorem for Gibbs states (Proof of Theorem  \ref{Lett_thm_composite_Gibbs_Stein_Lemma})}\label{subsec:CompositeSteinLemmaForGibbsStates}
We now show the quantum Sanov's theorem for sets of Gibbs states. 
This follows from Corollary~\ref{cor:uni-factorization_composite_stein_exponent}, since the set of Gibbs states with translation-invariant local Hamiltonians $\Omega_{r, K}$ has the uniform factorization property (Lemma~\ref{lem:the_set_satisfies_uniform_factorization}), and Corollary~\ref{cor:uni-factorization_composite_stein_exponent} applies. 
Together with the property that the sandwiched $\alpha$-Rényi relative entropy rate of the Gibbs states is continuous at $\alpha=1$ (Lemma~\ref{lem:Petz_sandwiched_rate_converge_to_KL-div_rate}) and the use of the Mosonyi--Hiai minimax theorem \cite{Mosonyi_2011} (Lemma~\ref{lem:Mosonyi_Hiai_minimax}), we obtain the following. 

\begin{mythm}[Theorem~\ref{Lett_thm_composite_Gibbs_Stein_Lemma} in the main text]\label{thm:composite_Gibbs_Stein_Lemma}  
    Take an arbitrary nonempty closed subset $\mI \subset \mI_{r,K}$, 
    let $\widehat{P}^{\Psi}=\{{\rho}_n^{\Psi}\}_{n=1}^\infty$ be the sequence of Gibbs states for $\Psi$, define $\Omega\coloneqq\{\widehat{P}^{\Psi}\mid\Psi\in\mI\}\subset\Omega_{r,K}$,
    and denote $\Omega_n=\{{\rho}_n^{\Psi}\mid\Psi\in\mI\}$.
    Then, $\forall \varepsilon\in (0,1)$, 
    \begin{equation}
        \lim_{n\to\infty}\frac{1}{n}D_H^{\varepsilon}(\Omega_n\|{\sigma}_n^{\Phi})=\min_{\Psi\in{\mI}}D^{\infty}(\widehat{P}^{\Psi}\|\widehat{\Sigma}^{\Phi}). 
    \end{equation}
\end{mythm}

\begin{proof}
    We first prove the converse part. 
    Note that by Lemma~\ref{lem:the_set_satisfies_uniform_factorization}, $\Omega$ satisfies the uniform factorization because $\Omega$ is a subset of $\Omega_{r,K}$.
    Using it, the following holds:
    \begin{equation}
        \limsup_{n\to\infty}\frac{1}{n}D_H^{\varepsilon}(\Omega_n\|{\sigma}_n^{\Phi})
        \overset{(a)}{\leq}\min_{\Psi\in{\mI}}\inf_{\alpha> 1}\widetilde{D}^{\infty}_{\alpha}(\widehat{P}^{\Psi}\|\widehat{\Sigma}^{\Phi})
        \overset{(b)}{=}\min_{\Psi\in{\mI}}D^{\infty}(\widehat{P}^{\Psi}\|\widehat{\Sigma}^{\Phi}), 
    \end{equation}
    where in Step~(a) we used Corollary~\ref{cor:uni-factorization_composite_stein_exponent}, and Step~(b) follows from Proposition~\ref{prop:rate_convexity_monotonicity}, Lemma~\ref{lem:Petz_sandwiched_rate_converge_to_KL-div_rate}. 
    
    Next we prove the achievability part:
    \begin{align}
            \liminf_{n\to\infty}\frac{1}{n}D_H^{\varepsilon}(\Omega_n\|{\sigma}_n^{\Phi})
            &\overset{(a)}{\geq}\sup_{1/2\leq \alpha< 1}\min_{\Psi\in \mI}\widetilde{D}^{\infty}_{\alpha}(\widehat{P}^{\Psi}\|\widehat{\Sigma}^{\Phi})\\
            &\overset{(b)}{=}\min_{\Psi\in \mI}\sup_{1/2\leq \alpha< 1}\widetilde{D}^{\infty}_{\alpha}(\widehat{P}^{\Psi}\|\widehat{\Sigma}^{\Phi})
            \overset{(c)}{=}\min_{\Psi\in \mI}D^{\infty}(\widehat{P}^{\Psi}\|\widehat{\Sigma}^{\Phi}), 
    \end{align}
    where in Step~(a) we used Corollary~\ref{cor:uni-factorization_composite_stein_exponent},
    in Step~(b) we used Mosonyi--Hiai minimax theorem \cite{Mosonyi_2011} (Lemma~\ref{lem:Mosonyi_Hiai_minimax}), which is applicable because $\mI$ is a closed subset of the compact set $\mI_{r, K}$ and thus compact, the rate is continuous in $\Psi$ for each fixed $\alpha$ (Lemma~\ref{lem:fact_sandwiched_continuity}), and it is monotone in $\alpha$ (Proposition~\ref{prop:rate_convexity_monotonicity}).
    Note that this use of the Mosonyi--Hiai minimax theorem is the same as in the proof of Theorem~\ref{Thm:generalcondition_unv_work_extraction} (Eq.~\eqref{eq:uf_reference_exponent}). 
    Step~(c) follows from Proposition~\ref{prop:rate_convexity_monotonicity}, Lemma~\ref{lem:Petz_sandwiched_rate_converge_to_KL-div_rate}. 
    
    Therefore we get
    \begin{equation}
        \min_{\Psi\in \mI}D^{\infty}(\widehat{P}^{\Psi}\|\widehat{\Sigma}^{\Phi})
        \leq \liminf_{n\to\infty}\frac{1}{n}D_H^{\varepsilon}(\Omega_n\|{\sigma}_n^{\Phi})
        \leq \limsup_{n\to\infty}\frac{1}{n}D_H^{\varepsilon}(\Omega_n\|{\sigma}_n^{\Phi})
        \leq \min_{\Psi\in \mI}D^{\infty}(\widehat{P}^{\Psi}\|\widehat{\Sigma}^{\Phi}), 
    \end{equation}
    to complete the proof. 
\end{proof}


\section{Ergodic version of the quantum Sanov theorem and its relation to the composite Stein's lemma}\label{sec:ergodic_counterexample}
In the course of our research on work extraction from unknown correlated states, we also studied black box work extraction~\cite{watanabe_black_2024}, in which one aims to extract work that is guaranteed in the worst case over all candidate inputs. 
We were motivated by two recent lines of work: one characterized state-aware work extraction from ergodic states in many-body systems~\cite{faist_macroscopic_2019, sagawa_asymptotic_2021, sagawa_entropy_2022} (Eq.~\eqref{Lett_eq_state-aware_extractable_work_ergodic}), and the other connected black box work extraction with composite hypothesis testing~\cite{watanabe_black_2024}. 
These led us to consider composite hypothesis testing between an arbitrary set of ergodic states and a fixed Gibbs state. 

We then came across the work of Bjelakovi\'{c} et al.~\cite{bjelakovic_typical_2008}, which treats exactly this setting except for how the type-I error is handled. 
In standard composite hypothesis testing, the type-I error is required to vanish \textit{uniformly} over the composite hypothesis, whereas Ref.~\cite{bjelakovic_typical_2008} requires it to vanish only for each state \textit{individually}. 
The exponent under this weaker condition is called the relaxed exponent~\cite{mosonyi_error_2022}. 

In fact, this seemingly subtle difference \textit{can} change the exponent: we find a set of ergodic states for which the composite Stein's lemma does not hold, whereas Ref.~\cite{bjelakovic_typical_2008} shows that the relaxed exponent is given by the infimum of the relative entropy rates.
To the best of our knowledge, Theorem~\ref{thm:gibbs_unbounded_range} provides the first example that separates the standard and relaxed exponents when the null hypothesis is a set of quantum states. 
This difference is interesting not only from a technical viewpoint---as we discuss below, it also comes with an operational consequence in the context of black box work extraction.\\

In Appendix~\ref{subsec:Previous_results_and_the_relaxed_exponent}, we review the results of Ref.~\cite{bjelakovic_typical_2008} relevant to our discussion. 
In Appendix~\ref{subsec:gibbs_counterexamples}, we then show that the composite Stein's lemma fails for a set of ergodic Gibbs states with unbounded interaction ranges, in contrast to the case of bounded interaction ranges (Theorem~\ref{thm:composite_Gibbs_Stein_Lemma}).

\subsection{Previous results and the relaxed exponent}\label{subsec:Previous_results_and_the_relaxed_exponent}
Let us first prepare some definitions to review Proposition~\ref{prop:bjelakovic_typical_2008} (\cite[Theorem~5]{bjelakovic_typical_2008}). 

The following condition links sequences of states to states on the infinite chain.
\begin{mydefn}[{\cite[Section~IV.B]{sagawa_asymptotic_2021}}]
    If the sequence $\widehat{P}=\{{\rho}_n\}_{n=1}^\infty$ satisfies the condition \eqref{eq:consistency_condition}, 
\begin{equation}
    {\rho}_{n}=\Tr_{n+1}[{\rho}_{n+1}], \quad \text{for all} \ n=1,2,\ldots,\label{eq:consistency_condition}
\end{equation} 
we say that the given sequence $\widehat{P}$ satisfies the \textit{consistency condition}. 
\end{mydefn} 
We then introduce the HP-condition. 
\begin{mydefn}[{\cite[Definition~3]{bjelakovic_typical_2008}}]
    Let $\widehat{P}, \widehat{\Sigma}$ be general sequences of states satisfying the consistency condition. 
    We say the pair $(\widehat{P}, \widehat{\Sigma})$ satisfies the \textit{HP-condition} if the relative entropy rate $D^{\infty}(\widehat{P}\|\widehat{\Sigma})$ exists, 
    and for all $\varepsilon\in(0,1)$, 
    \begin{equation}
        \liminf_{n\to\infty}\frac{1}{n}D_H^{\varepsilon}({\rho}_n\|{\sigma}_n)\geq D^{\infty}(\widehat{P}\|\widehat{\Sigma}). 
    \end{equation}
\end{mydefn}
\begin{mydefn}[{\cite[Definition~4]{bjelakovic_typical_2008}}]
    We say that a sequence $\widehat{\Sigma}$ satisfying the consistency condition is an \textit{HP-state} if for any ergodic sequence $\widehat{P}$, $(\widehat{P}, \widehat{\Sigma})$ satisfies the HP-condition. 
\end{mydefn}
We recommend consulting \cite[Definition~9]{sagawa_asymptotic_2021} for the definition of ergodic states. 

The i.i.d. sequence of states $\widehat{\Sigma}=\{{\sigma}^{\otimes n}\}_{n=1}^{\infty}$ is an HP-state, 
because Ref.~\cite{bjelakovic_ergodic_2004} proved quantum Stein's lemma between an ergodic sequence and an i.i.d. sequence. 
As a non-i.i.d. example, Ref.~\cite{bjelakovic_typical_2008} introduced the so-called $*$-mixing property and showed that any sequence of states satisfying this property is an HP-state. 
Another non-i.i.d. example is a global Gibbs state of a translation-invariant local Hamiltonian, due to \cite[Theorem~4]{sagawa_asymptotic_2021}. \\

The following proposition shows that the HP-condition implies the quantum Sanov theorem. 
\begin{myprop}[{\cite[Theorem 5]{bjelakovic_typical_2008}}]\label{prop:bjelakovic_typical_2008}
    Let $\widehat{\Sigma}$ be a sequence of states satisfying the consistency condition, and let $\Theta_{\mathrm{erg}}$ be a set of ergodic sequences of states. 
    Then the following statements are equivalent:
    \begin{enumerate}
        \item For each $\widehat{P}\in\Theta_{\mathrm{erg}}$ the pair $(\widehat{P}, \widehat{\Sigma})$ satisfies the HP-condition. 
        \item The relative entropy rate $D^{\infty}(\widehat{P}\|\widehat{\Sigma})\in[0,\infty]$ exists for each $\widehat{P}\in\Theta_{\mathrm{erg}}$, 
        and for each subset $\Omega_{\mathrm{erg}}\subset\Theta_{\mathrm{erg}}$ and any $\xi>0$, there exists a sequence $\{{M}_n\}$ of projections such that
        \begin{equation}
            \lim_{n\to\infty}\Tr[{\rho}_n{M}_n]=1, \qquad \forall\widehat{P}=\{{\rho}_n\}\in\Omega_{\mathrm{erg}}\label{eq:pointwise_convergence_cond}
        \end{equation}
        and 
        \begin{equation}
            \liminf_{n\to\infty}-\frac{1}{n}\log\Tr[{\sigma}_n{M}_n]\geq
            \begin{cases}
                \inf_{\widehat{P}\in\Omega_{\mathrm{erg}}}D^{\infty}(\widehat{P}\|\widehat{\Sigma})-\xi, \qquad &\text{if } \inf_{\widehat{P}\in\Omega_{\mathrm{erg}}}D^{\infty}(\widehat{P}\|\widehat{\Sigma})<\infty\\
                \frac{1}{\xi}, \qquad &\text{otherwise}. 
            \end{cases}
        \end{equation}
        Moreover, for each sequence of projections $\{{M}_n\}$ fulfilling Eq.~\eqref{eq:pointwise_convergence_cond}, we have
        \begin{equation}
            \limsup_{n\to\infty}-\frac{1}{n}\log\Tr[{\sigma}_n{M}_n]\leq \inf_{\widehat{P}\in\Omega_{\mathrm{erg}}}D^{\infty}(\widehat{P}\|\widehat{\Sigma}). 
        \end{equation}
    \end{enumerate}
\end{myprop}
Denote by $\mT$ the set of sequences of projections $\{{M}_n\}$ that satisfy Eq.~\eqref{eq:pointwise_convergence_cond}.  
From the proposition, the following holds. 
\begin{mycor}\label{cor:pointwise_composite_ergodic_sanov}
    Under the setting above, if $\widehat{\Sigma}$ is an HP-state and $\inf_{\widehat{P}\in\Omega_{\mathrm{erg}}}D^{\infty}(\widehat{P}\|\widehat{\Sigma})<\infty$, 
    \begin{align}
        \inf_{\widehat{P}\in\Omega_{\mathrm{erg}}}D^{\infty}(\widehat{P}\|\widehat{\Sigma})&\leq  \sup_{\{{M}_n\}\in\mT}\liminf_{n\to\infty}-\frac{1}{n}\log\Tr[{\sigma}_n{M}_n]\\
        &\leq \sup_{\{{M}_n\}\in\mT}\limsup_{n\to\infty}-\frac{1}{n}\log\Tr[{\sigma}_n{M}_n]\leq \inf_{\widehat{P}\in\Omega_{\mathrm{erg}}}D^{\infty}(\widehat{P}\|\widehat{\Sigma}), 
    \end{align}
    and thus
    \begin{equation}
        \sup_{\{{M}_n\}\in\mT}\liminf_{n\to\infty}-\frac{1}{n}\log\Tr[{\sigma}_n{M}_n]
        =\sup_{\{{M}_n\}\in\mT}\limsup_{n\to\infty}-\frac{1}{n}\log\Tr[{\sigma}_n{M}_n]
        =\inf_{\widehat{P}\in\Omega_{\mathrm{erg}}}D^{\infty}(\widehat{P}\|\widehat{\Sigma}). \label{eq:relaxed_exponent}
    \end{equation}
\end{mycor}
An exponent such as that in Eq.~\eqref{eq:relaxed_exponent} is called a \textit{relaxed exponent}~\cite{mosonyi_error_2022}, since the measurements need only satisfy Eq.~\eqref{eq:pointwise_convergence_cond}, which ensures only pointwise convergence of the type-I error over the composite hypothesis. 
In particular, Corollary~\ref{cor:pointwise_composite_ergodic_sanov} does not imply the characterization of the Stein exponent of composite hypothesis testing (see Eq.~\eqref{eq:Composite_hypothesis_testing_divergence})
\begin{equation}
    \lim_{n\to\infty}\frac{1}{n}D_H^{\varepsilon}(\Omega_{n,\mathrm{erg}}\|\sigma_n)=?, 
\end{equation}
where $\Omega_{n,\mathrm{erg}}=\{\rho_n\mid \widehat{P}=\{\rho_n\}_{n=1}^{\infty}\in\Omega_{\mathrm{erg}}\}$. 
This difference may seem subtle, but it is actually an important gap, especially when dealing with general correlated sequences of states. 

These relaxed exponents coincide with the Stein exponent in composite hypothesis testing under certain conditions. 
The most basic case is that of i.i.d. states. 
As noted in, e.g., Ref.~\cite{mosonyi_error_2022}, the original result of Ref.~\cite{bjelakovic_quantum_2005} characterizes a relaxed exponent, whereas Ref.~\cite{notzel_hypothesis_2014} established the equality
\begin{equation}
    \lim_{n\to\infty}\frac{1}{n}D_{H}^{\varepsilon}
    (S_n^{\mathrm{iid}}\|{\sigma}^{\otimes n})
    =\min_{{\rho}\in S}D({\rho}\|{\sigma}), \label{eq:operational_meaning_1}
\end{equation}
which is the corresponding composite hypothesis testing result under a uniform type-I error constraint.

Another case is the composite Stein's lemma for the set of Gibbs states (Theorem~\ref{thm:composite_Gibbs_Stein_Lemma}), which we establish in Appendix~\ref{subsec:CompositeSteinLemmaForGibbsStates}. 
For a closed set of translation-invariant local interactions with bounded range and strength, the theorem shows that the optimal exponent under any fixed uniform type-I error tolerance $\varepsilon\in(0,1)$ equals the minimum relative entropy rate over the corresponding Gibbs states:
\begin{equation}
    \lim_{n\to\infty}\frac{1}{n}D_{H}^{\varepsilon}
    (\Omega_n\|{\sigma}_n^{\Phi})
    =\min_{\Psi\in\mI}D^{\infty}(\widehat{P}^{\Psi}\|\widehat{\Sigma}^{\Phi}).  \label{eq:operational_meaning_2}
\end{equation}
This exponent agrees with the relaxed exponent in Corollary~\ref{cor:pointwise_composite_ergodic_sanov} applied to the corresponding global Gibbs states, which are ergodic, and the HP-state $\widehat{\Sigma}^{\Phi,\mathrm{global}}$~\cite[Theorem~4]{sagawa_asymptotic_2021}, since this replacement does not change the relative entropy rates (Lemmas~\ref{lem:relation_truncated/global_gibbs} and Lemma~\ref{lem:KL-div_rate_tru_glob_unchanged}).

These exponents have an operational meaning in terms of a thermodynamic task known as \textit{black box work extraction}~\cite{watanabe_black_2024}, in which one seeks the worst-case extractable work over a set of unknown states. 
In particular, the composite hypothesis testing relative entropy $D_H^\varepsilon(S\|\sigma)$ for a set $S$ of states and the Gibbs state $\sigma$ characterizes the one-shot extractable work from an unknown state picked from the set $S$, ensuring that one can prepare the desired energy eigenstate within error $\varepsilon$ whatever the state in $S$ is given. 
Therefore, Eq.~\eqref{eq:operational_meaning_1} and Eq.~\eqref{eq:operational_meaning_2} imply that, when the black box contains i.i.d. states or Gibbs states, the asymptotic worst-case extractable work is characterized by the minimum relative entropy rate for arbitrary target error $\varepsilon$.
Furthermore, importantly, they ensure that one can make the error approach the target error \emph{uniformly}---for any target error $\varepsilon$, there is a sufficiently large $n$ such that error from \emph{every} possible input source can be made no larger than $\varepsilon$.

This uniform property distinguishes Theorem~\ref{thm:composite_Gibbs_Stein_Lemma} from Corollary~\ref{cor:pointwise_composite_ergodic_sanov}.
In Corollary~\ref{cor:pointwise_composite_ergodic_sanov}, the type-I error is only required to converge to zero individually for each candidate sequence of states in the null hypothesis, instead of converging to zero uniformly over all candidate states.
Therefore, Theorem~\ref{thm:composite_Gibbs_Stein_Lemma} does not follow from Corollary~\ref{cor:pointwise_composite_ergodic_sanov}.\\

In fact, we find that a particular set of ergodic states, which we provide in Appendix~\ref{subsec:gibbs_counterexamples}, shows that ergodicity alone does not ensure that the two exponents coincide:
\begin{equation}
    \lim_{n\to\infty}\frac{1}{n}D_{H}^{\varepsilon}
    (\Omega_{n,\mathrm{Ising}}\|{\sigma}_n^{\Phi})
    <\inf_{\widehat{P}\in{\Omega_{\mathrm{Ising}}}}D^{\infty}(\widehat{P}\|\widehat{\Sigma}^{\Phi}). \label{ineq:counterexample}
\end{equation}
We construct this set $\Omega_{\mathrm{Ising}}$ by removing the bound on the interaction range. 
Each state in the set is the restriction of the corresponding global Gibbs state, which is ergodic. 
Thus, by Corollary~\ref{cor:pointwise_composite_ergodic_sanov}, the relaxed exponent is characterized by the infimum of the relative entropy rates (on the right-hand side of \eqref{ineq:counterexample}), whereas the standard exponent is not. 
This illustrates the distinction between the standard and relaxed exponents in the case where the null hypothesis is composite. 
In the context of black box work extraction, this means that simultaneously ensuring the relative entropy rate and uniform error convergence may not be possible for general sets of ergodic sequences.

\subsection{Construction of a pathological set of ergodic states}\label{subsec:gibbs_counterexamples}
In this subsection, we construct a set of Gibbs states whose composite Stein exponent vanishes, although the infimum of their relative entropy rates is strictly positive. 
To this end, we remove the bound on the interaction range imposed in Theorem~\ref{thm:composite_Gibbs_Stein_Lemma}. 
In particular, we consider the zero-field ferromagnetic Ising model on a spin-$1/2$ chain in which only spins at distance $l$ interact, and take its Gibbs states for all $l\in\mathbb{N}$. 
The idea is that, for any $n\in\mathbb{N}$, the set contains a Gibbs state with $l\geq n$, in which no two sites in $[1,n]$ interact; this state then coincides with the completely mixed state $(I/2)^{\otimes n}$. 
Thus, at every $n$, the null hypothesis contains the alternative hypothesis itself, and no test can achieve a positive exponent. 
For each fixed $l$, by contrast, the interactions are present once $n>l$, so the relative entropy rate remains strictly positive. \\

Before presenting the result, let us precisely describe the translation-invariant Ising model with range-$l$ interactions on a spin-$1/2$ chain. 
We also show that the Gibbs states of this Hamiltonian coincide with the global Gibbs state of the Hamiltonian, and we calculate the entropy of the Gibbs state. 

Let $\mH=\operatorname{Span}\{\ket{0},\ket{1}\}$, where $\{\ket{0},\ket{1}\}$ is the computational basis.
We consider the Hilbert space of each site of the spin chain to be a copy of this Hilbert space. 
Write ${\sigma}_3\coloneqq|0\rangle\langle0|-|1\rangle\langle1|$, with ${\sigma}_3^{(i)}$ denoting its copy at site $i$.
For each $l\in\mathbb{N}$ and a constant $J>0$, define the translation-invariant local interaction $\Psi^{(l)}=\{\Psi_j^{(l)}\}_{j=0}^l$ as 
\begin{equation}
    {\Psi}^{(l)}_l=
        -J{\sigma}_3^{(0)}{\sigma}_3^{(l)},\quad \Psi_{j}^{(l)}=0, \ \mathrm{for}\ j=0,1,\ldots,l-1. 
    \label{eq:gce_interaction}
\end{equation}
Its interaction range and interaction strength are
\begin{equation}
    r_{\Psi^{(l)}}=l,\qquad
    \|\Psi^{(l)}\|=J.
    \label{eq:gce_range_norm}
\end{equation}
Denote $c_{n,l}\coloneqq\min\{n,l\}$ and $d_{n,l}\coloneqq\max\{n-l,0\}$.
The truncated Hamiltonian on $[1,n]$ is
\begin{equation}
    {H}_n^{\Psi^{(l)}}
    =-J\sum_{i=1}^{d_{n,l}}{\sigma}_3^{(i)}{\sigma}_3^{(i+l)},
    \label{eq:gce_hamiltonian}
\end{equation}
where an empty sum is zero.\\

We first show that the restriction of the global Gibbs state to $[1, n]$ coincides with the Gibbs states $\rho_n^{\Psi^{(l)}}$ for these interactions.

When $n\geq l$,
\begin{equation}
    {H}_{n+1}^{\Psi^{(l)}}={H}_n^{\Psi^{(l)}}-J{\sigma}_3^{(n+1-l)}{\sigma}_3^{(n+1)}. 
\end{equation}
In general, for two spins, tracing out the second tensor factor gives
\begin{equation}
    \Tr_2 e^{J{\sigma}_3\otimes{\sigma}_3}
    =(e^J+e^{-J}){I}, 
    \label{eq:gce_endpoint_elimination}
\end{equation}
and since all interaction terms are diagonal in the computational basis and hence commute, we have
\begin{equation}
    \Tr_{n+1}e^{-{H}_{n+1}^{\Psi^{(l)}}}=
        (e^J+e^{-J})e^{-{H}_n^{\Psi^{(l)}}}. 
    \label{eq:gce_partial_trace_weight}
\end{equation}
When $n<l$, site $n+1$ interacts with no site in $[1,n]$, and tracing it out gives a factor of $2$ instead.
Hence
\begin{equation}
    \Tr_{n+1}e^{-{H}_{n+1}^{\Psi^{(l)}}}
    =
        2e^{-{H}_n^{\Psi^{(l)}}}. 
\end{equation}
The scalar factor cancels upon normalization.
Applying the same calculation successively at both endpoints shows that, for every $m\geq n$,
\begin{equation}
    \Tr_{[-m,m]\setminus[1,n]}
    {\rho}_{[-m,m]}^{\Psi^{(l)}}
    ={\rho}_n^{\Psi^{(l)}}, 
    \label{eq:gce_global_equals_truncated}
\end{equation}
which implies that the global Gibbs states are identical to the Gibbs states. \\

We then calculate an explicit formula for the entropy of the Gibbs states. 
We obtain it by first computing the partition function and then the probabilities in the computational basis.

We write $h(q)\coloneqq-q\log q-(1-q)\log(1-q)$ for the binary entropy and $S({\rho})\coloneqq -\Tr[{\rho}\log{\rho}]$ for the von Neumann entropy.
Taking the trace in \eqref{eq:gce_partial_trace_weight}, we obtain a factor of $2$ for each of the first $c_{n,l}$ sites and a factor of $e^J+e^{-J}$ for each of the remaining $d_{n,l}$ sites.
Thus,
\begin{equation}
    \Tr e^{-{H}_n^{\Psi^{(l)}}}
    =2^{c_{n,l}}(e^J+e^{-J})^{d_{n,l}}.
    \label{eq:gce_partition_function}
\end{equation}
Consequently, for $x\in\{0,1\}^n$,
\begin{equation}
    \bra{x}{\rho}_n^{\Psi^{(l)}}\ket{x}
    =2^{-c_{n,l}}\prod_{i=1}^{d_{n,l}}\frac{e^{J(-1)^{x_i+x_{i+l}}}}{e^J+e^{-J}}
      =2^{-c_{n,l}}\prod_{i=1}^{d_{n,l}}{e^{J{(-1)^{x_i+x_{i+l}}}}e^J}q_J, 
    \label{eq:gce_markov_marginal}
\end{equation}
where $q_J\coloneqq {1}/(1+e^{2J})$, and therefore
\begin{equation}
    S({\rho}_n^{\Psi^{(l)}})
    =c_{n,l}\log2+d_{n,l}h(q_J).
    \label{eq:gce_entropy}
\end{equation}
Note that by construction ${\rho}_n^{\Psi^{(l)}}$ is diagonal in the computational basis. \\

Now we show that the Stein exponent and the infimum of the relative entropy rates do not coincide if we take the null hypothesis to be the set of Gibbs states of the Ising models with all interaction ranges. 
This shows a gap between the relaxed exponent and the Stein exponent in composite hypothesis testing. 
\begin{mythm}\label{thm:gibbs_unbounded_range}
Let ${\sigma}=\frac12\ket{0}\!\bra{0}+\frac12\ket{1}\!\bra{1}$ and $\widehat{\Sigma}=\{{\sigma}^{\otimes n}\}_{n=1}^{\infty}$.
Let $\Omega_{\mathrm{Ising}}\coloneqq\{\widehat{P}^{\Psi^{(l)}} \mid l\in\mathbb{N}\}$, and $\Omega_{n,\mathrm{Ising}}\coloneqq\{{\rho}_n^{\Psi^{(l)}}\mid \widehat{P}^{\Psi^{(l)}}\in\Omega_{\mathrm{Ising}}\}$. 
Then, for any $\varepsilon\in (0,1)$, 
\begin{equation}
    \lim_{n\to\infty}\frac{1}{n}D_H^\varepsilon(\Omega_{n,\mathrm{Ising}}\|{\sigma}^{\otimes n})
    =0,
    \label{eq:gce_range_exact_testing}
\end{equation}
whereas
\begin{equation}
    \inf_{l\in\mathbb{N}}
    D^{\infty}(\widehat{P}^{\Psi^{(l)}}\|\widehat{\Sigma})
    =\log2-h(q_J)>0.
    \label{eq:gce_range_relative_rate}
\end{equation}
\end{mythm}

\begin{proof}
If $l\geq n$, there is no interaction term inside $[1,n]$.
We therefore obtain
\begin{equation}
    {\rho}_n^{\Psi^{(l)}}={\sigma}^{\otimes n}, 
    \label{eq:gce_range_indistinguishable}
\end{equation}
and thus ${\sigma}^{\otimes n}\in\Omega_{n,\mathrm{Ising}}$ for any $n\in\mathbb{N}$. 
This implies that $\Tr[{\sigma}^{\otimes n}{M}_n]\geq1-\varepsilon$ for any test ${M}_n$ satisfying the type-I error constraint, and therefore
\begin{equation}
    \limsup_{n\to\infty}\frac{1}{n}D_H^\varepsilon(\Omega_{n,\mathrm{Ising}}\|{\sigma}^{\otimes n})\leq \lim_{n\to\infty}\frac{-\log(1-\varepsilon)}{n}=0, 
\end{equation}
which gives \eqref{eq:gce_range_exact_testing}, since $D_H^{\varepsilon}\geq 0$ by definition (Eq.~\eqref{eq:Composite_hypothesis_testing_divergence}). 

On the other hand,
\eqref{eq:gce_entropy} gives
\begin{equation}
    D({\rho}_n^{\Psi^{(l)}}\|{\sigma}^{\otimes n})
    =d_{n,l}[\log2-h(q_J)].
    \label{eq:gce_range_finite_relative_entropy}
\end{equation}
For each fixed $l$, dividing by $n$ and taking the limit yields $D^{\infty}(\widehat{P}^{\Psi^{(l)}}\|\widehat{\Sigma})=\log2-h(q_J)$, which is independent of $l$. 
Since $0<q_J<1/2$, this value is strictly positive, which gives \eqref{eq:gce_range_relative_rate}. 
\end{proof}

\section{Factorization property and generalized quantum Sanov's theorem}\label{sec:generalized_quantum_Sanov_with_factorization}

In this section, we extend the generalized quantum Sanov theorem \cite{Lami_2026_Asymptotic_quantification_of_entanglement_with_a_single_copy} to correlated alternative hypotheses, described by a sequence of states that satisfy the factorization property. 
In these settings, we prove that the optimal asymptotic hypothesis-testing rate is given by the reverse relative entropy rate of the resource, whose limit exists.
The proof employs a factorization to reduce the problem to testing against an i.i.d. alternative on blocks, thereby applying the generalized quantum Sanov theorem.\\

We first briefly review \cite[Theorem~14]{Lami_2026_Asymptotic_quantification_of_entanglement_with_a_single_copy}, and then extend the result to the correlated sequence with the factorization property. \\

Let $\mathfrak{S}_n$ denote the symmetric group on $\{1,2,...,n\}$. 
Ref.~\cite{Lami_2026_Asymptotic_quantification_of_entanglement_with_a_single_copy} considered a sequence of sets of quantum states $\{\mF_n\}_{n=1}^{\infty}$, where $\mF_n\subset\mD(\mH_n)$, and required the sequence to satisfy some properties, such as the \textit{Brand\~{a}o--Plenio} axioms \cite{brandao_generalization_2010} and a compatibility condition with measurements.  
This captures the properties of the set of separable states \cite[Corollary~15]{Lami_2026_Asymptotic_quantification_of_entanglement_with_a_single_copy}: 

\begin{mybox2}
    \begin{enumerate}
        \item Each $\mF_n$ is a convex and closed subset of $\mD(\mH_n)$, and hence also compact. 
        \item $\mF_1$ has some full-rank state $\mF_1\ni {\rho}>0$. 
        \item The sequence $\{\mF_n\}_{n=1}^{\infty}$ is closed under partial traces, i.e., if ${\rho}\in\mF_{n+1}$, then $\Tr_{n+1}{\rho}\in\mF_n$. 
        \item The sequence $\{\mF_n\}_{n=1}^{\infty}$ is closed under tensor product, i.e., if ${\rho}\in\mF_{n}$ and if ${\rho}'\in\mF_{m}$ then ${\rho}\otimes{\rho}'\in\mF_{n+m}$. 
        \item Each $\mF_n$ is closed under permutations, i.e., if ${\rho}\in\mF_n$ and $\pi\in\mathfrak{S}_n$, 
        then also ${U}_\pi{\rho}{U}_\pi^\dag\in\mF_n$, 
        where ${U}_\pi$ is the unitary implementing $\pi$ over $\mH_n$. 
        \item (Axiom 6' in Ref.~\cite{Lami_2026_Asymptotic_quantification_of_entanglement_with_a_single_copy}) For some choice of numbers $r_n\in(0,1]$, the sequence of measurement sets
        \begin{equation}
            \mathbb{M}_n\coloneqq\Big\{\Big(\frac{I_n+X_n}{2},\frac{I_n-X_n}{2}\Big)\ \Big|\ X_n=X_n^\dagger\in\mL(\mH_n),\ \|X_n\|_\infty\leq r_n\Big\}
        \end{equation}
        is compatible with $\{\mF_n\}_{n=1}^\infty$~\cite{brandao_adversarial_2014, piani_relative_2009}.
    \end{enumerate}
\end{mybox2}
In this section,  we assume that the sequence of sets of quantum states $\{\mF_n\}_{n=1}^{\infty}$ satisfies all the above requirements. 

Also, define the reverse relative entropy of resource as 
\begin{equation}
    D(\mF_n\|{\rho}_n)\coloneqq \min_{{\omega}\in\mF_n}D({\omega}\|{\rho}_n), 
\end{equation}
where ${\rho}_n\in\mD(\mH_n)$. 
One of the remarkable properties that the reverse relative entropy of a resource has is additivity on tensor product states \cite{eisert_remarks_2003}: 
\begin{equation}
    D(\mF_{n+m}\|{\rho}_n\otimes {\omega}_m)=D(\mF_{n}\|{\rho}_n)+D(\mF_{m}\|{\omega}_m). 
\end{equation}

Under these settings, the following generalized quantum Sanov theorem was established:
\begin{myprop}[{\cite[Theorem 14]{Lami_2026_Asymptotic_quantification_of_entanglement_with_a_single_copy}}]
\label{prop:generalized_quantum_Sanov}
    For any $\varepsilon\in (0,1)$, ${\rho}\in\mD(\mH)$, 
    \begin{equation}
        \lim_{n\to\infty}\frac1n D_H^\varepsilon(\mF_n\|{\rho}^{\otimes n})=D(\mF_1\|{\rho}). \label{eq:Generalized_quantum_sanov}
    \end{equation}
\end{myprop}
Note that the right-hand side of Eq.~\eqref{eq:Generalized_quantum_sanov} is expressed in single-letter form. \\

We then move on to the case where the alternative hypothesis is a sequence of states $\widehat{\Sigma}=\{{\sigma}_n\}_{n=1}^\infty$ with the factorization property, rather than an i.i.d. sequence.
Define the reverse relative entropy rate of the resource as 
\begin{equation}
    D^{\infty}(\mF\|\widehat{\Sigma})=\limsup_{n\to\infty}\frac1n D(\mF_n\|{\sigma}_n). 
\end{equation}
Employing the same logic as in the proof of Lemma~\ref{lem:exsistence_of_asymptotic_sandwiched_Renyi}, we then show that $D^{\infty}(\mF\|\widehat{\Sigma})$ exists as a limit. 

\begin{mylem}
    Suppose $\widehat{\Sigma}=\{{\sigma}_n\}_{n=1}^\infty$ satisfies the factorization property with $\eta$ being a factorization constant. 
    Then $D^{\infty}(\mF\|\widehat{\Sigma})$ exists as a limit and 
    \begin{equation}
        D^{\infty}(\mF\|\widehat{\Sigma})-\frac{\log\eta}{n}
        \leq \frac1n D(\mF_n\|{\sigma}_n)
        \leq D^{\infty}(\mF\|\widehat{\Sigma})+\frac{\log\eta}{n}
    \end{equation}
    holds for every $n\in\mathbb{N}$. 
\end{mylem}

\begin{proof}
    Let $m\in\mathbb{N}$ be fixed and $n=mk+l$, $1\leq l\leq m$. 
    Using an operator monotone increasing property of $x\to\log x$ and the lower factorization,  we get
    \begin{equation}
         D(\mF_n\|{\sigma}_n)\leq D(\mF_n\|{\sigma}_m^{\otimes k}\otimes {\sigma}_l)+{k\log\eta}=kD(\mF_m\|{\sigma}_m)+ D(\mF_l\|{\sigma}_l)+{k\log\eta},  
    \end{equation}
    where we used the additivity of the reverse relative entropy of a resource in the last equality. 
    Dividing it by $n$ and taking the limsup, we obtain
    \begin{equation}
        D^{\infty}(\mF\|\widehat{\Sigma})=\limsup_{n\to\infty}\frac1n D(\mF_n\|{\sigma}_n)\leq \frac1m D(\mF_m\|{\sigma}_m)+\frac{\log\eta}{m}. 
    \end{equation}
    Taking the lim inf of $m$, we see that the limit exists. 
    Using the same argument and the upper factorization property, we obtain the inequality stated.   
\end{proof}

We now show that the generalized quantum Sanov theorem holds even when the alternative hypothesis is a non-i.i.d. state, provided the state has the factorization property. 
\begin{mythm}
     Suppose $\widehat{\Sigma}=\{{\sigma}_n\}_{n=1}^\infty$ satisfies the factorization property with $\eta$ being a factorization constant.
     Then, for any $\varepsilon\in(0,1)$, 
     \begin{equation}
        \lim_{n\to\infty}\frac1n D_H^\varepsilon(\mF_n\|{\sigma}_n)= D^{\infty}(\mF\|\widehat{\Sigma}). 
     \end{equation}
\end{mythm}

\begin{proof}
     This proof is inspired by \cite[Appendix D]{sagawa_asymptotic_2021}. 
     Let $m\in\mathbb{N}$ be fixed and $n=mk+l$, $1\leq l\leq m$.
     Then, 
     \begin{align}
         \liminf_{n\to\infty}\frac1n D_H^\varepsilon(\mF_n\|{\sigma}_n)
         &=\liminf_{n\to\infty}-\frac1n\log\inf_{\substack{0\leq{M}_n\leq {I}_n\\ \sup_{{\rho}\in\mF_n}\Tr[{\rho}({I}_n-{M}_n)]\leq\varepsilon}}\Tr[{M}_n{\sigma}_n]\\
         &\overset{(a)}{\geq} \liminf_{n\to\infty}-\frac1n\log\inf_{\substack{0\leq{M}_n\leq {I}_n\\ \sup_{{\rho}\in\mF_n}\Tr[{\rho}({I}_n-{M}_n)]\leq\varepsilon}}\Tr[\eta^k{M}_n{\sigma}_m^{\otimes k}\otimes {\sigma}_l]\\
         &\overset{(b)}{\geq} \liminf_{n\to\infty}\Bigg\{-\frac{mk}{mk+l}\frac1m\frac1k\log\inf_{\substack{0\leq{M}_{mk}\leq {I}_{mk}\\ \sup_{{\rho}\in\mF_{km}}\Tr[{\rho}({I}_{mk}-{M}_{mk})]\leq\varepsilon}}\Tr[{M}_{mk}{\sigma}_m^{\otimes k}]-\frac{k\log\eta}{n}\Bigg\}\\
         &\overset{(c)}{=}\frac1m D(\mF_m\|{\sigma}_m)-\frac{\log\eta}{m}, 
     \end{align}
     where in Step~(a) we used the upper factorization of $\widehat{\Sigma}$, in Step~(b) we restricted the POVM to the form ${M}_{mk+l}={M}_{mk}\otimes{I}_l$ and traced out the residual $l$ sites. 
     In Step~(c), we applied Proposition~\ref{prop:generalized_quantum_Sanov} by treating each block of $m$ sites as a single site. 
     Note that the subsequence $\{\mF_i'\}_{i=1}^\infty$ with $\mF_i'\coloneqq \mF_{mi}$ also satisfies the above conditions 1--6. 
     Since the above holds for any $m$, taking a limit in $m$ we get the achievability part:
     \begin{equation}
         \liminf_{n\to\infty}\frac1n D_H^\varepsilon(\mF_n\|{\sigma}_n)\geq D^{\infty}(\mF\|\widehat{\Sigma}). 
     \end{equation}
     For the converse part, let $m\in\mathbb{N}$ be fixed, and let $n=mk-l$, $1\leq l\leq m$.
     \begin{align}
          \limsup_{n\to\infty}\frac1n D_H^\varepsilon(\mF_n\|{\sigma}_n)
         &=\limsup_{n\to\infty}-\frac1n\log\inf_{\substack{0\leq{M}_n\leq {I}_n\\ \sup_{{\rho}\in\mF_n}\Tr[{\rho}({I}_n-{M}_n)]\leq\varepsilon}}\Tr[{M}_n\otimes{I}_l{\sigma}_n\otimes {\sigma}_l]\\
         &\leq \limsup_{n\to\infty}-\frac1n\log\inf_{\substack{0\leq{M}_{n+l}\leq {I}_{n+l}\\ \sup_{{\rho}\in\mF_{n+l}}\Tr[{\rho}({I}_{n+l}-{M}_{n+l})]\leq\varepsilon}}\Tr[{M}_{n+l}{\sigma}_n\otimes {\sigma}_l]\\
         &\overset{(a)}{\leq} \limsup_{n\to\infty}-\frac1n\log\inf_{\substack{0\leq{M}_{n+l}\leq {I}_{n+l}\\ \sup_{{\rho}\in\mF_{n+l}}\Tr[{\rho}({I}_{n+l}-{M}_{n+l})]\leq\varepsilon}}\Tr[\eta^{-1}{M}_{n+l}{\sigma}_{n+l}]\\
         &\overset{(b)}{\leq}  \limsup_{n\to\infty}-\frac{km}{km-l}\frac1m\frac1k\log\inf_{\substack{0\leq{M}_{km}\leq {I}_{km}\\ \sup_{{\rho}\in\mF_{km}}\Tr[{\rho}({I}_{km}-{M}_{km})]\leq\varepsilon}}\Tr[\eta^{-(k+1)}{M}_{km}{\sigma}_{m}^{\otimes k}]\\
         &\overset{(c)}{=}\frac1m D(\mF_m\|{\sigma}_m)+\frac{\log\eta}{m}, 
     \end{align}
     where in Step~(a) we used upper factorization ${\sigma}_{n+l}\leq \eta {\sigma}_n\otimes{\sigma}_l$, in Step~(b) we used lower factorization $\eta^{-k}{\sigma}_m^{\otimes k}\leq {\sigma}_{km}$, and in Step~(c) we used Proposition~\ref{prop:generalized_quantum_Sanov}. 
     Since the above holds for any $m$, taking a limit in $m$ we get the converse part:
     \begin{equation}
         \limsup_{n\to\infty}\frac1n D_H^\varepsilon(\mF_n\|{\sigma}_n)\leq D^{\infty}(\mF\|\widehat{\Sigma}),  
     \end{equation}
     to complete the proof. 
\end{proof}


\end{document}